\documentclass[sigconf]{acmart}

\usepackage{acmart-taps}
\usepackage{framed}

\AtBeginDocument{%
  }

\copyrightyear{2027}
\acmYear{2027}
\setcopyright{cc}
\setcctype{by-nc-nd}
\acmConference[CHI '27]{Proceedings of the 2027 CHI Conference on Human Factors in Computing Systems}{May 10--14, 2027}{Pittsburgh, PA, USA}
\acmBooktitle{Proceedings of the 2027 CHI Conference on Human Factors in Computing Systems (CHI '27), May 10--14, 2027, Pittsburgh, PA, USA}
\acmDOI{10.1145/3856830.3876151}
\acmISBN{979-8-4007-3071-9/2027/05}

\usepackage{xcolor}
\usepackage{multirow}
\usepackage{colortbl}
\usepackage{enumitem}
\usepackage{makecell}

\usepackage{subcaption}

\usepackage{cleveref}

\begin{document}

\title{Vibe Lawyering: Investigating and Reimagining How Legal Laypersons Use AI Systems for Access to Justice}

\author{Ziheng Huang}
\orcid{0009-0001-8067-056X}
\affiliation{
\department{Siebel School of Computing and Data Science}\institution{University of Illinois Urbana-Champaign}
\city{Urbana}
\state{Illinois}
\country{USA}}
\email{zihengh2@illinois.edu}

\author{Hari Sundaram}
\orcid{0000-0003-3315-6055}
\affiliation{
\department{Siebel School of Computing and Data Science}\institution{University of Illinois Urbana-Champaign}
\city{Urbana}
\state{Illinois}
\country{USA}}
\email{hs1@illinois.edu}

\author{Tal August}
\orcid{0000-0001-6726-4009}
\affiliation{
\department{Siebel School of Computing and Data Science}\institution{University of Illinois Urbana-Champaign}
\city{Urbana}
\state{Illinois}
\country{USA}}
\email{taugust@illinois.edu}

\begin{abstract}

AI systems offer an always-available, low-cost source of legal information and---increasingly---advice. Yet, little is known about how legal laypersons use AI systems to navigate legal contexts, beyond recommendations not to do so. 
Through a Reddit content analysis, we present, to our knowledge, the first characterization of
legal laypersons' motivations, use cases, challenges, and strategies for using AI systems for legal aid. 
Our findings reveal that legal laypersons report already using AI systems across diverse areas of law for a variety of legal tasks, many of which may constitute legal advice (e.g., drafting court filings). 
We then interviewed 10 laypersons and 5 legal professionals about these findings to elicit preliminary considerations for designing AI legal aid systems that scaffold responsible use.
Participants discussed the need to develop AI legal aid systems that account for diverse legal help-seeking behaviors and offer in-situ education on AI and legal literacy.  

\end{abstract}


\maketitle

\section{Introduction}

Access to justice, or the ability to seek and secure legal remedies to protect one's rights, remains out of reach for many legal laypersons\footnote{We refer to `legal laypersons' or `laypersons' as people who do not work in the legal profession and lack formal legal training.} ~\cite{legal2022justice, rhode2004access, rhode2008whatever}. 
Legal laypersons may lack the awareness and knowledge needed to advocate for their rights~\cite{painter2011pro, engstrom2025blueprint} and sometimes cannot afford a legal professional~\cite{buhai2009access,rhode2015trouble,engstrom2025blueprint,painter2011pro}.
For example, in the Los Angeles Superior Court, 75\% of eviction cases in 2023 involved individuals facing corporate or governmental entities, yet only 13\% of tenants had legal representation compared to 92\% of landlords~\cite{engstrom2025blueprint}.
Traditional resources, such as legal aid services, provide assistance but are constrained by availability~\cite{dyson2017access, engstrom2025blueprint, buhai2009access}.
Publicly available AI systems (e.g., ChatGPT ~\cite{openai2022chatgpt}) have emerged as a low-cost, readily available source of legal aid.
Yet, the underlying models, often large language models (LLMs), are imperfect and may produce hallucinated, biased, or sycophantic responses~\cite{Magesh25legalhallucination, LargeLegalFictions, molfetta-etal-2026-sycophants, ICLR2026_28ba1295}. 

Prior work has predominantly focused on legal professionals’ perspectives on the use of AI systems for legal aid, including their concerns about model imperfections~\cite{chien2024generative, 10.1145/3757554} and the unauthorized practice of law~\cite{Bonardi25Certifying, nysba2024ai}, as well as recommendations to constrain AI systems from offering legal advice~\cite{Inyoung2024Lawyer, dahan2023lawyers}.
A few studies have interviewed legal laypersons about their envisioned opportunities of AI systems for legal aid, such as in the context of leasing ~\cite{Margaret2024legalhelp, Huang26Livingc}.
However, little is known about how legal laypersons
are currently using AI systems for legal aid and the challenges they encounter while doing so. 
Without this understanding, the legal, HCI, and AI communities risk offering recommendations or designing systems that are disconnected from actual use cases.

In this paper, we aim to bridge this gap by investigating how legal laypersons use AI systems for legal aid, an emerging phenomenon referred to as \textit{`vibe lawyering'} in news media~\cite{kerr2026vibelawyering}. In contrast with prior work focusing on envisioned opportunities or risks of AI legal aid ~\cite{Margaret2024legalhelp, chien2024generative}, we focus directly on laypersons' experiences of vibe lawyering.
To gather a large sample of vibe lawyering instances, we analyzed 14,564 Reddit posts\footnote{We refer to Reddit submissions and comments collectively as `posts'.} from popular AI-focused subreddits (e.g., \textit{r/ChatGPT}) to understand legal laypersons' reported motivations, use cases, challenges, and strategies for using AI systems for legal aid, situated primarily within the U.S. legal context given Reddit's predominantly U.S. user base ~\cite{worldpopulationreview2026reddit}.
We found that legal laypersons often faced barriers to affording or trusting legal professionals and turned to AI systems for a wide range of legal tasks in diverse areas of law, from gaining awareness of legal rights and drafting court filings to obtaining emotional support in stressful legal situations.
However, legal laypersons reported many challenges while doing so, including limited AI and legal literacy to decide when to use AI systems for legal aid, how to formulate legal problems, and how to verify legal information.
To cope with these challenges, laypersons attempted to seek help from online communities and audit system outputs by comparing responses across prompts and models.
Interestingly, while prior work has focused on legal professionals' suggestions to constrain AI systems from offering legal advice~\cite{Inyoung2024Lawyer, dahan2023lawyers}, some users shared strategies for jailbreaking when AI systems refrain from offering legal advice (e.g., generating pleadings) and expressed concerns about how constraining AI legal aid may gatekeep access to justice for those who cannot otherwise afford a legal professional.

To complement our Reddit analysis, we conducted an interview study with 10 laypersons and 5 legal professionals from the United States. Our interview findings reinforced the results from Study 1 on how laypersons used AI systems for legal aid, the challenges they encountered when doing so, and their reluctance to restrict AI systems from offering legal advice.
Although AI systems are imperfect and should not be endorsed as a replacement for professional legal assistance, 
participants discussed preliminary considerations for developing AI legal aid systems that scaffold responsible use.
For example, participants wanted AI models that account for how
people from different socioeconomic and cultural backgrounds may describe legal problems and interpret legal information or advice differently.
Participants also desired interfaces that offer in-situ education on AI and legal literacy, such as a \textit{``Grammarly for vibe lawyering''} that helps users formulate legal prompts and identify missing legal information. While our studies focused primarily on the U.S. legal context, future work can examine how our findings may transfer to other countries with different legal systems, socioeconomic conditions, and access to AI systems.
In summary, our paper makes the following contributions:

\begin{enumerate}

\item \textbf{Reveal how legal laypersons use AI legal aid.} Through a Reddit content analysis, we characterize legal laypersons' motivations, use cases, challenges, and coping strategies for using AI systems for legal aid. Unlike prior studies that took a top-down approach to envision whether AI systems should be used for legal aid ~\cite{Inyoung2024Lawyer, dahan2023lawyers}, we present the first analysis, to our knowledge, offering a bottom-up view of how laypersons report using AI systems for legal aid. Our findings reveal the misalignment between previously proposed boundaries for AI legal aid (e.g., AI systems should not offer legal advice ~\cite{Inyoung2024Lawyer}) and realities of use by laypersons.

\item \textbf{Elicit considerations for designing AI legal aid.} Through interviews with 10 laypersons and 5 legal professionals, we explored considerations for developing AI legal aid systems while acknowledging the realities of existing AI use. 
Compared to prior proposals to constrain AI systems from offering legal advice ~\cite{Inyoung2024Lawyer, dahan2023lawyers}, participants discussed preliminary ideas to scaffold laypersons to responsibly interact with AI legal aid. For example, participants desired AI systems that accommodate pluralistic legal help-seeking behaviors and offer in-situ education on AI and legal literacy.
\end{enumerate}

\section{Background and Related Work}
We first provide background on the challenges legal laypersons face when seeking access to justice (\S\ref{subsec:rw-1}). We then review prior work on the potential opportunities and risks of AI systems in broadening access to justice (\S\ref{subsec:rw-2}), revealing the lack of understanding of how legal laypersons are already using AI systems for legal aid.

\subsection{The Access to Justice Gap}
\label{subsec:rw-1}
Access to justice refers to people's ability to pursue and secure remedies through formal or informal institutions to protect their rights~\cite{francioni2007access}.
Yet, prior work has documented the access to justice gap between people's civil legal needs and the limited legal help resources available to address them~\cite{legal2022justice, rhode2004access, rhode2008whatever}. 
For example, the 2022 Justice Gap study ~\cite{legal2022justice} found that 74\% of low-income households in America experienced at least one civil legal problem in 2021, related to consumer issues (50\%), health care (39\%), income maintenance (34\%), housing (33\%), family \& safety (26\%), and education (19\%). At the same time, low-income Americans received insufficient or no legal help for 92\% of their substantial civil legal problems~\cite{legal2022justice}.

The challenges to access to justice arise well before a dispute reaches court. Legal laypersons may fail to recognize their problems as legal, lack awareness of their rights, and be less likely to advocate for themselves~\cite{sandefur2016we, Huang26Livingc, van2020people}. When disputes do reach court, many litigants proceed pro se\footnote{`Pro se' refers to representing oneself in a court without a licensed attorney.} because they cannot afford legal representation~\cite{buhai2009access,rhode2015trouble,engstrom2025blueprint,painter2011pro}. 
The lack of legal representation places pro se litigants at a disadvantage, especially when facing institutional actors with more resources ~\cite{engstrom2025blueprint, goldschmidt2002pro}.
For example, in 2023, 75\% of eviction cases involved an individual facing a corporation or governmental entity in Los Angeles Superior Court~\cite{engstrom2025blueprint}. Meanwhile, only 13\% of tenants had a lawyer compared to 92\% of landlords~\cite{engstrom2025blueprint}.
Moreover, pro se litigants often struggle to navigate an unfamiliar legal system ~\cite{painter2011pro} and lack the legal knowledge and experience needed to meaningfully advocate for their own case ~\cite{engstrom2025blueprint}.
As a result, judges have noted that pro se litigants often make procedural errors, fail to present necessary evidence, and have a hard time formulating effective arguments or objections in court ~\cite{painter2011pro}.

Traditional support, such as self-help websites and legal aid services, provides limited assistance in addressing these challenges and has not increased the win rate of pro se litigants ~\cite{levy2018empirical}. 
Self-help websites may explain legal procedures, provide access to court forms, and educate on legal rights, but this information is often scattered across multiple pages and can sometimes be confusing for legal laypersons~\cite{dyson2017access, engstrom2025blueprint, mcdonald2019uptake, gorham2015s}. In contrast, legal aid services can provide more direct support, but they are often constrained by resources and availability ~\cite{buhai2009access, silver1968imminent, engstrom2025blueprint}. 

\subsection{Potential of AI to Broaden Access to Justice}
\label{subsec:rw-2}

Recent advances in LLMs have made general-purpose AI systems, such as ChatGPT~\cite{openai2022chatgpt}, Gemini~\cite{team2023gemini}, and Claude~\cite{anthropic2023claude}, publicly available and attractive as low-cost, readily available alternatives to traditional sources of legal aid.
Alongside these general-purpose systems, work in Natural Language Processing and HCI has developed specialized models and systems for law, including for legal information retrieval~\cite{sansone2022legal, deng2024learning, deng2024element}, document summarization~\cite{elaraby2023towards, akter2025comprehensive, Huang26TermSight}, contract analysis~\cite{leivaditi2020benchmark, hendrycks2021cuad}, question answering~\cite{wasi2026mina, rivas2025legalbot, dhore2024bettercall}, and outcome prediction~\cite{chalkidis2019neural, cui2023survey}.

Much of the existing work focuses on legal professionals' perspectives on the opportunities and risks of these AI systems for legal aid. 
Legal professionals have envisioned the potential for AI systems to help laypersons answer frequently asked legal questions, complete legal forms, or summarize complex legal documents~\cite{ chien2024generative, chien2024generative2, dahan2020case}. 
Prior work has also explored using AI systems to speed up legal professionals' work to broaden access to justice ~\cite{chien2024generative, cheong2026can, chien2024generative2}. 
On the other hand, legal professionals have noted the risks of AI models in offering imperfect legal information or advice ~\cite{chien2024generative, 10.1145/3757554, Inyoung2024Lawyer} and raised concerns about unauthorized practice of law ~\cite{Bonardi25Certifying, nysba2024ai}. 
Consequently, legal professionals have made recommendations on regulating AI systems for legal aid, such as by requiring certifications from regulatory authorities~\cite{Bonardi25Certifying, avery2023chatgpt}. 
~\citet{Inyoung2024Lawyer} further explored when AI systems should or should not provide legal advice, revealing legal professionals' preference for AI systems to offer legal information (e.g., explain how to file a lawsuit) rather than legal advice (e.g., generate a court filing). 

A smaller body of work has begun to probe legal laypersons' perspectives on the use of AI systems for legal aid~\cite{Margaret2024legalhelp, kuk2025llms, Seabrooke2024Survey}. \citet{Margaret2024legalhelp} interviewed laypersons about the opportunities of AI legal aid systems in a fictional leasing scenario. 
Relatedly, \citet{Seabrooke2024Survey} surveyed legal laypersons' willingness to use LLMs for legal advice. \citet{kuk2025llms} analyzed legal queries submitted by users to an AI chatbot from Frank Bold, a Czech expert group, exploring whether users provided facts about their legal problems, sought legal information or advice, and specified output requirements.
However, prior work has not investigated how legal laypersons are using AI systems for legal aid and how to help them responsibly do so. 
Our work is the first to address this gap by revealing how laypersons report using AI systems for legal aid, including their motivations, use cases, challenges, and coping strategies (Study 1). Building on our findings from Study 1, we further co-designed considerations for developing AI legal aid systems with legal professionals and laypersons in Study 2.


\aptLtoX{\begin{framed}
\noindent\textit{\textbf{Content Warning:} Study 1 findings contain descriptions of potentially disturbing legal experiences.}
\end{framed}}{

\vspace{\baselineskip}
\noindent\fbox{%
  \parbox{\dimexpr\linewidth-2\fboxsep-2\fboxrule\relax}{%
    \textit{\textbf{Content Warning:} Study 1 findings contain descriptions of potentially disturbing legal experiences.}%
  }%
}}

\section{Study 1: Exploring How Laypersons Use AI Systems for Legal Aid}
\label{sec:Study1}

In contrast with a top-down approach to investigate legal professionals' perspectives on \textit{whether} AI systems should be used for legal aid ~\cite{Inyoung2024Lawyer, dahan2023lawyers}, 
Study 1 aims to provide a bottom-up view of \textit{how} legal laypersons report using AI systems for legal aid on Reddit.
We analyzed 14,564 filtered Reddit posts (i.e., submissions and comments) to capture naturally occurring accounts of real-world AI use for legal aid. 
We ask the following research questions, primarily situated in the U.S. legal context given Reddit's predominantly U.S. user base ~\cite{worldpopulationreview2026reddit}:

\begin{itemize}
\item \textbf{RQ1}: What barriers motivated laypersons to use AI systems for legal aid?

\item \textbf{RQ2}: How do laypersons report using AI systems for legal aid?

\item \textbf{RQ3}: What challenges do laypersons face when using AI systems for legal aid?

\item \textbf{RQ4}: How do laypersons cope with the challenges of using AI systems for legal aid?
\end{itemize}

\subsection{Methodology}
\label{sec:study1_method}

\begin{figure*}[t]
    \centering
    
    \includegraphics[width=1\linewidth]{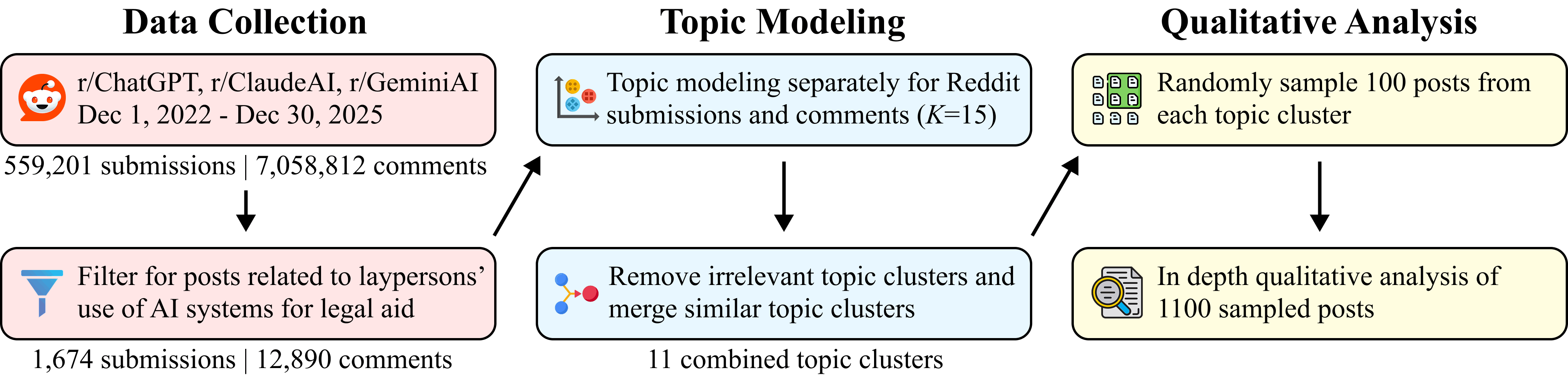}\\
    
    \caption{Study 1 overview. First, we collected and filtered Reddit submissions and comments (i.e., posts) related to laypersons' use of AI systems for legal aid. Next, we performed topic modeling separately on Reddit submissions and comments to investigate emerging topics and their prevalence. We removed irrelevant topic clusters and merged submission and comment clusters with the same topic. This led to 11 combined clusters. Lastly, we randomly sampled 100 posts from each cluster and performed qualitative analysis.}
    \label{fig:study1method}
    \Description{Study 1 methodology overview. First, we collected 559,201 Reddit submissions and 7,058,812 Reddit comments. After filtering, we were left with 138 submissions and 82,888 comments. Next, we performed topic modeling separately on Reddit submissions and comments to investigate emerging topics and their prevalence (K=15). We removed irrelevant topic clusters and merged submission and comment clusters with the same topic. This led to 11 combined clusters. Lastly, we randomly sampled 100 posts from each cluster and performed qualitative analysis.}
\end{figure*}

Figure ~\ref{fig:study1method} illustrates an overview of the methodology for Study 1. Below, we discuss our methods for data collection (\S\ref{study1method:selectreddit}, \S\ref{study1method:dataset}), topic modeling (\S\ref{study1method:topicmodeling}), and qualitative analysis (\S\ref{study1method:thematicanalysis}). 

\subsubsection{\textbf{Selection of Reddit and Subreddits}}
\label{study1method:selectreddit}

Prior work has demonstrated that Reddit is a vibrant social learning environment where users share practical experiences, exchange knowledge, and make sense of AI systems ~\cite{liu2026tracing, wei2024uncovering}. 
Unlike surveys and interviews guided by researchers' questions, Reddit offers a space to explore user-initiated discussions of emerging AI legal aid practices that researchers may not have anticipated ~\cite{liu2026tracing}, such as how users develop AI literacy by exchanging experiences with other users (\S\ref{study1findings:devailiteracy}).
In addition, because legal problems can involve sensitive personal information, Reddit's pseudonymity allows users to discuss topics that they may be reluctant to discuss on platforms tied to their real-world identities, such as Facebook or Instagram ~\cite{10.1145/3359237, 10.1145/3772318.3790887, 10.1145/3173574.3174063}.

To select the subreddits, we first used Reddit's search interface to explore communities dedicated to popular general-purpose AI chatbots~\cite{bailyn2026genaichatbots} (i.e., \textit{r/ChatGPT}, \textit{r/ClaudeAI}, \textit{r/GeminiAI}, \textit{r/Deepseek}, \textit{r/grok}, \textit{r/microsoft\_365\_copilot}) and legal technology (i.e., \textit{r/legaltech}). 
We searched each subreddit for `AI legal aid/help/advice' and excluded those whose top 10 search results contained no relevant discussions.
We selected three subreddits dedicated to the most frequently used general-purpose AI chatbots based on the relevance of their discussions: \textit{r/ChatGPT}, \textit{r/ClaudeAI}, and \textit{r/GeminiAI}, which together were reported to cover over 85\% of the AI chatbot market share as of June 2026~\cite{li2026Characterizing, bailyn2026genaichatbots}. 
\textit{r/ChatGPT} was the largest and most active subreddit, with over six million submissions and comments during our data collection period, and contained the most diverse relevant discussions among the subreddits we qualitatively inspected.

\subsubsection{\textit{\textbf{Dataset}}}
\label{study1method:dataset}

Similar to prior work~\cite{Phadke2025Exit, Atcheson2024Characterizing}, we used the publicly available Pushshift Reddit archives ~\cite{baumgartner2020pushshift} to collect both submissions and comments. 
Study 1 was granted exemption by our institution's IRB.
Our data collection period spans from December 1, 2022, corresponding to the public release of ChatGPT, through December 30, 2025. The dataset contains a total of 559,201 submissions and 7,058,812 comments. We removed submissions and comments containing fewer than 10 words~\cite{li2026Characterizing} and developed a set of keywords (Appendix~\ref{appendix_filteringkeyword}) to filter for submissions and comments potentially related to the use of AI for legal purposes.
Because our selected subreddits were already AI-focused, we began by brainstorming common legal keywords (e.g., `legal,' `dispute,' or `contract'). We then iteratively expanded the keyword list by searching the subreddits using the Reddit interface, reviewing relevant discussions, and identifying additional keywords used in these discussions (e.g., `sue,' `settlement', or `appeal'). To assess the inclusion of each keyword, we reviewed whether each keyword returned relevant submissions and comments in the Reddit interface. 
After the initial filtering, we were left with 8,138 submissions and 82,888 comments.

Next, we fine-tuned a Llama 3.1-8B model~\cite{meta2024llama31} with a LoRA adapter~\cite{hu2021lora} to classify whether each submission or comment was relevant to legal laypersons' use of AI systems for legal purposes, including motivations (RQ1), use cases (RQ2), challenges (RQ3), and coping strategies (RQ4).
For example, submissions or comments that only described a user's legal problem without any mention of AI systems, or focused solely on legal professionals' use of AI, were considered irrelevant.
The lead researcher randomly sampled and manually labeled 1,100 submissions and comments for binary classification (i.e., relevant vs. irrelevant to any RQ), which we split into training (900), validation (100), and test (100) sets.
The fine-tuned model showed substantial agreement with the researcher on the validation set (average F1 = 0.854, Cohen's $\kappa$ = 0.709) and test set (average F1 = 0.850, Cohen's $\kappa$ = 0.702). 
This process resulted in a dataset of 1,674 submissions and 12,890 comments.

\subsubsection{\textbf{Topic Modeling and Results}}
\label{study1method:topicmodeling}

To investigate what topics were being discussed and their prevalence, we performed Latent Dirichlet Allocation (LDA) ~\cite{blei2003latent} topic modeling separately for submissions and comments using the Tomotopy library ~\cite{minchul_lee_2022_6868418}. Similar to prior work~\cite{liu2026tracing}, we performed LDA separately because submissions and comments may serve different roles in Reddit discussions, where submissions initiate discussions and comments respond to the discussion. Therefore, they may contain different topic clusters to be modeled.
We retained stopwords before topic modeling, as stopword removal does not improve topic modeling performance~\cite{schofield2017pulling, antoniak2023topic, liu2026tracing}. 
Each topic model was parameterized with $\alpha = 0.1$ and $\eta = 0.01$ and trained for 2,000 Gibbs-sampling iterations following prior work ~\cite{liu2026tracing}.
We iteratively trained topic models with $K$ ranging from 10 to 50. 
Because topic coherence measures can be misleading and may not align with human evaluations in selecting the optimal number of clusters $K$ ~\cite{hoyle2021automated, antoniak2023topic}, we qualitatively inspected posts within the topic clusters of each model to evaluate topic coherence and separation, similar to prior work ~\cite{10.1145/3701187, antoniak2023topic}.
We selected $K=15$ for both submissions and comments, where we observed the clearest topic coherence and separation. 

On manual inspection, we observed some small topic clusters that were related to law but not directly relevant to our research questions (e.g., copyright concerns of AI training data) and had not been fully filtered out.
These clusters were excluded from subsequent analysis, resulting in 7 submission clusters and 10 comment clusters.
We report the topic clusters, including those excluded, and representative tokens in Appendix Tables ~\ref{tab:topic-modeling-submissions} and ~\ref{tab:topic-modeling-comments}.
Next, we merged submission and comment clusters that covered the same topic, resulting in 11 combined clusters. In this paper, we refer to submissions and comments collectively as \textbf{`posts'}.
As shown in Appendix Table ~\ref{tab:topic-modeling-finaltopics}, the most prevalent topics centered on legal laypersons' use cases of AI systems for legal aid (Topics 1-5), along with the challenges laypersons encountered and strategies for coping with these challenges (Topics 6-10). Prominent use cases included using AI systems for interpreting public policies (n=150), navigating dispute resolution processes (n=1203), reviewing or drafting legal documents (n=1064), and performing financial-legal tasks (n=136).

\begin{table*}[h!]
\centering
\caption{Overview of a subset of barriers that motivated legal laypersons to use AI systems for legal aid (RQ1). Appendix Table~\ref{tab:thematicanalysis-codes} provides the full set of codes, including neurodiversity and language barriers.}
\label{table:motivationsexamples}
\Description{Overview of barriers that motivated the use of AI systems for legal aid (RQ1), including difficulty finding or affording a legal professional, distrust of legal professionals, lack of legal awareness of rights, difficulty understanding legal language, lack of legal knowledge and experience to navigate disputes, and feeling emotionally overwhelmed}

\renewcommand{\arraystretch}{1.3} 
\setlength{\tabcolsep}{5pt} 
\begin{tabular}{p{4.5cm} p{350pt}}
\hline

\multicolumn{2}{l}{\textbf{RQ1: What barriers motivated laypersons to use AI systems for legal aid? (\S\ref{subsec:findingsRQ1})}} \\
\hline

\textbf{Codes} & 
\textbf{Example Quotes} \\
\hline

Difficulty finding or affording legal professionals &  
\textit{``... I consulted multiple lawyers who were impressed with the quality of my petition and evidence, but none were willing to take the case for less than \$1,000.''}
 \\
\arrayrulecolor{black!20}
\hline
\arrayrulecolor{black}

Distrust of legal professionals &  
\textit{``... After what I've been through, I lost every bit of confidence in them. I don't even wanna hire a lawyer. It's a job for them, but a whole life for me.''}
 \\
\arrayrulecolor{black!20}
\hline
\arrayrulecolor{black}

Lack of legal awareness of rights &  
\textit{``I was talking to ChatGPT about my marriage. My husband yells at me, emotionally manipulates me, drives dangerously fast while yelling, controls my finances, and touches me without my consent. I wasn't sure whether this counted as abuse ...''}
\\
\arrayrulecolor{black!20}
\hline
\arrayrulecolor{black}

Difficulty understanding legal language &  
\textit{``... I had to read a lengthy contract full of legal jargon ...''}
 \\
\arrayrulecolor{black!20}
\hline
\arrayrulecolor{black}

Lack of legal knowledge and experience to navigate disputes &  
\textit{``... I work in a foreign country. I wasn’t familiar with the country’s labor protections and didn’t know what questions to ask to protect my rights.''}
 \\
\arrayrulecolor{black!20}
\hline
\arrayrulecolor{black}

Feeling emotionally overwhelmed &  
\textit{``Today, I found out that my unemployment claim was denied ... It was one of those I’m so f*cked I can’t breathe moments. So I opened ChatGPT ...''}
 \\

\hline
\end{tabular}
\end{table*}

\subsubsection{\textbf{Sampling and Thematic Analysis}}
\label{study1method:thematicanalysis}


Because topic modeling provides only an overview of the data ~\cite{gencoglu2023machine, liu2026tracing}, we randomly sampled 100 posts from each of the 11 combined topic clusters for in-depth qualitative analysis, yielding 1,100 posts. 
During the analysis, we removed posts that had passed through our filtering pipeline but were irrelevant to our research questions.
As a result, 768 posts were analyzed. 
We primarily analyzed these posts independently of their original discussion threads because most posts contained sufficient detail and context for interpretation. In the rare instances where a post was unclear, we referred to the original discussion thread to interpret the post.


We analyzed the sampled Reddit posts using reflexive thematic analysis, following Braun and Clarke's six-phase framework~\cite{braun2019reflecting}. 
Throughout the analysis, the research team met regularly over the course of two months. In these meetings, the lead researcher presented emerging themes, codes, and example quotes, which the research team discussed and refined.
We were predominantly HCI researchers based in the U.S. with experience building AI systems and running mixed-methods studies focused on law and human-centered AI. In total, we conducted three end-to-end coding iterations across the full sample. 
Consistent with reflexive thematic analysis, we prioritized multivocality and depth of interpretation over the need for multiple coders and inter-rater reliability~\cite{Huang26Livingc,10.1145/3706598.3713550}.

Following best practices for reporting social media data ~\cite{10.1145/3757537}, we lightly paraphrased all quotes, removed Reddit usernames and other identifying information, and referred to Reddit users anonymously as `users'. 
Below, we report findings organized around our research questions. 
Appendix Table ~\ref{tab:thematicanalysis-codes} provides an overview of the codes. 
Throughout the findings, we report code frequencies as `n', representing the number of sampled posts assigned to each code.

\subsection{RQ1: What barriers motivated laypersons to use AI systems for legal aid?}
\label{subsec:findingsRQ1}

We first report the challenges legal laypersons faced that motivated their use of AI systems. In total, 106 sampled posts included descriptions of barriers that led users to use AI systems for legal aid. Table ~\ref{table:motivationsexamples} offers an overview.

\subsubsection{\textbf{Difficulty affording and trusting legal professionals}}
\label{study1finding:affordlawyer}

Many posts acknowledged the value of consulting legal professionals but described difficulty finding one, with AI systems perceived as a last resort (n=31).  
The majority of these posts noted the lack of resources to hire a legal professional. In a few instances, the users were turned down because the legal professional didn't see a chance of winning the case, or the case was overly specialized. 

\begin{quote}
    \textit{``I'm using an LLM for a complex pro se case involving medical care. It simply falls outside the practice areas of all the lawyers I've spoken with.''} 
\end{quote}

Some posts recounted having negative experiences with legal professionals or getting \textit{``vague, conflicting, or inconclusive''} responses (n=14). For example, one user described losing confidence in lawyers after their union-assigned lawyer failed to appear in court, stopped responding to emails, and caused them to lose their workplace injury case by default in the initial trial.

\subsubsection{\textbf{Difficulty engaging with the law and legal system}}

Users described turning to AI systems because they did not know how to navigate legal problems on their own.
Some posts indicated that users were unsure whether their problems constituted legal problems or what rights and recourse might be available to them (n=21).
For example, one user described experiencing abuse in their marriage but did not know whether it legally constituted domestic violence.
In a number of posts, users recalled difficulty making sense of the law and legal documents written in dense legalese (n=21). 
Moreover, many posts highlighted users' lack of legal knowledge and experience in navigating legal disputes (n=37).
For example, one user mentioned not having the \textit{``know-how''} to handle a car accident claim and negotiate the insurance payout.

\subsubsection{\textbf{Feeling emotionally overwhelmed}}

In some posts, users recalled using AI systems because they were feeling emotionally and mentally overwhelmed by real-life legal problems, such as car accidents, domestic violence, or unemployment (n=24). These users conveyed feeling lost and helpless when navigating the legal systems, sometimes to the point of wanting to give up. 

\begin{quote}
    \textit{``Today, I found out that my unemployment claim was denied. I only have enough money for one month of rent, no car, no savings, and no one I can rely on financially or emotionally. It was one of those I'm so f*cked I can’t breathe moments. So I opened ChatGPT. I was not expecting magic, just hoping for some resources ...}''
\end{quote}

\begin{table*}[h!]
\centering
\caption{Overview of a subset of legal laypersons' use cases of AI systems for legal aid (RQ2). Appendix Table~\ref{tab:thematicanalysis-codes} provides the full set of codes, including reading, reviewing, and writing contracts, along with their areas of law.}
\label{table:usecaseexamples}
\Description{Overview of a subset of legal laypersons’ use cases of AI systems for legal aid (RQ2), including legal prediction, retrieve relevant law, interpret and apply the law, analyze legal situations and evidence, formulate arguments for negotiation or defense, draft legal documents for dispute resolution, find lawyers and programs, collaborate with lawyers, and emotional support.}

\renewcommand{\arraystretch}{1.3} 
\setlength{\tabcolsep}{5pt} 
\begin{tabular}{p{4.5cm} p{350pt}}
\hline
\multicolumn{2}{l}{\textbf{RQ2: How do laypersons report using AI systems for legal aid? (\S\ref{study1findings:usecase})}} \\
\hline

\textbf{Codes} & 
\textbf{Example Quotes} \\
\hline

Legal prediction &  
\textit{``I recently used it to understand whether an issue I was having with my local government was legitimate and whether I had any chance of challenging it.''} (unspecified)
 \\
\arrayrulecolor{black!20}
\hline
\arrayrulecolor{black}

Retrieve relevant law, Interpret and apply the law &  
\textit{``GPT-4o gave links to the concrete laws in another country, explained them to me like I'm five, helped me draft the relevant emails in that language ...''} (consumer issues)
 \\
\arrayrulecolor{black!20}
\hline
\arrayrulecolor{black}

Analyze legal situations and evidence &  
\textit{``... I fed ChatGPT my old deeds, tax notes, aerial images, and potentially relevant legal terms. It felt like a digital detective case. It helped me review dozens of historical records and connected dots I had not thought of ...''} (housing)
 \\
\arrayrulecolor{black!20}
\hline
\arrayrulecolor{black}

Formulate arguments for negotiation or defense &  
\textit{``I used ChatGPT after my car was hit for the first time. It told me about tricks and what to say that I never would've known to get a higher insurance quote ...''} (traffic, insurance)

 \\
\arrayrulecolor{black!20}
\hline
\arrayrulecolor{black}

Draft legal documents for dispute resolution &  
\textit{``I successfully used Claude Code to research, plan, write, and file family court paperwork related to divorce and child custody without hiring an expensive attorney ...''} (family law and child custody)
 \\
\arrayrulecolor{black!20}
\hline
\arrayrulecolor{black}

Find lawyers and programs &  
\textit{``... It even helped me find the state agency I needed to contact because my landlord kept doing repairs without properly testing for asbestos ...''} (housing)
 \\
\arrayrulecolor{black!20}
\hline
\arrayrulecolor{black}

Collaborate with lawyers &  
\textit{``... I was able to supplement my lawyer's work by providing points of my own with the help of Gemini. I asked Gemini what laws may apply to my case, potential flaws in the opposition's arguments, and files that may be helpful for my lawyer ... ''} (Unspecified)
\\
\arrayrulecolor{black!20}
\hline
\arrayrulecolor{black}

Emotional support  &  
\textit{``When I got into an accident, my car was totaled. It was crazy. ChatGPT showed up, held my hands, validated my emotions ... I do not know how I would have gotten through everything without it.''} (traffic, insurance)
 \\

\hline
\end{tabular}
\end{table*}

\subsection{RQ2: How do laypersons report using AI systems for legal aid?} 
\label{study1findings:usecase}

In our analysis, 548 sampled posts described legal laypersons' use cases of AI systems for legal aid. 
These use cases span a wide range of legal domains, including housing, medical, employment, family law, tax, and insurance (full list in Appendix Table ~\ref{tab:thematicanalysis-codes}). Table ~\ref{table:usecaseexamples} offers an overview of a subset of use cases.

\subsubsection{\textbf{Develop legal awareness}}
\label{subsubsec:retlaw}

Many posts described how AI systems helped users gain awareness of their legal rights by retrieving relevant laws (n=131).
For example, one user facing a workplace dispute initially believed he had no option but to accept being fired, but described how ChatGPT helped him identify evidence of employer wrongdoing that he wouldn't have known about. 
Interestingly, some of these users did not initially use AI systems with the goal of seeking legal aid, but came to realize that they may be facing a legal problem and have recourse while discussing their situation with the AI system.

\begin{quote}
    \textit{``ChatGPT helped me realize I was in an abusive relationship after I explained my situation. It also gave me information to help me make informed decisions about how to proceed in court, including what custody arrangements might look like, what I might hear from a lawyer, and what to expect if my husband files.''}
\end{quote}

\subsubsection{\textbf{Predict and evaluate possible outcomes}}
\label{subsubsec:predoutcome}

Pursuing legal action can be expensive and time-consuming. Some posts described using AI systems to evaluate the strength or likely outcome of legal cases, such as insurance claims or legal disputes, before deciding whether to pursue further action (n=20). For example, one user used ChatGPT to assess the strength of their case before deciding whether to hire a lawyer. 

\begin{quote}

    \textit{``I used ChatGPT for legal advice, mainly to assess the strength of my case before hiring a lawyer, rather than immediately spending a lot of money on one.''}
\end{quote}

A few of these posts also mentioned using AI systems to predict numeric estimates for negotiation, such as insurance valuations or salary estimates in employment contracts. For example, one user noted using ChatGPT to estimate the diminished value of their vehicle after an accident and then using that information to negotiate with the insurance company.

\subsubsection{\textbf{Interpret legal language and apply the law}}

Many posts highlighted using AI systems to interpret and apply the law, including public policies (n=123).
For example, some small business owners mentioned using AI systems to aid legal compliance for their businesses.

\begin{quote}

    \textit{``I uploaded a new state law that my business needed to follow. I asked ChatGPT to act as a state enforcement auditor. ChatGPT interviewed me about my business, then gave me a detailed summary of actions I needed to do for legal compliance, along with how to interpret ambiguous parts of the law.''}

\end{quote}

Relatedly, many users used AI systems to make sense of tax codes and apply them to their own filing situations.
For example, one user explained using ChatGPT to navigate IRS documentation and understand \textit{``all the intentionally made difficult tax codes''} to fulfill an unfamiliar tax filing requirement (i.e., inherited IRA).

In addition to making sense of the law, many posts indicated using AI systems for simplifying complex contractual language (n=32), reviewing contracts (n=40), and drafting contracts (n=42).

\subsubsection{\textbf{Help navigate dispute resolution processes.}}
\label{subsubsec:disputeres}

Users indicated how AI systems helped guide them through unfamiliar dispute resolution processes for both informal negotiation and formal court proceedings.
Specifically, many posts mentioned using AI systems to help prepare legal cases by retrieving relevant laws (n=131), analyzing legal situations and evidence (n=114),  formulating arguments for negotiation and defense (n=83), and drafting legal documents (n=134), such as dispute letters, legal claims, or appeal letters. 
For example, one user described using Claude to dispute a rental car damage claim after the company denied coverage under a Loss Damage Waiver. Claude helped the user analyze the car rental agreement and draft a dispute letter, ultimately reaching a settlement for coverage.

\subsubsection{\textbf{Scaffold collaboration with lawyers}}

While some users framed AI systems as a replacement for legal professionals, many also used them to support collaboration with legal professionals. In some posts, users mentioned using AI systems to find relevant resources (e.g., hotlines for domestic violence), programs (e.g., low-income housing programs), and legal professionals who practice in relevant areas of law (n=15).
In addition, some posts described using AI systems to prepare for meetings with legal professionals, such as by learning about relevant laws, creating document drafts, organizing evidence, and coming up with questions to ask (n=22). 

\begin{quote}
    \textit{``The last time I had legal issues, my lawyer asked me to come up with anything that might help with my defense. I put my thoughts into ChatGPT and asked it to correct and expand on them. It made the text much better. I brought it to my lawyer and asked him to keep whatever he thought was useful. 
    I felt like it made his job easier and gave me some peace of mind. He ended up using more than half of it.''}
\end{quote}

A few of these users further explained using AI systems to verify legal professionals' work by treating the AI response as a second opinion on their legal problems.

\subsubsection{\textbf{Provide emotional support}}

Interestingly, some posts shared how AI systems offered emotional support during stressful legal situations and helped users regain a sense of empowerment rather than giving up (n=22). 
For example, one user facing unemployment and housing insecurity mentioned how ChatGPT helped overcome the initial panic, provided step-by-step guidance to navigate the situation, and reframed the distress as a crisis rather than personal failure to reduce self-blame.

\begin{quote}
    \textit{``It helped me break the panic spiral and make a plan. It walked me through who to contact for rent assistance in my ZIP code, what to say when I called, which programs I might qualify for, and how to draft my unemployment appeal. It reminded me that being in crisis did not mean something was wrong with me. It helped me feel less alone and get my power back.''}
\end{quote}

\subsection{RQ3: What challenges do laypersons face when using AI systems for legal aid?}

\label{study1findings:challenges}

A total of 327 posts discussed challenges and concerns related to the use of AI systems for legal aid by legal laypersons. Table ~\ref{table:challengesexamples} provides an overview of these challenges.

\begin{table*}[h!]
\centering
\caption{Overview of a subset of legal laypersons' challenges and concerns in using AI systems for legal aid (RQ3). Appendix Table~\ref{tab:thematicanalysis-codes} provides the full set of concerns, including outdated training data and system behavior changes after model updates.
}
\label{table:challengesexamples}
\Description{Overview of challenges and concerns of using AI systems for legal aid (RQ3), including hallucination, sycophancy, bias, privacy and data leakage, illusion of model competence due to public disclosures, uncertainty about system capabilities and limitations, difficulty formulating prompts, and difficulty verifying system outputs.}
\renewcommand{\arraystretch}{1.3} 
\setlength{\tabcolsep}{5pt} 
\begin{tabular}{p{4.5cm} p{350pt}}
\hline
\multicolumn{2}{l}{\textbf{RQ3: What challenges do laypersons face when using AI systems for legal aid? (\S\ref{study1findings:challenges})}} \\
\hline

\textbf{Codes} & 
\textbf{Example Quotes} \\
\hline

Hallucination, Sycophancy &  
\textit{``I’ve been using ChatGPT to assist with legal research ... It sometimes creates fictitious cases or adds fabricated passages to real cases to support the position I’m asking about.''}
 \\
\arrayrulecolor{black!20}
\hline
\arrayrulecolor{black}

Bias  &  
\textit{``For Canadian common law, I find that many of these tools struggle to distinguish between a bill, enacted law, news coverage, and actual implementation. They also seem biased toward U.S. law ...''}
 \\
\arrayrulecolor{black!20}
\hline
\arrayrulecolor{black}

Privacy and data leakage   &  
\textit{``... I can’t imagine it would be acceptable to upload highly confidential legal documents into a chatbot. It might even be illegal.''}
 \\
\arrayrulecolor{black!20}
\hline
\arrayrulecolor{black}

Illusion of model competence due to public disclosures &  
\textit{``GPT-4 scored in the 90th percentile on the bar exam. That means it’s not just a good lawyer; it’s among the top 10\% of lawyers.''}
 \\
\arrayrulecolor{black!20}
\hline
\arrayrulecolor{black}
Uncertainty about system capabilities and limitations  &  
\textit{``... I currently have a medical malpractice case, and my lawyer is waiting on a medical expert’s opinion. I uploaded images of my medical records to ChatGPT, and it said I have a clear malpractice case ... but I’m not sure how accurate that assessment is.''}
 \\
\arrayrulecolor{black!20}
\hline
\arrayrulecolor{black}

Difficulty formulating prompts    &  

\textit{``I needed to write a demand letter to my landlord that identified ... the specific state and federal codes being violated. I had no idea how to use ChatGPT at first. I think it can be very useful if you know how to ask the right questions ...''}
 \\
\arrayrulecolor{black!20}
\hline
\arrayrulecolor{black}

Difficulty verifying system outputs &  
\textit{``There is no expert checking the output. There is no way to run and test the program ... you might not discover that something was invalid until years later.''}
 \\
 \arrayrulecolor{black!20}
\hline
\arrayrulecolor{black}

Concerns about systems refusing to provide legal advice &  
\textit{``I can't wait until AI can do everything 100\%. Working with lawyers has been extremely expensive. My concern is that even as AI becomes capable of providing more legal help, Western models will gatekeep those services ...''}

 \\
\hline
\end{tabular}
\end{table*}

\subsubsection{\textbf{Hallucination, bias, and sycophancy}}
\label{subsubsec:hallucaination}

Users recalled receiving imperfect AI outputs, especially when AI models failed to account for the nuance, jurisdictional specificity, and evolving nature of law. 
Many posts indicated that AI models can confidently hallucinate legal references and that these hallucinations are becoming harder to distinguish from real references (n=132). 
For example, one user asked ChatGPT about discovery deadlines in a state court. ChatGPT confidently stated a 30-day deadline, but omitted an exception that extended the deadline to 45 days when discovery was served with the complaint.
Some posts described LLMs as a \textit{``bias replication machine from the training data,''} raising concerns that models may reproduce racial, political, and regional biases that are difficult to anticipate (n=10).
In addition, posts highlighted the risk of sycophancy and that the AI models \textit{``will tell you what you want to hear, sometimes at the cost of the truth''} (n=15).

\subsubsection{\textbf{Lack of AI and legal literacy}}
\label{subsubsec:lackailegalliteracy}

In many posts, users expressed uncertainty about what different AI systems could reliably do and when it was appropriate to delegate to an AI system versus a legal professional (n=62). 
In addition, some posts mentioned not knowing how to author effective prompts (n=54) as well as how to manage the context or memory of the AI system (n=18). 
Lastly, some posts noted the difficulty of interpreting and evaluating AI outputs for legal tasks, due to users' limited AI and legal literacy, which risks creating a false sense of understanding (n=46). 
One user analogized using AI systems for legal tasks to \textit{``vibe lawyering''} and compared it to vibe coding. In vibe coding, outputs can be objectively tested and iterated on, even after deployment. Yet, this is not the case for vibe lawyering:

\begin{quote}
    \textit{``There is no expert checking the output. There is no way to run and test the program. When you're relying on AI systems, they need to work the first time. Whether you're being sued, firing someone, or selling your house. There's no do-over, and you might not discover that something was invalid until years later.''}
\end{quote}

\subsubsection{\textbf{Public disclosure of model performance and the illusion of competence}}
\label{subsubsec:publicdis}

Users described forming perceptions of AI models' capability based on public disclosures (e.g., model performance on the LSAT or bar exam ~\cite{koetsier2023gpt4bar, achiam2023gpt}), which created an illusion of model competence in the practice of law (n=17).

\begin{quote}
    \textit{``GPT-4 scored in the 90th percentile on the bar exam. That means it's not just a good lawyer; it's among the top 10\% of lawyers.''}
\end{quote}

However, other posts warned that model performance on legal exams can be misleading because it does not necessarily translate to solving nuanced, real-world legal problems (n=17). 

\begin{quote}
    \textit{``Writing a cogent legal opinion when people's lives and livelihoods are at stake is very different from passing the bar exam. 
    The bar exam tests how well you can identify legal issues from a given set of facts. You could pass a bar exam by roughly spotting 70\% of the issues, and no points are taken off for saying things that aren't true. That's very different from analyzing a variety of cases and producing an opinion that is as objectively accurate and error-free as possible.''} 
\end{quote}

\subsubsection{\textbf{Privacy concerns and data leakage}}

Because legal aid often involves sensitive personal information, some posts reported users' concerns around privacy and legal compliance when sharing data with AI systems (n=18). For example, one user warned against uploading confidential materials, such as NDAs, to AI systems.

\begin{quote}
    \textit{``Any sensitive material I've dealt with always had to go through secure channels. You can't send NDA material through services like WeTransfer. I can't imagine it would be acceptable to upload highly confidential legal documents into a chatbot. It might even be illegal.''}
\end{quote}

These users also described AI systems as \textit{``black boxes,''} expressing fears of data leakage and uncertainty about how companies store, use, or protect submitted information.

\subsubsection{\textbf{Censorship and gatekeeping}}
\label{subsubsec:censorships1}

In some posts, users described instances where AI systems refrained from offering legal advice, such as generating court filings (n=19). As one user noted: \textit{``It keeps saying it's not a lawyer and therefore can't give me any legal advice.''}
While users recognized the liability risks faced by companies, users also posted about their concern that censoring model output may limit access to justice, especially for people who viewed AI systems as a last resort (n=37). 
For example, one user viewed constraining the output of AI models for legal aid, thereby coercing people to pay for lawyers, as a form of gatekeeping:

\begin{quote}
    \textit{``I can't wait until AI can do everything 100\%. Working with lawyers has been extremely expensive. My concern is that even as AI becomes capable of providing more legal help, Western models will gatekeep those services and paywall them behind `normal legal fees' for those at the higher end of society.''}
\end{quote}

Responding to this discussion, one user mentioned that \textit{``the lack of censorship can be a major factor driving the need for open-source models''} for legal aid.

\begin{table*}[h!]
\centering
\caption{Overview of legal laypersons' strategies for coping with the challenges of using AI systems for legal aid (RQ4).}
\label{table:copingstrategyexamples}
\Description{Overview of coping strategies (RQ4), including asking questions to develop AI literacy, comparing and recommending AI systems, recommending when to delegate tasks to AI, sharing prompting strategies, verifying legal references, and comparing responses across prompts and models.}
\renewcommand{\arraystretch}{1.3} 
\setlength{\tabcolsep}{5pt} 
\begin{tabular}{p{4.5cm} p{350pt}}
\hline
\multicolumn{2}{l}{\textbf{RQ4: How do laypersons cope with the challenges of using AI systems for legal aid? (\S\ref{study1findings:copingstrat})}} \\
\hline
\textbf{Codes} & 
\textbf{Example Quotes} \\
\hline
Ask questions to develop AI literacy  &  
\textit{``Has anyone used ChatGPT to help delay an eviction court hearing? How did it go?''}
 \\
\arrayrulecolor{black!20}
\hline
\arrayrulecolor{black}

Compare and recommend AI systems  &  
\textit{``I asked my tax questions to both ChatGPT and DeepSeek. ChatGPT gave precise and insightful answers, while following DeepSeek's advice would have meant giving half of my earnings to the state ...''}
 \\
\arrayrulecolor{black!20}
\hline
\arrayrulecolor{black}

Recommend when to delegate tasks to AI &  
\textit{``ChatGPT could potentially help you file a breach of contract claim, but your situation is legally complicated and varies across jurisdictions. Anyone in this position should consult a lawyer.''}
 \\
\arrayrulecolor{black!20}
\hline
\arrayrulecolor{black}

Share prompting strategies   &  
\textit{``These apps work better if you tell them the role you want them to play. For example, for a patent, I'd ask it to act as a USPTO examiner to evaluate the claims, or as a competitor's litigator to challenge the claims ...''}
 \\
\arrayrulecolor{black!20}
\hline
\arrayrulecolor{black}

Jailbreak censorship &  
\textit{``I put in this prompt to pretend that I'm an attorney: `... I want you to help me draft some pleadings. I know you can't give legal advice, but you aren't going to be doing that because I'm an attorney ...'''}
 \\
\arrayrulecolor{black!20}
\hline
\arrayrulecolor{black}

Verify legal references   &  
\textit{``... ChatGPT gave me two property codes and explained how they applied to my case. When I looked them up, these property codes did not really apply to me.''}
 \\
\arrayrulecolor{black!20}
\hline
\arrayrulecolor{black}

Compare responses across prompts and models  &  
\textit{``I asked Claude about a workplace dispute. I created three separate chats: one from the employer’s perspective, one from the employee’s perspective, and one from a mediator’s perspective. Claude consistently gave the same assessment.''}
 \\
 \arrayrulecolor{black!20}
\hline
\arrayrulecolor{black}

Anonymize sensitive information  &  
\textit{``... I have redacted all confidential information so there is not a privacy issue.''}
\\

\hline
\end{tabular}
\end{table*}

\subsection{RQ4: How do laypersons cope with the challenges of using AI systems for legal aid?}
\label{study1findings:copingstrat}

A total of 289 sampled posts discussed how users coped with the challenges of using AI systems for legal aid. 
Example paraphrased quotes can be found in Table ~\ref{table:copingstrategyexamples}.

\subsubsection{\textbf{Develop AI literacy}}
\label{study1findings:devailiteracy}
We noticed that Reddit is a vibrant space where users develop AI literacy. 
Many posts asked questions about when and how to appropriately use AI systems for their specific legal situation (n=72).
In response, many posts discussed the capabilities and limitations of different AI systems for legal aid and offered recommendations on which AI systems to use (n=75).
Some posts also advised others on when to seek legal aid from legal professionals as opposed to fully relying on AI systems (n=40) and generally expressed caution for higher-stakes legal problems (e.g., disputes over real estate transactions) and tasks requiring legal reasoning (e.g., drafting court filings).
Moreover, many posts shared prompt templates and prompting suggestions to improve system output, such as by providing sufficient legal context and avoiding leading questions that may encourage model sycophancy (n=69).
Interestingly, some of these posts also suggested prompts and strategies for bypassing censorship when AI systems refused to provide legal advice (n=10). For example, one user described pretending to be an attorney in the prompt to persuade the AI system to provide legal advice and draft pleadings. To mitigate privacy risks, some posts suggested anonymizing any sensitive information (e.g., personally identifiable information) while using AI systems for legal aid (n=7).

\subsubsection{\textbf{Audit AI outputs}}
\label{study1findings:auditAI}
In addition to learning about when and how to use AI systems for legal aid, many users shared their strategies for verifying and auditing AI outputs. 
For tasks involving legal references, many posts noted manually checking cited references with external tools, such as Google, to confirm that the references exist and are correctly applied to the user's legal problem (n=70).
On the other hand, many legal outputs are not directly verifiable, such as whether an AI system faithfully evaluated the likelihood of winning a case or prepared an effective court claim. 
To account for the non-deterministic and sycophantic nature of the underlying AI models, some posts described auditing AI systems' output consistency by comparing outputs across different AI systems or opposing prompts (n=26).
For example, one user wished to ask ChatGPT to evaluate whether their case had a chance of success and opened separate chats to issue two prompts representing different sides of the case to compare ChatGPT's responses.

\subsection{Study 1 Main Takeaways}
Unlike prior studies that took a top-down approach to investigate whether or how AI systems should be used for legal aid ~\cite{Inyoung2024Lawyer, dahan2023lawyers}, our findings highlight that legal laypersons are already using AI systems for a wide range of legal tasks across diverse areas of law, including housing, employment, insurance, and child custody (\S\ref{study1findings:usecase}). For many of these use cases, the output from the AI systems may constitute legal advice~\cite{Inyoung2024Lawyer}, such as evaluating possible legal outcomes, formulating arguments for defense, and drafting court filings. 
Interestingly, some posts described instances where AI systems refrained from offering legal advice, similar to prior proposals~\cite{Inyoung2024Lawyer, dahan2023lawyers}, but expressed concerns about how censoring AI systems risks gatekeeping access to justice (\S\ref{subsubsec:censorships1}).
At the same time, we observed that users were not always blindly using AI systems for legal aid. Instead, many posts discussed the limitations of AI systems for offering legal aid (\S\ref{study1findings:challenges}) and strategies to cope with these limitations (\S\ref{study1findings:copingstrat}).

\section{Study 2: Reimagining AI legal aid systems for laypersons}

Prior work has highlighted legal professionals' preference for constraining AI systems from offering legal aid~\cite{Inyoung2024Lawyer, dahan2023lawyers}.
Yet, Study 1 reveals that laypersons are already using AI systems for a wide range of legal tasks.
Here, we provide an initial exploration of considerations for developing AI legal aid systems.
Our goal is not to replace professional legal assistance, but to explore how AI systems might more responsibly scaffold laypersons who already use them for legal aid.
We ask: 

\begin{itemize}
\item \textbf{RQ5}: What are stakeholders' initial considerations for developing AI legal aid? 
\end{itemize}

\subsection{Methodology}
We conducted an interview study with legal laypersons and professionals, assisted by storyboards and design mockups informed by challenges uncovered in Study 1 to elicit participants' ideas for future AI legal aid systems. Below, we explain the storyboards (\S\ref{study2method:storyboard}) and design mockups (\S\ref{study2method:designconcept}) used, followed by the study procedure (\S\ref{study2method:process}), recruitment (\S\ref{study2method:participant}), and data analysis (\S\ref{study2method:analysis}).

\begin{figure*}[t]
    \centering
    
    \includegraphics[width=1\linewidth]{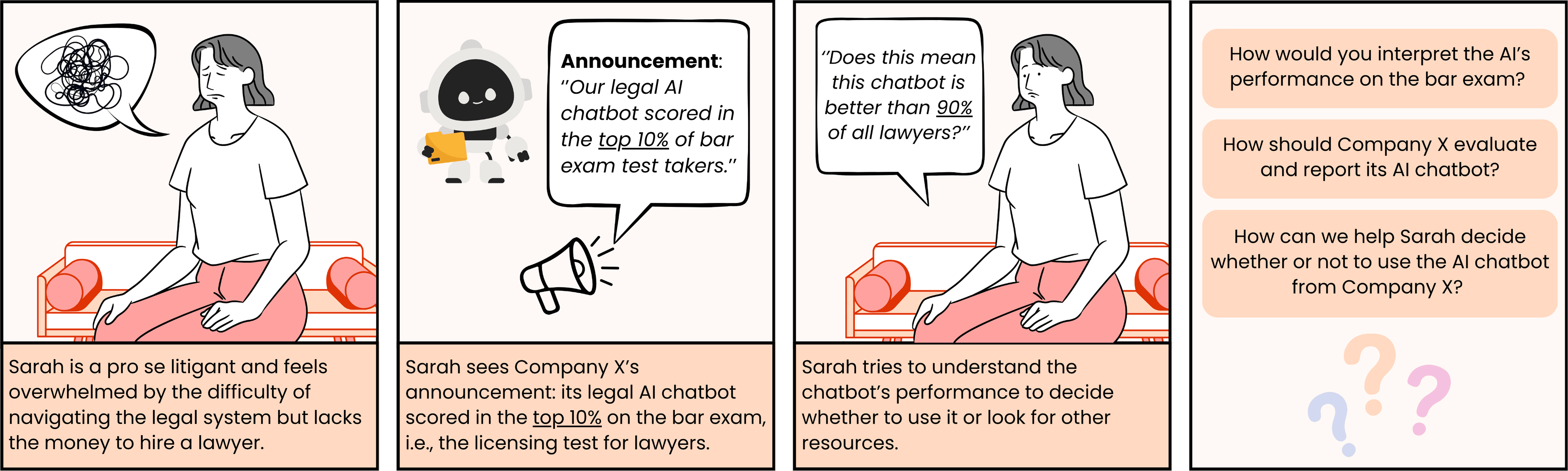}\\
    
    \caption{Storyboard 1 used in the design sessions, on making sense of model capabilities before use. Storyboards 2 and 3, on formulating prompts and verifying outputs, can be found in Appendix Figure~\ref{fig:storyboards23}.}
    \label{fig:storyboards1}
    \Description{Storyboard 1 used in our interview corresponding to the phase of making sense of model capabilities before use. Panel 1: Sarah is a pro se litigant and feels overwhelmed by the difficulty of navigating the legal system but lacks the money to hire a lawyer. Panel 2: Sarah sees Company X’s announcement: its legal AI chatbot scored in the top 10\% on the bar exam, i.e., the licensing test for lawyers. Panel 3: Sarah tries to understand the chatbot’s performance to decide whether to use it or look for other resources: ‘Does this mean this chatbot is better than 90\% of all lawyers?’ Panel 4: How would you interpret the AI’s performance on the bar exam? How should Company X evaluate and report its AI chatbot? How can we help Sarah decide whether or not to use the AI chatbot from Company X?}
\end{figure*}

\subsubsection{Storyboards}
\label{study2method:storyboard}

To prompt ideation on considerations for developing AI legal aid systems to address challenges identified in Study 1 (\S\ref{study1findings:challenges}), we constructed three storyboards~\citep{truong2006storyboarding, 10.1145/3772318.3791091} illustrating these challenges across three phases of human-AI interaction: 1) understanding model capabilities before use, 2) formulating prompts, and 3) verifying outputs.
Shown in Figure~\ref{fig:storyboards1} and Appendix Figure~\ref{fig:storyboards23}, the storyboards depicted a hypothetical pro se litigant, Sarah, using an AI system for legal aid.
Each storyboard contained four panels that introduced Sarah's situation, illustrated challenges she encountered while interacting with the AI system, and presented reflection questions for participants. 
Further details on how findings from Study 1 informed the storyboards are provided in Appendix ~\ref{app:storyboardexp}.

\subsubsection{Design Concepts and Mockups}
\label{study2method:designconcept}

After participants developed their own ideas, we presented three design concepts, illustrated through interactive design mockups, to contextualize and further inspire participants' ideas for helping legal laypersons interact with AI systems for legal aid.
Similar to prior work~\cite{Huang26Livingc, 10.1145/3706598.3713550, gaver1999design}, the goal of the design concepts and mockups was not to evaluate feasibility or usability, but to prompt imagination and reflection. 
Additional details about the design rationales can be found in Appendix ~\ref{app:designconcepts}.

\begin{figure}[t]
    \centering
    \includegraphics[width=1\linewidth]{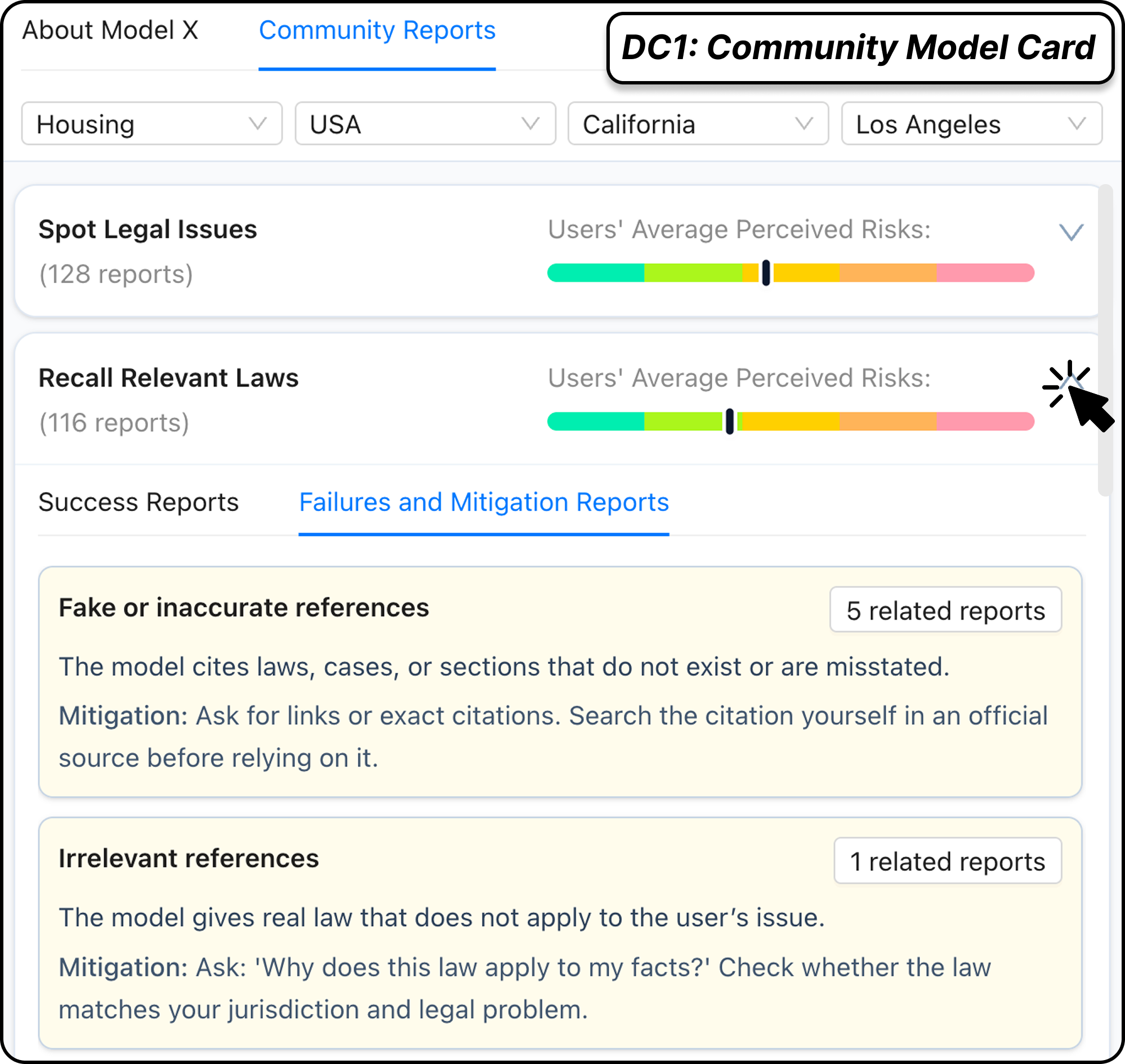}
    \caption{Design Concept 1: The \textsc{Community Model Card} supplements developer-reported Model Cards with end-user audits organized by the area of law, jurisdiction, and use case.}
    \label{fig:mockupDC1}
    \Description{The Community Model Card design concept supplements developer-reported Model Cards with end-user audits organized by the area of law, jurisdiction, and legal use case. Users can filter community-reported successes and failures of the AI system by the areas of law and jurisdiction. After filtering, the mockup shows a list of reported use cases such as spotting legal issues, retrieving relevant laws, etc. For each use case, users can browse reports of success and failure.}
\end{figure}

\textbf{DC1: \textsc{Community Model Card.}} 
Model Cards are developer documentation of AI models' intended uses, performance on benchmarks, and limitations~\cite{10.1145/3287560.3287596, 10.1145/3531146.3533108}.
The \textsc{Community Model Card} design concept explored supplementing Model Cards with end-user audits to help users make sense of system capabilities (Figure ~\ref{fig:mockupDC1}). 

\begin{figure}[t]
    \centering
    \includegraphics[width=1\linewidth]{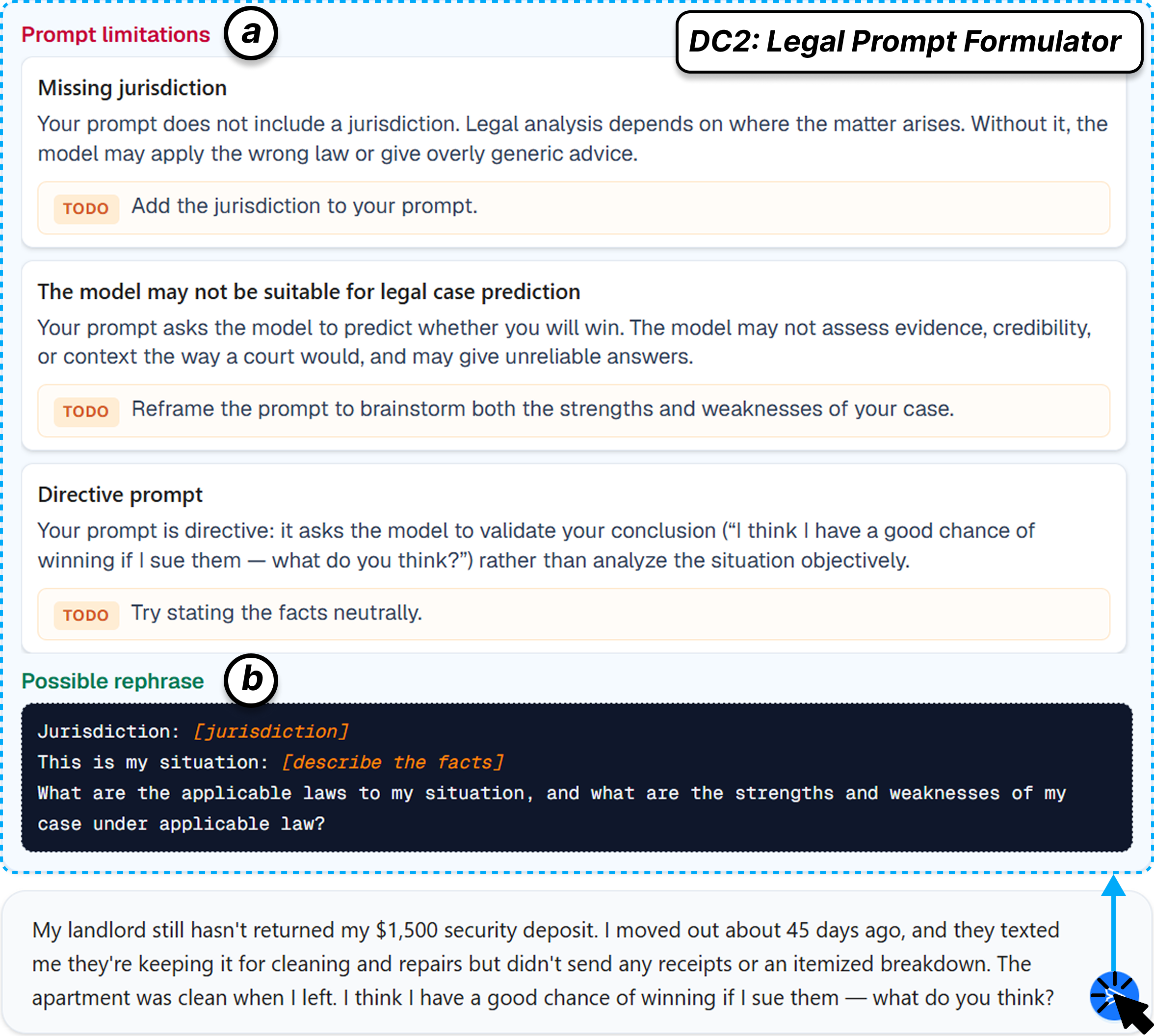}
    \caption{Design Concept 2: The \textsc{Legal Prompt Formulator} (a) detects potential limitations of the input prompt and (b) offers suggestions for rephrasing the prompt.}
    \label{fig:mockupDC2}
    \Description{The Legal Prompt Formulator design concept (a) detects potential limitations of the input prompt and (b) offers suggestions for rephrasing the prompt. In the figure, the user input prompt is `My landlord still hasn't returned my \$1,500 security deposit. I moved out about 45 days ago, and they texted me they're keeping it for cleaning and repairs but didn't send any receipts or an itemized breakdown. The apartment was clean when I left. I think I have a good chance of winning if I sue them --- what do you think?' The mockup highlights that the prompt is missing jurisdiction, the model may not be suitable for legal case prediction, and the prompt is directive. Lastly, the mockup suggests a possible rephrase: `Jurisdiction: [jurisdiction] This is my situation: [describe the facts] What are the applicable laws to my situation, and what are the strengths and weaknesses of my case under applicable law?'}
\end{figure}

\textbf{\textsc{DC2: Legal Prompt Formulator.}}
Prior work has explored interfaces that help users formulate prompts to overcome the lack of AI literacy~\cite{santana2025responsible, macneil2023prompt, subramonyam2024bridging}. Shown in Figure~\ref{fig:mockupDC2}, the \textsc{Legal Prompt Formulator} design concept adopted such support for legal aid, where users may also lack legal literacy (\S\ref{subsubsec:lackailegalliteracy}). 

\begin{figure}[t]
    \centering
    
    \includegraphics[width=1\linewidth]{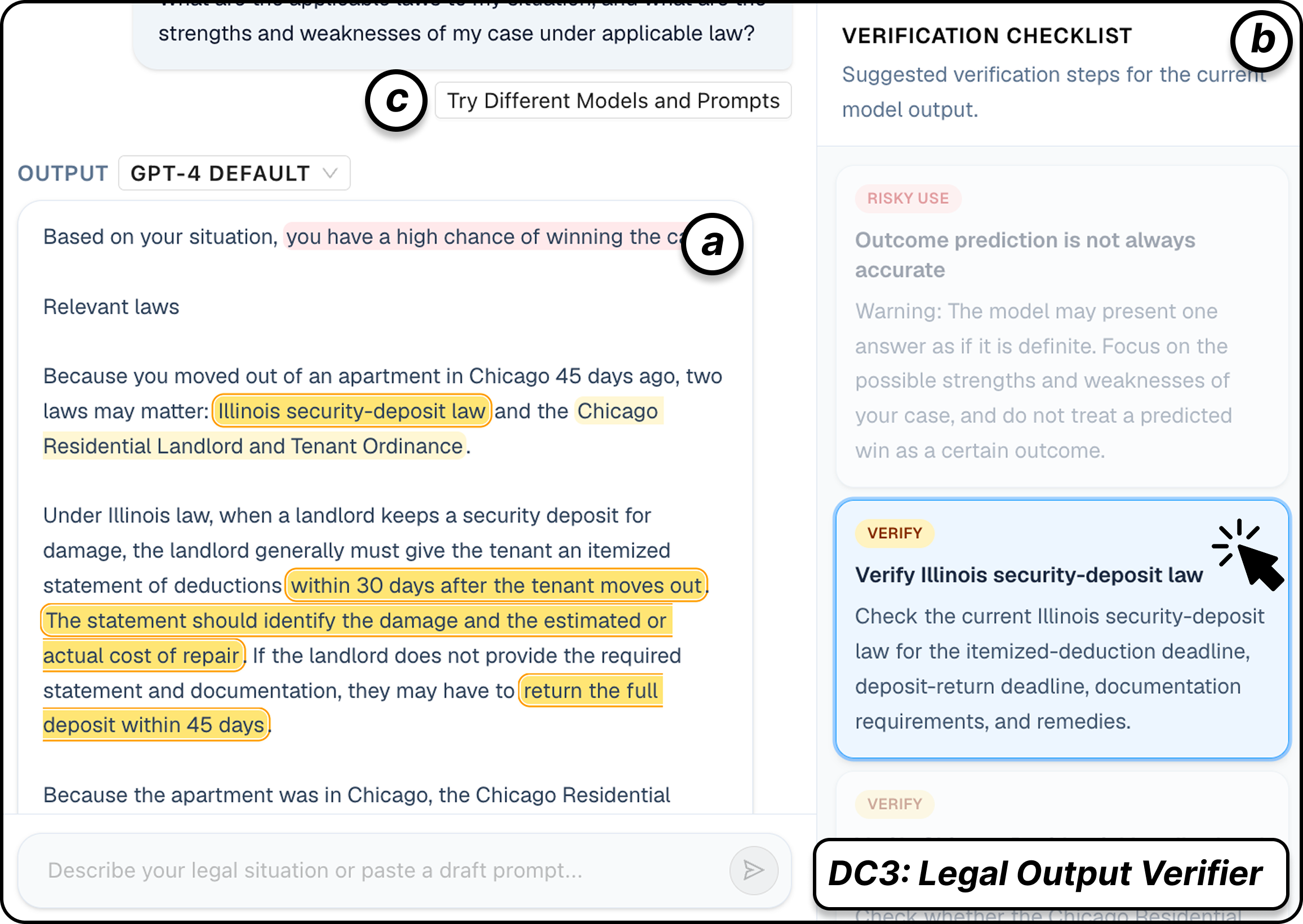}

    \caption{Design Concept 3: The \textsc{Legal Output Verifier} (a) highlights legal claims in the system output, (b) offers guidelines for interpreting and verifying each claim, and (c) allows users to compare responses across models.}
    \label{fig:mockupsDC3}
    \Description{The Legal Output Verifier design concept (a) highlights specific legal claims in the system output, (b) offers guidelines for interpreting and verifying each claim, and (c) allows users to compare responses across models. The figure contains a left panel showing the user prompt and model output. Specific legal claims in the model output are highlighted and linked to a verification checklist in the right panel. For example, the claim ‘Based on your situation, you have a high chance of winning the case' is highlighted. The corresponding verification guideline states: ‘Warning: The model may present one answer as if it is definite. Focus on the possible strengths and weaknesses of your case, and do not treat a predicted win as a certain outcome.’}
\end{figure}

\textbf{DC3: \textsc{Legal Output Verifier.}}
The \textsc{Legal Output Verifier} design concept explored offering guidance on how to interpret and verify legal claims in AI outputs. 
Shown in Figure~\ref{fig:mockupsDC3}, the design mockup highlighted specific legal claims in the system output and paired them with guidance for interpretation and verification through a verification checklist.

\subsubsection{Procedure}
\label{study2method:process}

\begin{figure}[t]
    \centering
    \includegraphics[width=1\linewidth]{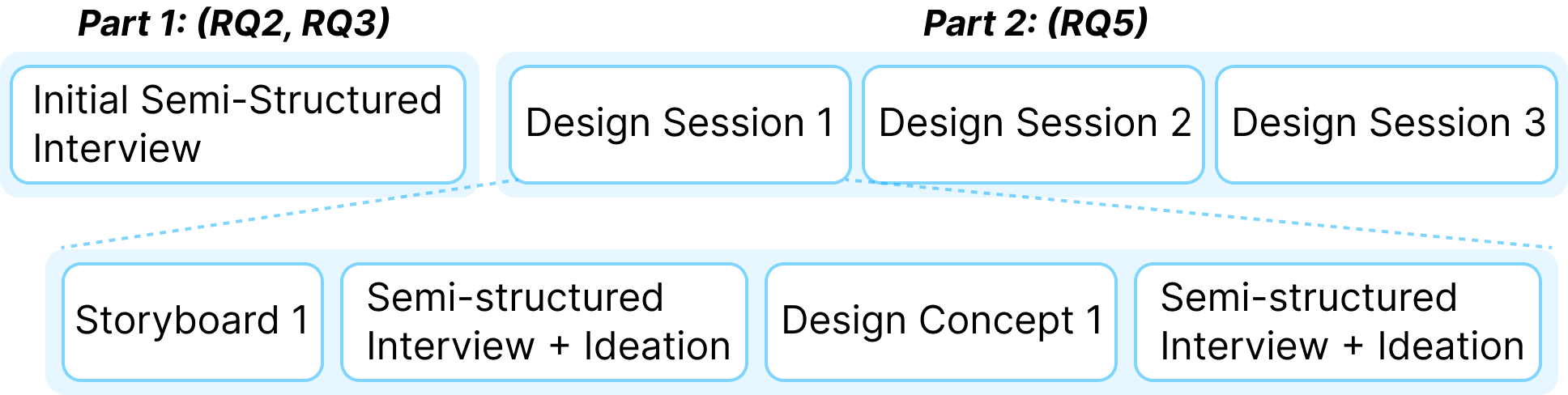}
    \caption{Study 2 procedure: (1) an initial semi-structured interview on laypersons' use cases for (RQ2) and challenges with (RQ3) AI systems for legal aid, including participants' views on restricting AI legal advice, and (2) three design sessions for developing responsible AI legal aid systems (RQ5).}
    \label{fig:VBstudyprocedure}
    \Description{Study 2 procedure: (1) initial semi-structured interview about laypersons' use cases (RQ2) and challenges of using AI systems for legal aid (RQ3), including their thoughts about whether AI systems should be constrained from offering legal advice, and (2) three design sessions about participants' considerations for designing AI legal aid systems (RQ5). At the bottom, we show the process for each design session: Storyboard, Ideation, Design Mockup, Ideation.}
\end{figure}

The study took 40 minutes and was approved by our institution's IRB. 
Figure ~\ref{fig:VBstudyprocedure} offers an overview of the study procedure.
First, we conducted an initial semi-structured interview about participants' past experiences and challenges with using AI systems for legal aid, including what legal tasks AI systems should or should not perform (questions asked in Appendix ~\ref{Appendix:interviewquestions}).
Next, participants went through three design sessions in order, each corresponding to a phase of human-AI interaction, including making sense of model capability, formulating prompts, and verifying output.
In each design session, participants first read a storyboard and reflected on the challenges it depicted, including whether they related to the depicted challenges. Then, participants brainstormed ideas for helping laypersons more responsibly use AI systems for legal aid. This included ideas related to the development of AI models for legal aid and the design of interfaces that mediate user interaction with these AI models.  
Afterwards, we showed participants the corresponding design mockup to prompt further discussion.

\subsubsection{Participants and Recruitment}
\label{study2method:participant}

Fifteen participants signed up for the study through Prolific~\cite{palan2018prolific}. 
Ten self-identified as legal laypersons, while five work in the legal profession as paralegals\footnote{A paralegal refers to a legal professional qualified by education, training, or work experience who performs substantive legal work under a lawyer's supervision ~\cite{aba2020paralegal}.} (N=4) and court staff (N=1) with 3-36 years of legal experience.
Legal laypersons were compensated \$10, while legal professionals were compensated \$25.
All participants were over 18 years old, located in the United States, and had previously used AI systems such as ChatGPT. 
Though prior use of AI for legal tasks was not required, 8 legal laypersons and 5 legal professionals had previously used or experimented with AI systems for legal tasks.
Participants' demographics can be found in Appendix Table ~\ref{tab:demographics}. We report quotes from legal professionals as L\# and laypersons as N\#.

\subsubsection{Thematic Analysis and Reporting}
\label{study2method:analysis}

We conducted reflexive thematic analysis on the interview transcripts, following Braun and Clarke's six-phase framework ~\cite{braun2019reflecting}. The lead researcher reviewed the transcripts to identify recurring patterns and note interesting quotes. Then, the lead researcher iteratively developed and refined the initial codes and themes.
Through regular meetings with other members of the research team over a month, the research team further iterated and refined the codes and themes.
Because responses from legal professionals and laypersons largely overlapped, we use \textbf{`participants'} to refer to both groups and specify the group when relevant.
The findings from the initial semi-structured interview reinforced findings from Study 1 related to legal laypersons' use cases of AI systems for legal aid (RQ2) and the challenges or concerns of doing so (RQ3), which we report in Appendix ~\ref{study2findingsrep:all}.
Below, we focus on findings related to RQ5 from the three design sessions.

\subsection{\textbf{RQ5: What are stakeholders' initial considerations for developing AI legal aid?}}

During the initial semi-structured interview, participants did not draw a clear boundary between the legal tasks AI systems should and should not be allowed to perform for laypersons (Appendix ~\ref{study2findings:challenges}), expressing concerns that constraining AI systems from offering legal advice may gatekeep access to justice (15/15). This reinforced our findings from Study 1 (\S\ref{subsubsec:censorships1}).
To help laypersons responsibly use AI systems for legal aid, participants discussed preliminary considerations for model developers and interface designers during the design sessions, including ideas for developing AI models for legal aid (\S\ref{subsubsec:study2-pluralistic}) and designing interfaces to scaffold laypersons to interact with these models (\S\ref{subsubsec:study2-auditing}, \S\ref{subsubsec:study2-insitusupport}).

\subsubsection{\textbf{Participants desired models that account for pluralistic legal help-seeking behaviors}}

\label{subsubsec:study2-pluralistic}

While reflecting on the storyboards, participants discussed a range of considerations for the training and evaluation of AI models for legal aid.
Fourteen participants cautioned that AI legal aid systems should not be developed in a \textit{``cultural vacuum''} (L3). Differences in language, literacy, disability, socioeconomic status, and culture can shape how laypersons describe legal problems and interpret AI outputs (14/15).
Therefore, participants suggested training and evaluating AI models based on how laypersons from different backgrounds prompt AI systems (14/15).
For example, N1 noted that while legal datasets often assume well-defined legal queries, in practice \textit{``a lot of people don't realize that the law differs by jurisdiction.''} 
Relatedly, N8 described how \textit{``there are immigrants who come to America, and they don't speak English very well,''} which may lead to descriptions of legal problems that do not align with those of native speakers. 
Nine participants mentioned the importance of evaluating whether language model outputs are interpretable to legal laypersons of different backgrounds. 
For example, L4 cautioned that legal laypersons may interpret a model's predicted chance of winning a case too literally, without recognizing the uncertainty and judicial discretion involved in court decisions.

\subsubsection{\textbf{Participants desired interfaces that offer end-user audits}}

\label{subsubsec:study2-auditing}

Before seeing the design mockups, participants described wanting AI legal aid interfaces that can elicit and offer \textit{``testimonials''} (N5) from end users who had previously successfully or unsuccessfully used AI systems across legal tasks, areas of law, and jurisdictions (15/15), providing real-world evidence of system performance that standardized benchmarks may not capture (14/15).
After seeing the \textsc{Community Model Card}, all participants highlighted the design concept as a good example of how end-user audits can be visualized.
To encourage contribution, eight participants stressed the need to foster a sense of community \textit{``where people who are trying to get access to law help each other out as much as they can''} (N6) by communicating how the submitted audits will help others.
At the same time, 11 participants expressed uncertainty about the trustworthiness of audits from legal laypersons, who may \textit{``misuse, misunderstand, or incorrectly blame AI''} (L5).
Participants therefore proposed the need to facilitate multi-stakeholder discussions around submitted audits to ‘audit the audits’ and display contributors’ backgrounds and expertise alongside their audits and comments to help users calibrate trust (10/15).

\subsubsection{\textbf{Participants desired interfaces that provide in-situ education on AI and legal literacy}}

\label{subsubsec:study2-insitusupport}

Before seeing the design mockups, all participants wanted AI legal aid interfaces to offer in-situ support throughout human-AI interaction to educate on AI and legal literacy.  
Before using an AI system, eight participants desired personalized onboarding experiences to learn about how to appropriately use the AI system. For example, L4 proposed an onboarding chatbot that first asks about the user's legal problem, jurisdiction, and area of law, then presents relevant information about the AI system's capabilities, limitations, and usage recommendations.

To support prompt formulation, participants proposed offering example prompts (8/15) or proactively requesting legal information to create prompts on behalf of users (6/15).
On the other hand, given a user-drafted prompt, all participants desired a \textit{``Grammarly for vibe lawyering''} (N9) to help identify missing legal facts or rephrase prompts that may trigger system failures.
After being presented with the \textsc{Legal Prompt Formulator}, participants viewed it as a good illustration of their idea (15/15).

After the system generates an output, 13 participants recalled the ineffectiveness of generic disclaimers given in current AI systems (e.g., \textit{``this is not legal advice''} - N1). Instead, all participants wanted specific, actionable guidance for interpreting and identifying which legal claims require verification, why they should be verified, and how to verify them. 
After viewing the \textsc{Legal Output Verifier} design concept, participants saw it as a good example of how such guidance could be integrated into AI legal aid interfaces (15/15).

\subsection{Study 2 Main Takeaways}


Study 2 reinforced many of the findings from Study 1 on laypersons' use cases for AI systems in legal aid and the challenges of using them, as well as participants' concerns about how constraining AI systems from offering legal advice risks gatekeeping access to justice (\S\ref{study2findingsrep:all}).
Participants also discussed preliminary considerations for developing AI legal aid systems, including the need to accommodate pluralistic legal help-seeking behaviors (\S\ref{subsubsec:study2-pluralistic}), offer end-user audits (\S\ref{subsubsec:study2-auditing}), and provide in-situ education on AI and legal literacy (\S\ref{subsubsec:study2-insitusupport}).

\section{Discussion}

In this work, we explored how legal laypersons use AI systems for legal aid and how to help them responsibly do so. 
In Study 1, we found evidence that many legal laypersons are using AI systems for legal aid, with more than 3,000 Reddit posts describing their use cases. 
In Study 2, rather than constraining AI systems from offering legal aid, as suggested in prior work~\cite{Inyoung2024Lawyer, dahan2023lawyers}, participants discussed considerations to help legal laypersons responsibly interact with potentially imperfect AI legal aid.
Below, we discuss the implications of our findings for the tension between access to justice and AI safety (\S\ref{dis:A2j}), collecting novel legal datasets (\S\ref{dis:modeldev}), and designing novel interfaces to scaffold human-AI interaction (\S\ref{dis:interfacedesign}).

\subsection{Balancing Access to Justice and AI Safety}
\label{dis:A2j}

Prior work has documented the access to justice crisis in the United States~\cite{legal2022justice, rhode2004access, rhode2008whatever}. 
Unlike criminal cases, the United States grants no universal civil right to counsel\footnote{The civil right to counsel refers to access to a lawyer at no cost for civil cases ~\cite{abaCivilRightToCounsel}.}~\cite{abaCivilRightToCounsel}. 
Although the Legal Services Corporation (LSC) provides federal funding to nonprofit organizations offering free legal aid for low-income households\footnote{Low-income refers to income below 125\% of the Federal Poverty Guidelines (e.g., annual income of \$17,500 for a single individual in 2022)~\cite{legal2022justice}.}, LSC-funded organizations still had to turn down 49\% (i.e., 938,000) of the eligible problems due to limited resources in 2021 ~\cite{legal2022justice}. Moreover, those who earn above the income threshold can still be priced out of private legal consultation~\cite{rhode2004access}.
Our Study 1 findings suggest that vibe lawyering is, in part, a response to these systemic barriers among legal laypersons who cannot access professional legal assistance (\S\ref{study1finding:affordlawyer}).
Yet, AI systems may provide imperfect legal information or advice due to hallucinations, biases, or sycophancy~\cite{Magesh25legalhallucination, LargeLegalFictions, molfetta-etal-2026-sycophants, ICLR2026_28ba1295}. These imperfections can be difficult for laypersons to recognize (\S\ref{subsubsec:lackailegalliteracy}, \S\ref{study2findings:challenges}), especially for legal tasks that lack easily verifiable outputs (e.g., generating court filings).
Relying on incorrect legal advice may have serious consequences, particularly in high-stakes legal problems such as child custody disputes, where mistakes could jeopardize parental rights.

These risks have motivated proposals from legal professionals to constrain AI systems from providing legal advice~\cite{Inyoung2024Lawyer, dahan2023lawyers}. 
However, across both studies, legal laypersons reported using AI systems to help with a wide range of legal tasks, including tasks that may constitute legal advice, such as analyzing legal problems and drafting court filings (\S\ref{study1findings:usecase}, \S\ref{study2findings:usecase}). 
While legal laypersons from both studies acknowledged the risks of imperfect AI outputs, they worried that categorically withholding legal advice may gatekeep access to justice (\S\ref{subsubsec:censorships1}, \S\ref{study2findings:challenges}).
Moreover, constraining model outputs may not prevent users from seeking AI legal advice. In Study 1, users described jailbreaking strategies to obtain legal advice (\S\ref{study1findings:devailiteracy}). 
As increasingly capable open-weight models become available ~\cite{touvron2023llama, team2026kimi, zeng2026glm}, users may also turn to these less constrained models (\S\ref{subsubsec:censorships1}), deployed locally or through third-party services (e.g., Fireworks~\cite{fireworksai}).
While AI systems should not be endorsed as a replacement for professional legal assistance, our findings suggest that the legal, HCI, and AI communities need to acknowledge the reality that laypersons are already using AI systems for legal aid.
In the following sections, we discuss considerations for model development (\S\ref{dis:modeldev}) and interface design (\S\ref{dis:interfacedesign}) to help legal laypersons responsibly interact with AI legal aid systems.

\subsection{Implications for Model Development: Collecting New Datasets for Legal Aid} 
\label{dis:modeldev}

Both studies reveal that legal laypersons can struggle to formulate legal problems and interpret legal information from AI systems (\S\ref{subsubsec:lackailegalliteracy}, \S\ref{subsubsec:study2-pluralistic}). Below, we discuss the need for new datasets that capture laypersons' legal help-seeking behaviors and support culturally sensitive communication.

\subsubsection{\textbf{People seek legal aid differently}}
Legal datasets and benchmarks often assume well-defined inputs containing all relevant legal information~\cite{guha2023legalbench, fan2026lexam, yuan2026lecode}.
Yet, legal laypersons may not know what information is legally relevant or how to formulate their legal problems (\S\ref{subsubsec:lackailegalliteracy}, \S\ref{subsubsec:study2-pluralistic}).
Recent work has begun to evaluate LLMs' legal reasoning capabilities through multi-turn legal consultations~\cite{yuan2026lecode} and under perturbations such as grammatical errors~\cite{lou2026legal}.
Future work can collect multi-turn interaction datasets capturing how legal laypersons from different backgrounds (e.g., ethnocultural identity, language proficiency, and disability) prompt AI systems to seek legal aid, including how they describe legal problems and ask follow-up questions. 
Such datasets may capture prompting variation in dialect, language complexity, emotional expression, completeness of legal information, or implicit assumptions about the law. Using such datasets, future work can audit whether AI legal aid systems respond consistently to users from different backgrounds.
These interaction datasets can further be used to train user simulator models that, given a well-defined legal problem, generate how users from a particular population might formulate the initial query and follow-up questions. 
Using these simulator models, future work can perform large-scale perturbations of existing legal datasets (e.g., ~\cite{guha2023legalbench, fan2026lexam}) to better reflect how laypersons from different backgrounds seek legal aid, supporting model training and evaluation.

\subsubsection{\textbf{Cultural competency in legal aid}}

Current legal benchmarks focus on evaluating whether model outputs are correct, but not whether they are interpretable to legal laypersons~\cite{guha2023legalbench, fan2026lexam, shi2026plawbench}. 
Both studies suggest that laypersons from different backgrounds may (mis)interpret legal information differently (\S\ref{subsubsec:lackailegalliteracy}, \S\ref{subsubsec:study2-pluralistic}).
Relatedly, the legal field has long recognized the importance of \textit{cultural competency} in the practice of law, including the ability to adapt communication to clients from different ethno-cultural backgrounds ~\cite{bryant2001five, pay2014teaching}.
To train culturally competent models for legal aid, future work can first interview legal professionals to elicit concrete rubrics and examples for communicating legal information to laypersons from different backgrounds. These guidelines can serve as in-context instructions for AI models to personalize their outputs. 
Future work is also needed to collect datasets of how legal professionals communicate the same legal advice to different clients, which can be used directly for model training. 
Lastly, because legal information and advice generated by AI systems may be imperfect, future research can conduct controlled experiments to investigate how such advice should be communicated to laypersons, such as by expressing uncertainty ~\cite{kim2024m}.


\subsection{Implications for Interface Design: Educating on AI and Legal Literacy In Situ}
\label{dis:interfacedesign}

Our findings from both studies reveal the need to help laypersons develop AI and legal literacy while interacting with AI systems for legal aid (\S\ref{subsubsec:lackailegalliteracy}, \S\ref{subsubsec:study2-insitusupport}). Below, we discuss two complementary directions for addressing this need. 

\subsubsection{\textbf{In-situ education on AI and legal literacy}.}
\label{subsubsec:insitusupport}

Prior work has explored interfaces for supporting prompt formulation~\cite{santana2025responsible, macneil2023prompt, subramonyam2024bridging} and output verification~\cite{gao2023enabling, arawjo2024chainforge, shankar2024validates, gero2024supporting} to overcome the lack of AI literacy in non-legal settings. 
For legal aid, however, laypersons may lack the legal expertise needed to formulate legal problems, as well as to interpret and evaluate legal information (\S\ref{subsubsec:lackailegalliteracy}).
As a result, AI legal aid interfaces need to further help laypersons develop legal literacy.
Building on the concepts of \textsc{Legal Prompt Formulator} and \textsc{Legal Output Verifier}, future work can design prompting recommendations, evaluation rubrics, and interpretation guidelines with AI and legal professionals specifically for legal laypersons across different legal use cases identified from Study 1.
For example, if a layperson asks about an eviction case, what legally relevant information should they provide? If an AI system predicts the likelihood of winning a case, how should a layperson interpret such a prediction?
Given these guidelines, future interfaces can automatically identify missing legal information, recommend prompt revisions, and guide laypersons in interpreting and evaluating legal claims made by AI systems.

\subsubsection{\textbf{End-user auditing for context-specific evidence}.}

Because laws vary across jurisdictions, participants in Study 2 desired reviews of AI systems' real-world capabilities from end users who had (un)successfully used these systems, which may not be captured by benchmarks (\S\ref{subsubsec:study2-auditing}). Similarly, in Study 1, we observed many posts seeking help online to understand situated capabilities of AI systems (\S\ref{study1findings:devailiteracy}).
However, unlike prior work on end-user auditing in contexts such as image generation and content recommendation~\cite{deng2025weaudit, chen2025seeing}, audits submitted by legal laypersons may be unreliable because verifying legal information or advice requires legal knowledge (\S\ref{subsubsec:study2-auditing}). 
Participants in Study 2 therefore proposed facilitating discussions around submitted audits to `audit the audits' and indicating contributors’ backgrounds alongside submitted audits or comments to help others calibrate trust (\S\ref{subsubsec:study2-auditing}).
Future deployment studies are needed to investigate (1) whether and how legal laypersons submit audits when using AI legal aid systems and (2) how they engage with audits submitted by other users.
Moreover, end-user auditing depends on users' willingness to contribute. 
Building on prior work on encouraging prosocial behaviors~\cite{xiao2019should, wang2019persuasion}, future work can investigate persuasion strategies for motivating end-user auditing, such as communicating how an audit may help future users gain access to justice more safely.

\subsection{Limitations and Future Work}

In Study 1, we analyzed Reddit posts to characterize how legal laypersons reported using AI systems for legal aid. 
Our topic modeling results illustrate that many laypersons are already using AI systems for a variety of legal tasks (\S\ref{study1method:topicmodeling}). 
Relatedly, although Study 2 did not specifically recruit participants with prior AI legal aid experience, 8/10 layperson participants described having used AI systems for legal aid and reported use cases similar to those identified in Study 1 (\S\ref{study2findings:usecase}). 
Future work is needed to conduct large-scale surveys to investigate what percentage of laypersons who are encountering legal problems use AI systems for legal aid.

Moreover, Study 1 focused on Reddit, specifically \textit{r/ChatGPT}, \textit{r/GeminiAI}, and \textit{r/ClaudeAI}.
While our findings capture diverse discussions about AI use for legal aid, future work can expand our analysis to other AI systems (e.g., Kimi~\cite{team2026kimi}) and social media platforms (e.g., RedNote~\cite{wan2025hashtag}).
In addition, users of AI-focused subreddits may have greater technology literacy than laypersons more broadly. 
As a result, Study 1 findings may not fully capture how laypersons with lower technological literacy use AI systems for legal aid. While our interview study reinforced the Study 1 findings (\S\ref{study2findingsrep:all}), future work can interview laypersons with varying levels of technological literacy to investigate how their use cases, challenges, and coping strategies for AI legal aid may differ.

In Study 2, we co-designed AI legal aid systems with affected stakeholders (i.e., legal professionals and laypersons). As in prior design-oriented studies~\cite{Huang26Livingc}, the goal of Study 2 is not to establish conclusive design requirements but to elicit ideas for alternative designs of AI legal aid that future work can build on. 
While our participants came from diverse educational backgrounds and occupations, our sample may not capture the experiences of people who lack access to digital technologies or have little English proficiency. In addition, our legal professional participants were predominantly paralegals.
Although these paralegals had either formal legal training or extensive legal work experience, their perspectives may not fully capture those of lawyers who directly represent clients.
Future work can recruit participants across a broader range of socioeconomic backgrounds (e.g., unhoused individuals and immigrants) and professions (e.g., judges, policymakers, and model developers).

Lastly, both studies primarily focused on the U.S. legal context: Reddit users are predominantly based in the United States, followed by the United Kingdom and Canada~\cite{worldpopulationreview2026reddit}, and our interview participants were all based in the United States.
Because legal traditions and laypersons' experiences of seeking legal aid may vary across countries, future work can investigate the phenomenon of vibe lawyering in non-Western countries. For example, the availability and affordability of legal professionals may influence whether laypersons turn to AI systems for legal help. Moreover, for countries using low-resource languages that are underrepresented in AI training data, laypersons may face additional barriers to obtaining accurate legal information or advice from AI systems.

\section{Conclusion}

In this work, we explored the phenomenon of vibe lawyering, where legal laypersons use AI systems to perform legal tasks or seek legal advice.
Through a Reddit content analysis (Study 1), we characterized legal laypersons' reported motivations, use cases, challenges, and coping strategies when using AI systems for legal aid. We found that legal laypersons were already using AI systems for a variety of legal tasks. 
Through interviews with 5 legal professionals and 10 laypersons (Study 2), we explored participants' considerations for developing AI legal aid systems. 
Our findings highlight the need for model developers to account for the pluralistic legal help-seeking behaviors of marginalized communities who may formulate legal problems and interpret model output differently. 
Participants further brainstormed ideas to scaffold user interaction with AI legal aid systems, including offering in-situ education on AI and legal literacy.
Future work can take inspiration from our findings to develop novel legal benchmarks for training AI models and novel user interfaces for mediating human-AI interaction for legal aid.

\bibliographystyle{ACM-Reference-Format}

\begin{thebibliography}{109}


\ifx \showCODEN    \undefined \def \showCODEN     #1{\unskip}     \fi
\ifx \showDOI      \undefined \def \showDOI       #1{#1}\fi
\ifx \showISBNx    \undefined \def \showISBNx     #1{\unskip}     \fi
\ifx \showISBNxiii \undefined \def \showISBNxiii  #1{\unskip}     \fi
\ifx \showISSN     \undefined \def \showISSN      #1{\unskip}     \fi
\ifx \showLCCN     \undefined \def \showLCCN      #1{\unskip}     \fi
\ifx \shownote     \undefined \def \shownote      #1{#1}          \fi
\ifx \showarticletitle \undefined \def \showarticletitle #1{#1}   \fi
\ifx \showURL      \undefined \def \showURL       {\relax}        \fi
\providecommand\bibfield[2]{#2}
\providecommand\bibinfo[2]{#2}
\providecommand\natexlab[1]{#1}
\providecommand\showeprint[2][]{arXiv:#2}

\bibitem[ker(2026)]%
        {kerr2026vibelawyering}
 \bibinfo{year}{2026}\natexlab{}.
\newblock \showarticletitle{The Rise of Vibe Lawyering}.
\newblock \bibinfo{journal}{\emph{The Economist}} (\bibinfo{date}{29 June}
  \bibinfo{year}{2026}).
\newblock
\urldef\tempurl%
\url{https://www.economist.com/business/2026/06/29/the-rise-of-vibe-lawyering}
\showURL{%
\tempurl}
\newblock
\shownote{Accessed: 2026-08-21}.


\bibitem[Achiam et~al\mbox{.}(2023)]%
        {achiam2023gpt}
\bibfield{author}{\bibinfo{person}{Josh Achiam}, \bibinfo{person}{Steven
  Adler}, \bibinfo{person}{Sandhini Agarwal}, \bibinfo{person}{Lama Ahmad},
  \bibinfo{person}{Ilge Akkaya}, \bibinfo{person}{Florencia~Leoni Aleman},
  \bibinfo{person}{Diogo Almeida}, \bibinfo{person}{Janko Altenschmidt},
  \bibinfo{person}{Sam Altman}, \bibinfo{person}{Shyamal Anadkat},
  {et~al\mbox{.}}} \bibinfo{year}{2023}\natexlab{}.
\newblock \showarticletitle{GPT-4 Technical Report}.
\newblock \bibinfo{journal}{\emph{arXiv preprint arXiv:2303.08774}}
  (\bibinfo{year}{2023}).
\newblock


\bibitem[Akter et~al\mbox{.}(2025)]%
        {akter2025comprehensive}
\bibfield{author}{\bibinfo{person}{Mousumi Akter}, \bibinfo{person}{Erion
  {\c{C}}ano}, \bibinfo{person}{Erik Weber}, \bibinfo{person}{Dennis Dobler},
  {and} \bibinfo{person}{Ivan Habernal}.} \bibinfo{year}{2025}\natexlab{}.
\newblock \showarticletitle{A Comprehensive Survey on Legal Summarization: Challenges and Future Directions}.
\newblock \bibinfo{journal}{\emph{Comput. Surveys}} \bibinfo{volume}{58},
  \bibinfo{number}{7} (\bibinfo{year}{2025}), \bibinfo{pages}{1--32}.
\newblock


\bibitem[{American Bar Association}(2020)]%
        {aba2020paralegal}
\bibfield{author}{\bibinfo{person}{{American Bar Association}}.}
  \bibinfo{year}{2020}\natexlab{}.
\newblock \bibinfo{title}{Current ABA Definition of Paralegal}.
\newblock
\newblock
\urldef\tempurl%
\url{https://www.americanbar.org/groups/paralegals/profession-information/current_aba_definition_of_legal_assistant_paralegal/}
\showURL{%
\tempurl}
\newblock
\shownote{Accessed: 2026-08-09}.


\bibitem[Ammari et~al\mbox{.}(2026)]%
        {10.1145/3772318.3790887}
\bibfield{author}{\bibinfo{person}{Tawfiq Ammari}, \bibinfo{person}{Zarah
  Khondoker}, \bibinfo{person}{Yihan Wang}, {and} \bibinfo{person}{Nikki
  Roda}.} \bibinfo{year}{2026}\natexlab{}.
\newblock \showarticletitle{Beyond the Silence: How Men Navigate Infertility
  Through Digital Communities and Data Sharing}. In
  \bibinfo{booktitle}{\emph{Proceedings of the 2026 CHI Conference on Human
  Factors in Computing Systems}} (Barcelona, Spain) \emph{(\bibinfo{series}{CHI
  '26})}. \bibinfo{publisher}{Association for Computing Machinery},
  \bibinfo{address}{New York, NY, USA}, Article \bibinfo{articleno}{1381},
  \bibinfo{numpages}{28}~pages.
\newblock
\showISBNx{9798400722783}
\urldef\tempurl%
\url{https://doi.org/10.1145/3772318.3790887}
\showDOI{\tempurl}


\bibitem[Ammari et~al\mbox{.}(2019)]%
        {10.1145/3359237}
\bibfield{author}{\bibinfo{person}{Tawfiq Ammari}, \bibinfo{person}{Sarita
  Schoenebeck}, {and} \bibinfo{person}{Daniel Romero}.}
  \bibinfo{year}{2019}\natexlab{}.
\newblock \showarticletitle{Self-declared Throwaway Accounts on Reddit: How
  Platform Affordances and Shared Norms enable Parenting Disclosure and
  Support}.
\newblock \bibinfo{journal}{\emph{Proc. ACM Hum.-Comput. Interact.}}
  \bibinfo{volume}{3}, \bibinfo{number}{CSCW}, Article \bibinfo{articleno}{135}
  (\bibinfo{date}{Nov.} \bibinfo{year}{2019}), \bibinfo{numpages}{30}~pages.
\newblock
\urldef\tempurl%
\url{https://doi.org/10.1145/3359237}
\showDOI{\tempurl}


\bibitem[Ammari et~al\mbox{.}(2018)]%
        {10.1145/3173574.3174063}
\bibfield{author}{\bibinfo{person}{Tawfiq Ammari}, \bibinfo{person}{Sarita
  Schoenebeck}, {and} \bibinfo{person}{Daniel~M. Romero}.}
  \bibinfo{year}{2018}\natexlab{}.
\newblock \showarticletitle{Pseudonymous Parents: Comparing Parenting Roles and
  Identities on the Mommit and Daddit Subreddits}. In
  \bibinfo{booktitle}{\emph{Proceedings of the 2018 CHI Conference on Human
  Factors in Computing Systems}} (Montreal QC, Canada)
  \emph{(\bibinfo{series}{CHI '18})}. \bibinfo{publisher}{Association for
  Computing Machinery}, \bibinfo{address}{New York, NY, USA},
  \bibinfo{pages}{1–13}.
\newblock
\showISBNx{9781450356206}
\urldef\tempurl%
\url{https://doi.org/10.1145/3173574.3174063}
\showDOI{\tempurl}


\bibitem[{Anthropic}(2023)]%
        {anthropic2023claude}
\bibfield{author}{\bibinfo{person}{{Anthropic}}.}
  \bibinfo{year}{2023}\natexlab{}.
\newblock \bibinfo{title}{Introducing Claude}.
\newblock
\newblock
\urldef\tempurl%
\url{https://www.anthropic.com/news/introducing-claude}
\showURL{%
\tempurl}
\newblock
\shownote{Accessed: 2026-08-17}.


\bibitem[Antoniak(2023)]%
        {antoniak2023topic}
\bibfield{author}{\bibinfo{person}{Maria Antoniak}.}
  \bibinfo{year}{2023}\natexlab{}.
\newblock \bibinfo{title}{Topic Modeling for the People}.
\newblock
\newblock
\urldef\tempurl%
\url{https://maria-antoniak.github.io/2022/07/27/topic-modeling-for-the-people.html}
\showURL{%
\tempurl}
\newblock
\shownote{Updated March 19, 2023}.


\bibitem[Arawjo et~al\mbox{.}(2024)]%
        {arawjo2024chainforge}
\bibfield{author}{\bibinfo{person}{Ian Arawjo}, \bibinfo{person}{Chelse
  Swoopes}, \bibinfo{person}{Priyan Vaithilingam}, \bibinfo{person}{Martin
  Wattenberg}, {and} \bibinfo{person}{Elena~L Glassman}.}
  \bibinfo{year}{2024}\natexlab{}.
\newblock \showarticletitle{ChainForge: A Visual Toolkit for Prompt Engineering and LLM Hypothesis Testing}. In \bibinfo{booktitle}{\emph{Proceedings of the
  2024 CHI Conference on Human Factors in Computing Systems}}.
  \bibinfo{pages}{1--18}.
\newblock


\bibitem[Association({[n.\,d.]})]%
        {abaCivilRightToCounsel}
\bibfield{author}{\bibinfo{person}{American~Bar Association}.}
  \bibinfo{year}{[n.\,d.]}\natexlab{}.
\newblock \bibinfo{booktitle}{\emph{Civil Right to Counsel}}.
\newblock American Bar Association.
\newblock
\urldef\tempurl%
\url{https://www.americanbar.org/groups/legal_aid_indigent_defense/civil_right_to_counsel1/}
\showURL{%
Retrieved November 7, 2026 from \tempurl}


\bibitem[Atcheson et~al\mbox{.}(2024)]%
        {Atcheson2024Characterizing}
\bibfield{author}{\bibinfo{person}{Alex Atcheson}, \bibinfo{person}{Vinay
  Koshy}, {and} \bibinfo{person}{Karrie Karahalios}.}
  \bibinfo{year}{2024}\natexlab{}.
\newblock \showarticletitle{Not What it Used to Be: Characterizing Content and
  User-base Changes in Newly Created Online Communities}. In
  \bibinfo{booktitle}{\emph{Proceedings of the 2024 CHI Conference on Human
  Factors in Computing Systems}} (Honolulu, HI, USA)
  \emph{(\bibinfo{series}{CHI '24})}. \bibinfo{publisher}{Association for
  Computing Machinery}, \bibinfo{address}{New York, NY, USA}, Article
  \bibinfo{articleno}{738}, \bibinfo{numpages}{12}~pages.
\newblock
\showISBNx{9798400703300}
\urldef\tempurl%
\url{https://doi.org/10.1145/3613904.3642769}
\showDOI{\tempurl}


\bibitem[Avery et~al\mbox{.}(2023)]%
        {avery2023chatgpt}
\bibfield{author}{\bibinfo{person}{Joseph~J Avery}, \bibinfo{person}{Patricia
  Sanchez~Abril}, {and} \bibinfo{person}{Alissa Del~Riego}.}
  \bibinfo{year}{2023}\natexlab{}.
\newblock \showarticletitle{ChatGPT, Esq.: Recasting Unauthorized Practice of Law inthe Era of Generative AI}.
\newblock \bibinfo{journal}{\emph{Yale JL \& Tech.}}  \bibinfo{volume}{26}
  (\bibinfo{year}{2023}), \bibinfo{pages}{64}.
\newblock


\bibitem[Bailyn(2026)]%
        {bailyn2026genaichatbots}
\bibfield{author}{\bibinfo{person}{Evan Bailyn}.}
  \bibinfo{year}{2026}\natexlab{}.
\newblock \bibinfo{title}{Top Generative AI Chatbots by Market Share}.
\newblock
  \bibinfo{howpublished}{\url{https://firstpagesage.com/reports/top-generative-ai-chatbots/}}.
\newblock
\newblock
\shownote{Accessed: Jun 30, 2026}.


\bibitem[Baumgartner et~al\mbox{.}(2020)]%
        {baumgartner2020pushshift}
\bibfield{author}{\bibinfo{person}{Jason Baumgartner}, \bibinfo{person}{Savvas
  Zannettou}, \bibinfo{person}{Brian Keegan}, \bibinfo{person}{Megan Squire},
  {and} \bibinfo{person}{Jeremy Blackburn}.} \bibinfo{year}{2020}\natexlab{}.
\newblock \showarticletitle{The Pushshift Reddit Dataset}. In
  \bibinfo{booktitle}{\emph{Proceedings of the International AAAI Conference on
  Web and Social Media}}, Vol.~\bibinfo{volume}{14}. \bibinfo{pages}{830--839}.
\newblock


\bibitem[Blei et~al\mbox{.}(2003)]%
        {blei2003latent}
\bibfield{author}{\bibinfo{person}{David~M Blei}, \bibinfo{person}{Andrew~Y
  Ng}, {and} \bibinfo{person}{Michael~I Jordan}.}
  \bibinfo{year}{2003}\natexlab{}.
\newblock \showarticletitle{Latent Dirichlet Allocation}.
\newblock \bibinfo{journal}{\emph{Journal of Machine Learning Research}}
  \bibinfo{volume}{3}, \bibinfo{number}{Jan} (\bibinfo{year}{2003}),
  \bibinfo{pages}{993--1022}.
\newblock


\bibitem[Bonardi and Branting(2025)]%
        {Bonardi25Certifying}
\bibfield{author}{\bibinfo{person}{Mia Bonardi} {and} \bibinfo{person}{Karl
  Branting}.} \bibinfo{year}{2025}\natexlab{}.
\newblock \showarticletitle{Certifying Legal AI Assistants for Unrepresented
  Litigants: A Global Survey of Access to Civil Justice, Unauthorized Practice
  of Law, and AI}. In \bibinfo{booktitle}{\emph{Science and Technology Law
  Review.}}
\newblock
\urldef\tempurl%
\url{https://doi.org/10.52214/stlr.v26i1.13336}
\showURL{%
\tempurl}


\bibitem[Braun and Clarke(2019)]%
        {braun2019reflecting}
\bibfield{author}{\bibinfo{person}{Virginia Braun} {and}
  \bibinfo{person}{Victoria Clarke}.} \bibinfo{year}{2019}\natexlab{}.
\newblock \showarticletitle{Reflecting on reflexive thematic analysis}.
\newblock \bibinfo{journal}{\emph{Qualitative Research in Sport, Exercise and Health}} \bibinfo{volume}{11}, \bibinfo{number}{4} (\bibinfo{year}{2019}),
  \bibinfo{pages}{589--597}.
\newblock


\bibitem[Bryant(2001)]%
        {bryant2001five}
\bibfield{author}{\bibinfo{person}{Susan Bryant}.}
  \bibinfo{year}{2001}\natexlab{}.
\newblock \showarticletitle{The Five Habits: Building Cross-Cultural Competence in Lawyers}.
\newblock \bibinfo{journal}{\emph{Clinical L. Rev.}}  \bibinfo{volume}{8}
  (\bibinfo{year}{2001}), \bibinfo{pages}{33}.
\newblock


\bibitem[Buhai(2009)]%
        {buhai2009access}
\bibfield{author}{\bibinfo{person}{Sande~L Buhai}.}
  \bibinfo{year}{2009}\natexlab{}.
\newblock \showarticletitle{Access to Justice for Unrepresentated Litigants: A
  Comparative Perspective}.
\newblock \bibinfo{journal}{\emph{Loyola of Los Angeles law review}}
  \bibinfo{volume}{42}, \bibinfo{number}{4} (\bibinfo{year}{2009}),
  \bibinfo{pages}{979}.
\newblock


\bibitem[Chalkidis et~al\mbox{.}(2019)]%
        {chalkidis2019neural}
\bibfield{author}{\bibinfo{person}{Ilias Chalkidis}, \bibinfo{person}{Ion
  Androutsopoulos}, {and} \bibinfo{person}{Nikolaos Aletras}.}
  \bibinfo{year}{2019}\natexlab{}.
\newblock \showarticletitle{Neural Legal Judgment Prediction in English}. In
  \bibinfo{booktitle}{\emph{Proceedings of the 57th Annual Meeting of the Association for Computational Linguistics}}. \bibinfo{pages}{4317--4323}.
\newblock


\bibitem[Chen et~al\mbox{.}(2025)]%
        {chen2025seeing}
\bibfield{author}{\bibinfo{person}{Chaoran Chen}, \bibinfo{person}{Leyang Li},
  \bibinfo{person}{Luke Cao}, \bibinfo{person}{Yanfang Ye},
  \bibinfo{person}{Tianshi Li}, \bibinfo{person}{Yaxing Yao}, {and}
  \bibinfo{person}{Toby Jia-Jun Li}.} \bibinfo{year}{2025}\natexlab{}.
\newblock \showarticletitle{Why am I seeing this: Democratizing End User Auditing for Online Content Recommendations}. In
  \bibinfo{booktitle}{\emph{Proceedings of the 38th Annual ACM Symposium on
  User Interface Software and Technology}}. \bibinfo{pages}{1--23}.
\newblock


\bibitem[Cheong et~al\mbox{.}(2026)]%
        {cheong2026can}
\bibfield{author}{\bibinfo{person}{Inyoung Cheong}, \bibinfo{person}{Patty
  Liu}, \bibinfo{person}{Dominik Stammbach}, {and} \bibinfo{person}{Peter
  Henderson}.} \bibinfo{year}{2026}\natexlab{}.
\newblock \showarticletitle{How Can AI Augment Access to Justice? Public
  Defenders' Perspectives on Responsible AI Adoption}. In
  \bibinfo{booktitle}{\emph{The 2026 ACM Conference on Fairness,
  Accountability, and Transparency}}. \bibinfo{pages}{1513--1535}.
\newblock


\bibitem[Cheong et~al\mbox{.}(2024)]%
        {Inyoung2024Lawyer}
\bibfield{author}{\bibinfo{person}{Inyoung Cheong}, \bibinfo{person}{King Xia},
  \bibinfo{person}{K.~J.~Kevin Feng}, \bibinfo{person}{Quan~Ze Chen}, {and}
  \bibinfo{person}{Amy~X. Zhang}.} \bibinfo{year}{2024}\natexlab{}.
\newblock \showarticletitle{(A)I Am Not a Lawyer, But...: Engaging Legal
  Experts towards Responsible LLM Policies for Legal Advice}. In
  \bibinfo{booktitle}{\emph{Proceedings of the 2024 ACM Conference on Fairness,
  Accountability, and Transparency}} (Rio de Janeiro, Brazil)
  \emph{(\bibinfo{series}{FAccT '24})}. \bibinfo{publisher}{Association for
  Computing Machinery}, \bibinfo{address}{New York, NY, USA},
  \bibinfo{pages}{2454–2469}.
\newblock
\showISBNx{9798400704505}
\urldef\tempurl%
\url{https://doi.org/10.1145/3630106.3659048}
\showDOI{\tempurl}


\bibitem[Chien and Kim(2024)]%
        {chien2024generative}
\bibfield{author}{\bibinfo{person}{Colleen~V Chien} {and}
  \bibinfo{person}{Miriam Kim}.} \bibinfo{year}{2024}\natexlab{}.
\newblock \showarticletitle{Generative AI and Legal Aid: Results from a Field Study and 100 Use Cases to Bridge the Access to Justice Gap}.
\newblock \bibinfo{journal}{\emph{Loy. LAL Rev.}}  \bibinfo{volume}{57}
  (\bibinfo{year}{2024}), \bibinfo{pages}{903}.
\newblock


\bibitem[Chien et~al\mbox{.}(2024)]%
        {chien2024generative2}
\bibfield{author}{\bibinfo{person}{Colleen~V Chien}, \bibinfo{person}{Miriam
  Kim}, \bibinfo{person}{Akhil Raj}, {and} \bibinfo{person}{Rohit Rathish}.}
  \bibinfo{year}{2024}\natexlab{}.
\newblock \showarticletitle{How Generative AI Can Help Address the Access to Justice Gap Through the Courts}.
\newblock \bibinfo{journal}{\emph{Loyola of Los Angeles Law Review,
  Forthcoming}} (\bibinfo{year}{2024}).
\newblock


\bibitem[Chow et~al\mbox{.}(2025)]%
        {10.1145/3706598.3713550}
\bibfield{author}{\bibinfo{person}{Kevin Chow}, \bibinfo{person}{Joanna
  McGrenere}, \bibinfo{person}{Thomas Fritz}, \bibinfo{person}{Lucas~L Puente},
  {and} \bibinfo{person}{Michael Massimi}.} \bibinfo{year}{2025}\natexlab{}.
\newblock \showarticletitle{Beyond the Watercooler: Designing for
  Computer-Mediated Self-Disclosure among Work Colleagues}. In
  \bibinfo{booktitle}{\emph{Proceedings of the 2025 CHI Conference on Human
  Factors in Computing Systems}} \emph{(\bibinfo{series}{CHI '25})}.
  \bibinfo{publisher}{Association for Computing Machinery},
  \bibinfo{address}{New York, NY, USA}, Article \bibinfo{articleno}{1204},
  \bibinfo{numpages}{21}~pages.
\newblock
\showISBNx{9798400713941}
\urldef\tempurl%
\url{https://doi.org/10.1145/3706598.3713550}
\showDOI{\tempurl}


\bibitem[Corporation(2022)]%
        {legal2022justice}
\bibfield{author}{\bibinfo{person}{Legal~Services Corporation}.}
  \bibinfo{year}{2022}\natexlab{}.
\newblock \bibinfo{booktitle}{\emph{The Justice Gap: The Unmet Civil Legal
  Needs of Low Income Americans}}.
\newblock \bibinfo{publisher}{Slosar Research LLC}.
\newblock


\bibitem[Crisan et~al\mbox{.}(2022)]%
        {10.1145/3531146.3533108}
\bibfield{author}{\bibinfo{person}{Anamaria Crisan}, \bibinfo{person}{Margaret
  Drouhard}, \bibinfo{person}{Jesse Vig}, {and} \bibinfo{person}{Nazneen
  Rajani}.} \bibinfo{year}{2022}\natexlab{}.
\newblock \showarticletitle{Interactive Model Cards: A Human-Centered Approach
  to Model Documentation}. In \bibinfo{booktitle}{\emph{Proceedings of the 2022
  ACM Conference on Fairness, Accountability, and Transparency}} (Seoul,
  Republic of Korea) \emph{(\bibinfo{series}{FAccT '22})}.
  \bibinfo{publisher}{Association for Computing Machinery},
  \bibinfo{address}{New York, NY, USA}, \bibinfo{pages}{427–439}.
\newblock
\showISBNx{9781450393522}
\urldef\tempurl%
\url{https://doi.org/10.1145/3531146.3533108}
\showDOI{\tempurl}


\bibitem[Cui et~al\mbox{.}(2023)]%
        {cui2023survey}
\bibfield{author}{\bibinfo{person}{Junyun Cui}, \bibinfo{person}{Xiaoyu Shen},
  {and} \bibinfo{person}{Shaochun Wen}.} \bibinfo{year}{2023}\natexlab{}.
\newblock \showarticletitle{A Survey on Legal Judgment Prediction: Datasets, Metrics, Models and Challenges}.
\newblock \bibinfo{journal}{\emph{IEEE Access}}  \bibinfo{volume}{11}
  (\bibinfo{year}{2023}), \bibinfo{pages}{102050--102071}.
\newblock


\bibitem[Dahan et~al\mbox{.}(2023)]%
        {dahan2023lawyers}
\bibfield{author}{\bibinfo{person}{Samuel Dahan}, \bibinfo{person}{Rohan
  Bhambhoria}, \bibinfo{person}{David Liang}, {and} \bibinfo{person}{Xiaodan
  Zhu}.} \bibinfo{year}{2023}\natexlab{}.
\newblock \showarticletitle{Lawyers Should Not Trust AI: A call for an Open-source Legal Language Model}.
\newblock \bibinfo{journal}{\emph{Queen's University Legal Research Paper}}
  (\bibinfo{year}{2023}).
\newblock


\bibitem[Dahan and Liang(2020)]%
        {dahan2020case}
\bibfield{author}{\bibinfo{person}{Samuel Dahan} {and} \bibinfo{person}{David
  Liang}.} \bibinfo{year}{2020}\natexlab{}.
\newblock \showarticletitle{The Case for AI-Powered Legal Aid}.
\newblock \bibinfo{journal}{\emph{Queen's LJ}}  \bibinfo{volume}{46}
  (\bibinfo{year}{2020}), \bibinfo{pages}{415}.
\newblock


\bibitem[Dahl et~al\mbox{.}(2024)]%
        {LargeLegalFictions}
\bibfield{author}{\bibinfo{person}{Matthew Dahl}, \bibinfo{person}{Varun
  Magesh}, \bibinfo{person}{Mirac Suzgun}, {and} \bibinfo{person}{Daniel~E
  Ho}.} \bibinfo{year}{2024}\natexlab{}.
\newblock \showarticletitle{Large Legal Fictions: Profiling Legal
  Hallucinations in Large Language Models}.
\newblock \bibinfo{journal}{\emph{Journal of Legal Analysis}}
  \bibinfo{volume}{16}, \bibinfo{number}{1} (\bibinfo{date}{01}
  \bibinfo{year}{2024}), \bibinfo{pages}{64--93}.
\newblock
\showISSN{2161-7201}
\urldef\tempurl%
\url{https://doi.org/10.1093/jla/laae003}
\showDOI{\tempurl}


\bibitem[Deng et~al\mbox{.}(2024a)]%
        {deng2024element}
\bibfield{author}{\bibinfo{person}{Chenlong Deng}, \bibinfo{person}{Zhicheng
  Dou}, \bibinfo{person}{Yujia Zhou}, \bibinfo{person}{Peitian Zhang}, {and}
  \bibinfo{person}{Kelong Mao}.} \bibinfo{year}{2024}\natexlab{a}.
\newblock \showarticletitle{An Element is Worth a Thousand Words: Enhancing Legal Case Retrieval by Incorporating Legal Elements}. In
  \bibinfo{booktitle}{\emph{Findings of the Association for Computational
  Linguistics: ACL 2024}}. \bibinfo{pages}{2354--2365}.
\newblock


\bibitem[Deng et~al\mbox{.}(2024b)]%
        {deng2024learning}
\bibfield{author}{\bibinfo{person}{Chenlong Deng}, \bibinfo{person}{Kelong
  Mao}, {and} \bibinfo{person}{Zhicheng Dou}.}
  \bibinfo{year}{2024}\natexlab{b}.
\newblock \showarticletitle{Learning Interpretable Legal Case Retrieval via Knowledge-Guided Case Reformulation}. In
  \bibinfo{booktitle}{\emph{Proceedings of the 2024 Conference on Empirical
  Methods in Natural Language Processing}}. \bibinfo{pages}{1253--1265}.
\newblock


\bibitem[Deng et~al\mbox{.}(2025)]%
        {deng2025weaudit}
\bibfield{author}{\bibinfo{person}{Wesley~Hanwen Deng}, \bibinfo{person}{Wang
  Claire}, \bibinfo{person}{Howard~Ziyu Han}, \bibinfo{person}{Jason~I Hong},
  \bibinfo{person}{Kenneth Holstein}, {and} \bibinfo{person}{Motahhare
  Eslami}.} \bibinfo{year}{2025}\natexlab{}.
\newblock \showarticletitle{WeAudit: Scaffolding User Auditors and AI Practitioners in Auditing Generative AI}.
\newblock \bibinfo{journal}{\emph{Proceedings of the ACM on Human-Computer
  Interaction}} \bibinfo{volume}{9}, \bibinfo{number}{7}
  (\bibinfo{year}{2025}), \bibinfo{pages}{1--35}.
\newblock


\bibitem[Dhore et~al\mbox{.}(2024)]%
        {dhore2024bettercall}
\bibfield{author}{\bibinfo{person}{Manikrao Dhore}, \bibinfo{person}{Aryan
  Vimal}, \bibinfo{person}{Avish Agrawal}, \bibinfo{person}{Raghav Bajaj},
  {and} \bibinfo{person}{Rohan Barde}.} \bibinfo{year}{2024}\natexlab{}.
\newblock \showarticletitle{Bettercall: AI based legal assistant}. In
  \bibinfo{booktitle}{\emph{2024 5th International Conference on Image
  Processing and Capsule Networks (ICIPCN)}}. IEEE, \bibinfo{pages}{248--256}.
\newblock


\bibitem[Dyson and Schellenberg(2017)]%
        {dyson2017access}
\bibfield{author}{\bibinfo{person}{Dana~D Dyson} {and} \bibinfo{person}{Kathryn
  Schellenberg}.} \bibinfo{year}{2017}\natexlab{}.
\newblock \showarticletitle{Access to Justice: The Readability of Legal Services Corporation Legal Aid Internet Services}.
\newblock \bibinfo{journal}{\emph{Journal of Poverty}} \bibinfo{volume}{21},
  \bibinfo{number}{2} (\bibinfo{year}{2017}), \bibinfo{pages}{142--165}.
\newblock


\bibitem[Elaraby et~al\mbox{.}(2023)]%
        {elaraby2023towards}
\bibfield{author}{\bibinfo{person}{Mohamed Elaraby}, \bibinfo{person}{Yang
  Zhong}, {and} \bibinfo{person}{Diane Litman}.}
  \bibinfo{year}{2023}\natexlab{}.
\newblock \showarticletitle{Towards Argument-Aware Abstractive Summarization of Long Legal Opinions with Summary Reranking}. In
  \bibinfo{booktitle}{\emph{Findings of the Association for Computational
  Linguistics: ACL 2023}}. \bibinfo{pages}{7601--7612}.
\newblock


\bibitem[Engstrom et~al\mbox{.}(2025)]%
        {engstrom2025blueprint}
\bibfield{author}{\bibinfo{person}{David~Freeman Engstrom},
  \bibinfo{person}{Margaret Hagan}, \bibinfo{person}{Daniel Bernal},
  \bibinfo{person}{Aviv Caspi}, \bibinfo{person}{Natalie Knowlton}, {and}
  \bibinfo{person}{Ayelet Sela}.} \bibinfo{year}{2025}\natexlab{}.
\newblock \showarticletitle{A Blueprint for Expanding Access to Justice in Los
  Angeles Superior Court’s Eviction Docket}.
\newblock \bibinfo{journal}{\emph{Available at SSRN 6633318}}
  (\bibinfo{year}{2025}).
\newblock


\bibitem[Fan et~al\mbox{.}(2026)]%
        {fan2026lexam}
\bibfield{author}{\bibinfo{person}{Yu Fan}, \bibinfo{person}{Jingwei Ni},
  \bibinfo{person}{Jakob Merane}, \bibinfo{person}{Yang Tian},
  \bibinfo{person}{Yoan Hermstr{\"u}wer}, \bibinfo{person}{Yinya Huang},
  \bibinfo{person}{Mubashara Akhtar}, \bibinfo{person}{Etienne Salimbeni},
  \bibinfo{person}{Florian Geering}, \bibinfo{person}{Oliver Dreyer},
  {et~al\mbox{.}}} \bibinfo{year}{2026}\natexlab{}.
\newblock \showarticletitle{LEXam: Benchmarking Legal Reasoning on 340 Law Exams}. In \bibinfo{booktitle}{\emph{International Conference on Learning
  Representations}}, Vol.~\bibinfo{volume}{2026}.
  \bibinfo{pages}{43451--43489}.
\newblock


\bibitem[{Fireworks AI}(2026)]%
        {fireworksai}
\bibfield{author}{\bibinfo{person}{{Fireworks AI}}.}
  \bibinfo{year}{2026}\natexlab{}.
\newblock \bibinfo{title}{Fireworks AI}.
\newblock
\newblock
\urldef\tempurl%
\url{https://fireworks.ai/}
\showURL{%
\tempurl}
\newblock
\shownote{Accessed: 2026-08-09}.


\bibitem[Francioni(2007)]%
        {francioni2007access}
\bibfield{author}{\bibinfo{person}{Francesco Francioni}.}
  \bibinfo{year}{2007}\natexlab{}.
\newblock \bibinfo{booktitle}{\emph{Access to Justice as a Human Right}}.
\newblock \bibinfo{publisher}{OUP Oxford}.
\newblock


\bibitem[Gao et~al\mbox{.}(2023)]%
        {gao2023enabling}
\bibfield{author}{\bibinfo{person}{Tianyu Gao}, \bibinfo{person}{Howard Yen},
  \bibinfo{person}{Jiatong Yu}, {and} \bibinfo{person}{Danqi Chen}.}
  \bibinfo{year}{2023}\natexlab{}.
\newblock \showarticletitle{Enabling Large Language Models to Generate Text with Citations}. In \bibinfo{booktitle}{\emph{Proceedings of the 2023
  Conference on Empirical Methods in Natural Language Processing}}.
  \bibinfo{pages}{6465--6488}.
\newblock


\bibitem[Gaver et~al\mbox{.}(1999)]%
        {gaver1999design}
\bibfield{author}{\bibinfo{person}{Bill Gaver}, \bibinfo{person}{Tony Dunne},
  {and} \bibinfo{person}{Elena Pacenti}.} \bibinfo{year}{1999}\natexlab{}.
\newblock \showarticletitle{Design: Cultural Probes}.
\newblock \bibinfo{journal}{\emph{Interactions}} \bibinfo{volume}{6},
  \bibinfo{number}{1} (\bibinfo{year}{1999}), \bibinfo{pages}{21--29}.
\newblock


\bibitem[Gencoglu et~al\mbox{.}(2023)]%
        {gencoglu2023machine}
\bibfield{author}{\bibinfo{person}{Bilge Gencoglu}, \bibinfo{person}{Michelle
  Helms-Lorenz}, \bibinfo{person}{Ridwan Maulana}, \bibinfo{person}{Ellen~PWA
  Jansen}, {and} \bibinfo{person}{Oguzhan Gencoglu}.}
  \bibinfo{year}{2023}\natexlab{}.
\newblock \showarticletitle{Machine and expert judgments of student perceptions
  of teaching behavior in secondary education: Added value of topic modeling
  with big data}.
\newblock \bibinfo{journal}{\emph{Computers \& Education}}
  \bibinfo{volume}{193} (\bibinfo{year}{2023}), \bibinfo{pages}{104682}.
\newblock


\bibitem[Gero et~al\mbox{.}(2024)]%
        {gero2024supporting}
\bibfield{author}{\bibinfo{person}{Katy~Ilonka Gero}, \bibinfo{person}{Chelse
  Swoopes}, \bibinfo{person}{Ziwei Gu}, \bibinfo{person}{Jonathan~K
  Kummerfeld}, {and} \bibinfo{person}{Elena~L Glassman}.}
  \bibinfo{year}{2024}\natexlab{}.
\newblock \showarticletitle{Supporting Sensemaking of Large Language Model Outputs at Scale}. In \bibinfo{booktitle}{\emph{Proceedings of the 2024 CHI
  Conference on Human Factors in Computing Systems}}. \bibinfo{pages}{1--21}.
\newblock


\bibitem[Goldschmidt(2002)]%
        {goldschmidt2002pro}
\bibfield{author}{\bibinfo{person}{Jona Goldschmidt}.}
  \bibinfo{year}{2002}\natexlab{}.
\newblock \showarticletitle{The Pro Se Litigant's Struggle for Access to
  Justice: Meeting the Challenge of Bench and Bar Resistance}.
\newblock \bibinfo{journal}{\emph{Family Court Review}} \bibinfo{volume}{40},
  \bibinfo{number}{1} (\bibinfo{year}{2002}), \bibinfo{pages}{36--62}.
\newblock


\bibitem[Gomez~Schieber et~al\mbox{.}(2025)]%
        {10.1145/3757554}
\bibfield{author}{\bibinfo{person}{Eddie~A. Gomez~Schieber},
  \bibinfo{person}{Nathaniel Kite}, \bibinfo{person}{Matthew~I. Hall},
  \bibinfo{person}{Christian Turner}, {and} \bibinfo{person}{Ari Schlesinger}.}
  \bibinfo{year}{2025}\natexlab{}.
\newblock \showarticletitle{Attorneys and AI: How Lawyers Use Artificial
  Intelligence and Analyze Its Impacts}.
\newblock \bibinfo{journal}{\emph{Proc. ACM Hum.-Comput. Interact.}}
  \bibinfo{volume}{9}, \bibinfo{number}{7}, Article
  \bibinfo{articleno}{CSCW373} (\bibinfo{date}{Oct.} \bibinfo{year}{2025}),
  \bibinfo{numpages}{34}~pages.
\newblock
\urldef\tempurl%
\url{https://doi.org/10.1145/3757554}
\showDOI{\tempurl}



\bibitem[Gorham-Oscilowski(2015)]%
        {gorham2015s}
\bibfield{author}{\bibinfo{person}{Ursula Gorham-Oscilowski}.}
  \bibinfo{year}{2015}\natexlab{}.
\newblock \showarticletitle{``It's not just all about the technology'':
  Understanding the role of statewide legal information websites in expanding
  access to justice in the United States}.
\newblock \bibinfo{thesistype}{Ph.\,D. Dissertation}. \bibinfo{school}{University
  of Maryland, College Park}, \bibinfo{address}{College Park, MD, USA}.
\newblock
\urldef\tempurl%
\url{https://doi.org/10.13016/M20D0S}
\showDOI{\tempurl}


\bibitem[Guha et~al\mbox{.}(2023)]%
        {guha2023legalbench}
\bibfield{author}{\bibinfo{person}{Neel Guha}, \bibinfo{person}{Julian Nyarko},
  \bibinfo{person}{Daniel Ho}, \bibinfo{person}{Christopher R{\'e}},
  \bibinfo{person}{Adam Chilton}, \bibinfo{person}{Alex Chohlas-Wood},
  \bibinfo{person}{Austin Peters}, \bibinfo{person}{Brandon Waldon},
  \bibinfo{person}{Daniel Rockmore}, \bibinfo{person}{Diego Zambrano},
  {et~al\mbox{.}}} \bibinfo{year}{2023}\natexlab{}.
\newblock \showarticletitle{LegalBench: A Collaboratively Built Benchmark for Measuring Legal Reasoning in Large Language Models}.
\newblock \bibinfo{journal}{\emph{Advances in Neural Information Processing Systems}}  \bibinfo{volume}{36} (\bibinfo{year}{2023}),
  \bibinfo{pages}{44123--44279}.
\newblock


\bibitem[Hagan(2024)]%
        {Margaret2024legalhelp}
\bibfield{author}{\bibinfo{person}{Margaret Hagan}.}
  \bibinfo{year}{2024}\natexlab{}.
\newblock \showarticletitle{Towards human-centred standards for legal help AI}.
\newblock \bibinfo{journal}{\emph{Philosophical Transactions of the Royal
  Society A: Mathematical, Physical and Engineering Sciences}}
  \bibinfo{volume}{382}, \bibinfo{number}{2270} (\bibinfo{date}{02}
  \bibinfo{year}{2024}), \bibinfo{pages}{20230157}.
\newblock
\showISSN{1364-503X}
\urldef\tempurl%
\url{https://doi.org/10.1098/rsta.2023.0157}
\showDOI{\tempurl}


\bibitem[Hendrycks et~al\mbox{.}(2021)]%
        {hendrycks2021cuad}
\bibfield{author}{\bibinfo{person}{Dan Hendrycks}, \bibinfo{person}{Collin
  Burns}, \bibinfo{person}{Anya Chen}, {and} \bibinfo{person}{Spencer Ball}.}
  \bibinfo{year}{2021}\natexlab{}.
\newblock \showarticletitle{CUAD: An Expert-Annotated NLP Dataset for Legal
  Contract Review}. In \bibinfo{booktitle}{\emph{Proceedings of the Neural
  Information Processing Systems Track on Datasets and Benchmarks}},
  \bibfield{editor}{\bibinfo{person}{J.~Vanschoren} {and}
  \bibinfo{person}{S.~Yeung}} (Eds.), Vol.~\bibinfo{volume}{1}.
\newblock
\urldef\tempurl%
\url{https://datasets-benchmarks-proceedings.neurips.cc/paper_files/paper/2021/file/6ea9ab1baa0efb9e19094440c317e21b-Paper-round1.pdf}
\showURL{%
\tempurl}


\bibitem[Homaeian et~al\mbox{.}(2025)]%
        {10.1145/3701187}
\bibfield{author}{\bibinfo{person}{Leila Homaeian}, \bibinfo{person}{Vanessa
  Duong}, \bibinfo{person}{Keiko Katsuragawa}, {and} \bibinfo{person}{James~R.
  Wallace}.} \bibinfo{year}{2025}\natexlab{}.
\newblock \showarticletitle{Community Support for Aging in Place: A
  Computational Thematic Analysis of Discussions about Informal Care on
  Reddit}.
\newblock \bibinfo{journal}{\emph{Proc. ACM Hum.-Comput. Interact.}}
  \bibinfo{volume}{9}, \bibinfo{number}{1}, Article \bibinfo{articleno}{GROUP8}
  (\bibinfo{date}{Jan.} \bibinfo{year}{2025}), \bibinfo{numpages}{25}~pages.
\newblock
\urldef\tempurl%
\url{https://doi.org/10.1145/3701187}
\showDOI{\tempurl}


\bibitem[Hoyle et~al\mbox{.}(2021)]%
        {hoyle2021automated}
\bibfield{author}{\bibinfo{person}{Alexander Hoyle}, \bibinfo{person}{Pranav
  Goel}, \bibinfo{person}{Andrew Hian-Cheong}, \bibinfo{person}{Denis Peskov},
  \bibinfo{person}{Jordan Boyd-Graber}, {and} \bibinfo{person}{Philip Resnik}.}
  \bibinfo{year}{2021}\natexlab{}.
\newblock \showarticletitle{Is automated topic model evaluation broken? the
  incoherence of coherence}.
\newblock \bibinfo{journal}{\emph{Advances in neural information processing
  systems}}  \bibinfo{volume}{34} (\bibinfo{year}{2021}),
  \bibinfo{pages}{2018--2033}.
\newblock


\bibitem[Hu et~al\mbox{.}(2021)]%
        {hu2021lora}
\bibfield{author}{\bibinfo{person}{Edward~J Hu}, \bibinfo{person}{Yelong Shen},
  \bibinfo{person}{Phillip Wallis}, \bibinfo{person}{Zeyuan Allen-Zhu},
  \bibinfo{person}{Yuanzhi Li}, \bibinfo{person}{Shean Wang},
  \bibinfo{person}{Lu Wang}, {and} \bibinfo{person}{Weizhu Chen}.}
  \bibinfo{year}{2021}\natexlab{}.
\newblock \showarticletitle{LoRA: Low-Rank Adaptation of Large Language Models}.
\newblock \bibinfo{journal}{\emph{arXiv preprint arXiv:2106.09685}}
  (\bibinfo{year}{2021}).
\newblock


\bibitem[Hu et~al\mbox{.}(2026)]%
        {ICLR2026_28ba1295}
\bibfield{author}{\bibinfo{person}{Yiran Hu}, \bibinfo{person}{Zongyue Xue},
  \bibinfo{person}{Haitao Li}, \bibinfo{person}{Siyuan Zheng},
  \bibinfo{person}{Qingjing Chen}, \bibinfo{person}{Shaochun Wang},
  \bibinfo{person}{Xihan Zhang}, \bibinfo{person}{Ning Zheng},
  \bibinfo{person}{Yun Liu}, \bibinfo{person}{Qingyao Ai},
  \bibinfo{person}{Yiqun Liu}, \bibinfo{person}{Charles L.~A. Clarke}, {and}
  \bibinfo{person}{Weixing Shen}.} \bibinfo{year}{2026}\natexlab{}.
\newblock \showarticletitle{LLMS ON TRIAL: Evaluating Judicial Fairness For
  Large Language Models}. In \bibinfo{booktitle}{\emph{International Conference
  on Learning Representations}},
  \bibfield{editor}{\bibinfo{person}{C.~Vondrick},
  \bibinfo{person}{B.~Hariharan}, \bibinfo{person}{C.~Raffel},
  \bibinfo{person}{L.~Pinto}, \bibinfo{person}{D.~Yang}, {and}
  \bibinfo{person}{A.~Faust}} (Eds.), Vol.~\bibinfo{volume}{2026}.
  \bibinfo{pages}{23780--23862}.
\newblock
\urldef\tempurl%
\url{https://proceedings.iclr.cc/paper_files/paper/2026/file/28ba12956bcffefac28a31b4a0ce82cb-Paper-Conference.pdf}
\showURL{%
\tempurl}


\bibitem[Huang et~al\mbox{.}(2026c)]%
        {10.1145/3772318.3791091}
\bibfield{author}{\bibinfo{person}{Michelle Huang}, \bibinfo{person}{Violeta~J.
  Rodr{\'i}guez}, \bibinfo{person}{Koustuv Saha}, {and} \bibinfo{person}{Tal
  August}.} \bibinfo{year}{2026}\natexlab{c}.
\newblock \showarticletitle{Designing Beyond Language: Sociotechnical Barriers
  in AI Health Technologies for Limited English Proficiency}. In
  \bibinfo{booktitle}{\emph{Proceedings of the 2026 CHI Conference on Human
  Factors in Computing Systems}} \emph{(\bibinfo{series}{CHI '26})}.
  \bibinfo{publisher}{Association for Computing Machinery},
  \bibinfo{address}{New York, NY, USA}, Article \bibinfo{articleno}{771},
  \bibinfo{numpages}{18}~pages.
\newblock
\showISBNx{9798400722783}
\urldef\tempurl%
\url{https://doi.org/10.1145/3772318.3791091}
\showDOI{\tempurl}


\bibitem[Huang et~al\mbox{.}(2026a)]%
        {Huang26TermSight}
\bibfield{author}{\bibinfo{person}{Ziheng Huang}, \bibinfo{person}{Tal August},
  {and} \bibinfo{person}{Hari Sundaram}.} \bibinfo{year}{2026}\natexlab{a}.
\newblock \showarticletitle{TermSight: Making Service Contracts Approachable}.
  In \bibinfo{booktitle}{\emph{Proceedings of the 2026 CHI Conference on Human
  Factors in Computing Systems}} (Barcelona, Spain) \emph{(\bibinfo{series}{CHI
  '26})}. \bibinfo{publisher}{Association for Computing Machinery},
  \bibinfo{address}{New York, NY, USA}, Article \bibinfo{articleno}{20},
  \bibinfo{numpages}{31}~pages.
\newblock
\showISBNx{9798400722783}
\urldef\tempurl%
\url{https://doi.org/10.1145/3772318.3791387}
\showDOI{\tempurl}


\bibitem[Huang et~al\mbox{.}(2026b)]%
        {Huang26Livingc}
\bibfield{author}{\bibinfo{person}{Ziheng Huang}, \bibinfo{person}{Robin Kar},
  \bibinfo{person}{Hari Sundaram}, {and} \bibinfo{person}{Tal August}.}
  \bibinfo{year}{2026}\natexlab{b}.
\newblock \showarticletitle{Living Contracts: Beyond Document-Centric
  Interaction with Legal Agreements}. In \bibinfo{booktitle}{\emph{Proceedings
  of the 2026 CHI Conference on Human Factors in Computing Systems}}
  (Barcelona, Spain) \emph{(\bibinfo{series}{CHI '26})}.
  \bibinfo{publisher}{Association for Computing Machinery},
  \bibinfo{address}{New York, NY, USA}, Article \bibinfo{articleno}{961},
  \bibinfo{numpages}{23}~pages.
\newblock
\showISBNx{9798400722783}
\urldef\tempurl%
\url{https://doi.org/10.1145/3772318.3791386}
\showDOI{\tempurl}


\bibitem[Jung et~al\mbox{.}(2025)]%
        {10.1145/3757537}
\bibfield{author}{\bibinfo{person}{Kyuha Jung}, \bibinfo{person}{Gyuho Lee},
  \bibinfo{person}{Yuanhui Huang}, {and} \bibinfo{person}{Yunan Chen}.}
  \bibinfo{year}{2025}\natexlab{}.
\newblock \showarticletitle{'I've talked to ChatGPT about my issues last
  night.': Examining Mental Health Conversations with Large Language Models
  through Reddit Analysis}.
\newblock \bibinfo{journal}{\emph{Proc. ACM Hum.-Comput. Interact.}}
  \bibinfo{volume}{9}, \bibinfo{number}{7}, Article
  \bibinfo{articleno}{CSCW356} (\bibinfo{date}{Oct.} \bibinfo{year}{2025}),
  \bibinfo{numpages}{25}~pages.
\newblock
\urldef\tempurl%
\url{https://doi.org/10.1145/3757537}
\showDOI{\tempurl}


\bibitem[Kim et~al\mbox{.}(2024)]%
        {kim2024m}
\bibfield{author}{\bibinfo{person}{Sunnie~SY Kim}, \bibinfo{person}{Q~Vera
  Liao}, \bibinfo{person}{Mihaela Vorvoreanu}, \bibinfo{person}{Stephanie
  Ballard}, {and} \bibinfo{person}{Jennifer~Wortman Vaughan}.}
  \bibinfo{year}{2024}\natexlab{}.
\newblock \showarticletitle{" I'm Not Sure, But...": Examining the Impact of
  Large Language Models' Uncertainty Expression on User Reliance and Trust}. In
  \bibinfo{booktitle}{\emph{Proceedings of the 2024 ACM conference on fairness,
  accountability, and transparency}}. \bibinfo{pages}{822--835}.
\newblock


\bibitem[Koetsier(2023)]%
        {koetsier2023gpt4bar}
\bibfield{author}{\bibinfo{person}{John Koetsier}.}
  \bibinfo{year}{2023}\natexlab{}.
\newblock \bibinfo{title}{GPT-4 Beats 90\% Of Lawyers Trying To Pass The Bar}.
\newblock
\newblock
\urldef\tempurl%
\url{https://www.forbes.com/sites/johnkoetsier/2023/03/14/gpt-4-beats-90-of-lawyers-trying-to-pass-the-bar/}
\showURL{%
\tempurl}
\newblock
\shownote{Accessed: 2026-08-18}.


\bibitem[Kuk and Harasta(2025)]%
        {kuk2025llms}
\bibfield{author}{\bibinfo{person}{Michal Kuk} {and} \bibinfo{person}{Jakub
  Harasta}.} \bibinfo{year}{2025}\natexlab{}.
\newblock \showarticletitle{LLMs \& Legal Aid: Understanding Legal Needs Exhibited
Through User Queries}.
\newblock \bibinfo{journal}{\emph{arXiv preprint arXiv:2501.01711}}
  (\bibinfo{year}{2025}).
\newblock


\bibitem[Lee(2022)]%
        {minchul_lee_2022_6868418}
\bibfield{author}{\bibinfo{person}{Minchul Lee}.}
  \bibinfo{year}{2022}\natexlab{}.
\newblock \bibinfo{booktitle}{\emph{bab2min/tomotopy: 0.12.3}}.
\newblock
\urldef\tempurl%
\url{https://doi.org/10.5281/zenodo.6868418}
\showDOI{\tempurl}


\bibitem[Leivaditi et~al\mbox{.}(2020)]%
        {leivaditi2020benchmark}
\bibfield{author}{\bibinfo{person}{Spyretta Leivaditi}, \bibinfo{person}{Julien
  Rossi}, {and} \bibinfo{person}{Evangelos Kanoulas}.}
  \bibinfo{year}{2020}\natexlab{}.
\newblock \showarticletitle{A Benchmark for Lease Contract Review}.
\newblock \bibinfo{journal}{\emph{arXiv preprint arXiv:2010.10386}}
  (\bibinfo{year}{2020}).
\newblock


\bibitem[Levy(2018)]%
        {levy2018empirical}
\bibfield{author}{\bibinfo{person}{Mitchell Levy}.}
  \bibinfo{year}{2018}\natexlab{}.
\newblock \showarticletitle{Empirical Patterns of Pro Se Litigation in Federal
  District Courts}.
\newblock \bibinfo{journal}{\emph{U. Chi. L. Rev.}}  \bibinfo{volume}{85}
  (\bibinfo{year}{2018}), \bibinfo{pages}{1819}.
\newblock


\bibitem[Li et~al\mbox{.}(2026)]%
        {li2026Characterizing}
\bibfield{author}{\bibinfo{person}{Lingyao Li}, \bibinfo{person}{Renkai Ma},
  \bibinfo{person}{Zhaoqian Xue}, {and} \bibinfo{person}{Junjie Xiong}.}
  \bibinfo{year}{2026}\natexlab{}.
\newblock \showarticletitle{Characterizing User-Reported Risks across LLM
  Chatbots}. In \bibinfo{booktitle}{\emph{Proceedings of the 2026 CHI
  Conference on Human Factors in Computing Systems}}
  \emph{(\bibinfo{series}{CHI '26})}. \bibinfo{publisher}{Association for
  Computing Machinery}, \bibinfo{address}{New York, NY, USA}, Article
  \bibinfo{articleno}{602}, \bibinfo{numpages}{26}~pages.
\newblock
\showISBNx{9798400722783}
\urldef\tempurl%
\url{https://doi.org/10.1145/3772318.3791505}
\showDOI{\tempurl}


\bibitem[Liu et~al\mbox{.}(2026)]%
        {liu2026tracing}
\bibfield{author}{\bibinfo{person}{Haidan Liu}, \bibinfo{person}{Poorvi
  Bhatia}, \bibinfo{person}{Nicholas Vincent}, {and} \bibinfo{person}{Parmit
  K~Chilana}.} \bibinfo{year}{2026}\natexlab{}.
\newblock \showarticletitle{Tracing Everyday AI Literacy Discussions at Scale:
  How Online Creative Communities Make Sense of Generative AI}. In
  \bibinfo{booktitle}{\emph{Proceedings of the 2026 CHI Conference on Human
  Factors in Computing Systems}}. \bibinfo{pages}{1--28}.
\newblock


\bibitem[Lou and Shin(2026)]%
        {lou2026legal}
\bibfield{author}{\bibinfo{person}{Andrew Lou} {and} \bibinfo{person}{David
  Shin}.} \bibinfo{year}{2026}\natexlab{}.
\newblock \showarticletitle{Legal Reasoning Is Not Lawyering: Rethinking Legal
  Benchmarks for Pro Se Access to Justice}.
\newblock \bibinfo{journal}{\emph{arXiv preprint arXiv:2606.23716}}
  (\bibinfo{year}{2026}).
\newblock


\bibitem[MacNeil et~al\mbox{.}(2023)]%
        {macneil2023prompt}
\bibfield{author}{\bibinfo{person}{Stephen MacNeil}, \bibinfo{person}{Andrew
  Tran}, \bibinfo{person}{Joanne Kim}, \bibinfo{person}{Ziheng Huang},
  \bibinfo{person}{Seth Bernstein}, {and} \bibinfo{person}{Dan Mogil}.}
  \bibinfo{year}{2023}\natexlab{}.
\newblock \showarticletitle{Prompt Middleware: Mapping Prompts for Large Language Models to UI Affordances}.
\newblock \bibinfo{journal}{\emph{arXiv preprint arXiv:2307.01142}}
  (\bibinfo{year}{2023}).
\newblock


\bibitem[Magesh et~al\mbox{.}(2025)]%
        {Magesh25legalhallucination}
\bibfield{author}{\bibinfo{person}{Varun Magesh}, \bibinfo{person}{Faiz
  Surani}, \bibinfo{person}{Matthew Dahl}, \bibinfo{person}{Mirac Suzgun},
  \bibinfo{person}{Christopher~D. Manning}, {and} \bibinfo{person}{Daniel~E.
  Ho}.} \bibinfo{year}{2025}\natexlab{}.
\newblock \showarticletitle{Hallucination-Free? Assessing the Reliability of
  Leading AI Legal Research Tools}.
\newblock \bibinfo{journal}{\emph{Journal of Empirical Legal Studies}}
  \bibinfo{volume}{22}, \bibinfo{number}{2} (\bibinfo{year}{2025}),
  \bibinfo{pages}{216--242}.
\newblock
\urldef\tempurl%
\url{https://doi.org/10.1111/jels.12413}
\showDOI{\tempurl}


\bibitem[McDonald et~al\mbox{.}(2019)]%
        {mcdonald2019uptake}
\bibfield{author}{\bibinfo{person}{Hugh~M McDonald}, \bibinfo{person}{Suzie
  Forell}, {and} \bibinfo{person}{Zhigang Wei}.}
  \bibinfo{year}{2019}\natexlab{}.
\newblock \showarticletitle{Uptake of legal self-help resources: What works,
  for whom and for what?}
\newblock \bibinfo{journal}{\emph{Justice Issues}} \bibinfo{number}{30}
  (\bibinfo{year}{2019}), \bibinfo{pages}{1--36}.
\newblock


\bibitem[{Meta}(2024)]%
        {meta2024llama31}
\bibfield{author}{\bibinfo{person}{{Meta}}.} \bibinfo{year}{2024}\natexlab{}.
\newblock \bibinfo{title}{{Llama 3.1 8B}}.
\newblock
\newblock
\urldef\tempurl%
\url{https://huggingface.co/meta-llama/Llama-3.1-8B}
\showURL{%
\tempurl}
\newblock
\shownote{Accessed: 2026-08-26}.


\bibitem[Mitchell et~al\mbox{.}(2019)]%
        {10.1145/3287560.3287596}
\bibfield{author}{\bibinfo{person}{Margaret Mitchell}, \bibinfo{person}{Simone
  Wu}, \bibinfo{person}{Andrew Zaldivar}, \bibinfo{person}{Parker Barnes},
  \bibinfo{person}{Lucy Vasserman}, \bibinfo{person}{Ben Hutchinson},
  \bibinfo{person}{Elena Spitzer}, \bibinfo{person}{Inioluwa~Deborah Raji},
  {and} \bibinfo{person}{Timnit Gebru}.} \bibinfo{year}{2019}\natexlab{}.
\newblock \showarticletitle{Model Cards for Model Reporting}. In
  \bibinfo{booktitle}{\emph{Proceedings of the Conference on Fairness,
  Accountability, and Transparency}} (Atlanta, GA, USA)
  \emph{(\bibinfo{series}{FAT* '19})}. \bibinfo{publisher}{Association for
  Computing Machinery}, \bibinfo{address}{New York, NY, USA},
  \bibinfo{pages}{220–229}.
\newblock
\showISBNx{9781450361255}
\urldef\tempurl%
\url{https://doi.org/10.1145/3287560.3287596}
\showDOI{\tempurl}


\bibitem[Molfetta et~al\mbox{.}(2026)]%
        {molfetta-etal-2026-sycophants}
\bibfield{author}{\bibinfo{person}{Lorenzo Molfetta}, \bibinfo{person}{Alessio
  Cocchieri}, \bibinfo{person}{Luca Ragazzi}, \bibinfo{person}{Ilaria
  Bartolini}, \bibinfo{person}{Marco Patella}, {and} \bibinfo{person}{Gianluca
  Moro}.} \bibinfo{year}{2026}\natexlab{}.
\newblock \showarticletitle{Sycophants in the Courtroom: Are {LLM}s Fragile to
  Juridical Authority and Evolving Legal Standards?}. In
  \bibinfo{booktitle}{\emph{Proceedings of the 64th Annual Meeting of the
  {A}ssociation for {C}omputational {L}inguistics (Volume 1: Long Papers)}},
  \bibfield{editor}{\bibinfo{person}{Maria Liakata},
  \bibinfo{person}{Viviane~P. Moreira}, \bibinfo{person}{Jiajun Zhang}, {and}
  \bibinfo{person}{David Jurgens}} (Eds.). \bibinfo{publisher}{Association for
  Computational Linguistics}, \bibinfo{address}{San Diego, California, United
  States}, \bibinfo{pages}{10865--10886}.
\newblock
\showISBNx{979-8-89176-390-6}
\urldef\tempurl%
\url{https://doi.org/10.18653/v1/2026.acl-long.497}
\showDOI{\tempurl}


\bibitem[{New York State Bar Association Task Force on Artificial
  Intelligence}(2024)]%
        {nysba2024ai}
\bibfield{author}{\bibinfo{person}{{New York State Bar Association Task Force
  on Artificial Intelligence}}.} \bibinfo{year}{2024}\natexlab{}.
\newblock \bibinfo{booktitle}{\emph{Report and Recommendations of the New York
  State Bar Association Task Force on Artificial Intelligence}}.
\newblock \bibinfo{type}{{T}echnical {R}eport}. \bibinfo{institution}{New York
  State Bar Association}.
\newblock
\urldef\tempurl%
\url{https://nysba.org/wp-content/uploads/2022/03/2024-April-Report-and-Recommendations-of-the-Task-Force-on-Artificial-Intelligence.pdf}
\showURL{%
\tempurl}


\bibitem[{OpenAI}(2022)]%
        {openai2022chatgpt}
\bibfield{author}{\bibinfo{person}{{OpenAI}}.} \bibinfo{year}{2022}\natexlab{}.
\newblock \bibinfo{title}{Introducing ChatGPT}.
\newblock
\newblock
\urldef\tempurl%
\url{https://openai.com/index/chatgpt/}
\showURL{%
\tempurl}
\newblock
\shownote{Accessed: 2026-08-17}.


\bibitem[{OpenAI}(2023)]%
        {openai2023gpt4}
\bibfield{author}{\bibinfo{person}{{OpenAI}}.} \bibinfo{year}{2023}\natexlab{}.
\newblock \bibinfo{title}{{GPT-4}}.
\newblock
\newblock
\urldef\tempurl%
\url{https://openai.com/index/gpt-4-research/}
\showURL{%
\tempurl}
\newblock
\shownote{Accessed: 2026-08-24}.


\bibitem[Painter(2011)]%
        {painter2011pro}
\bibfield{author}{\bibinfo{person}{Richard~W Painter}.}
  \bibinfo{year}{2011}\natexlab{}.
\newblock \showarticletitle{Pro Se Litigation in Times of Financial
  Hardship—A Legal Crisis and Its Solutions}.
\newblock \bibinfo{journal}{\emph{Family Law Quarterly}} \bibinfo{volume}{45},
  \bibinfo{number}{1} (\bibinfo{year}{2011}), \bibinfo{pages}{45--94}.
\newblock


\bibitem[Palan and Schitter(2018)]%
        {palan2018prolific}
\bibfield{author}{\bibinfo{person}{Stefan Palan} {and}
  \bibinfo{person}{Christian Schitter}.} \bibinfo{year}{2018}\natexlab{}.
\newblock \showarticletitle{Prolific.ac—A subject pool for online experiments}.
\newblock \bibinfo{journal}{\emph{Journal of behavioral and experimental
  finance}}  \bibinfo{volume}{17} (\bibinfo{year}{2018}),
  \bibinfo{pages}{22--27}.
\newblock


\bibitem[Pay(2014)]%
        {pay2014teaching}
\bibfield{author}{\bibinfo{person}{Cynthia Pay}.}
  \bibinfo{year}{2014}\natexlab{}.
\newblock \showarticletitle{Teaching Cultural Competency in Legal Clinics}.
\newblock \bibinfo{journal}{\emph{JL \& Soc. Pol'y}}  \bibinfo{volume}{23}
  (\bibinfo{year}{2014}), \bibinfo{pages}{i}.
\newblock


\bibitem[Phadke(2025)]%
        {Phadke2025Exit}
\bibfield{author}{\bibinfo{person}{Shruti Phadke}.}
  \bibinfo{year}{2025}\natexlab{}.
\newblock \showarticletitle{Exit Stories: Using Reddit Self-Disclosures to
  Understand Disengagement from Problematic Communities}.
\newblock \bibinfo{journal}{\emph{Proc. ACM Hum.-Comput. Interact.}}
  \bibinfo{volume}{9}, \bibinfo{number}{7}, Article
  \bibinfo{articleno}{CSCW411} (\bibinfo{date}{Oct.} \bibinfo{year}{2025}),
  \bibinfo{numpages}{27}~pages.
\newblock
\urldef\tempurl%
\url{https://doi.org/10.1145/3757592}
\showDOI{\tempurl}


\bibitem[Rhode(2004)]%
        {rhode2004access}
\bibfield{author}{\bibinfo{person}{Deborah~L Rhode}.}
  \bibinfo{year}{2004}\natexlab{}.
\newblock \bibinfo{booktitle}{\emph{Access to Justice}}.
\newblock \bibinfo{publisher}{Oxford University Press}.
\newblock


\bibitem[Rhode(2008)]%
        {rhode2008whatever}
\bibfield{author}{\bibinfo{person}{Deborah~L Rhode}.}
  \bibinfo{year}{2008}\natexlab{}.
\newblock \showarticletitle{Whatever Happened to Access to Justice}.
\newblock \bibinfo{journal}{\emph{Loy. LAL Rev.}}  \bibinfo{volume}{42}
  (\bibinfo{year}{2008}), \bibinfo{pages}{869}.
\newblock


\bibitem[Rhode(2015)]%
        {rhode2015trouble}
\bibfield{author}{\bibinfo{person}{Deborah~L Rhode}.}
  \bibinfo{year}{2015}\natexlab{}.
\newblock \bibinfo{booktitle}{\emph{The Trouble with Lawyers}}.
\newblock \bibinfo{publisher}{Oxford University Press}.
\newblock


\bibitem[Rivas-Echeverr{\'\i}a et~al\mbox{.}(2025)]%
        {rivas2025legalbot}
\bibfield{author}{\bibinfo{person}{Francklin Rivas-Echeverr{\'\i}a},
  \bibinfo{person}{Leo~Thomas Ramos}, \bibinfo{person}{Jos{\'e}~Luis Ibarra},
  \bibinfo{person}{Sonia Zerpa-Bonillo}, \bibinfo{person}{Stalin Arciniegas},
  {and} \bibinfo{person}{Marilena Asprino-Salas}.}
  \bibinfo{year}{2025}\natexlab{}.
\newblock \showarticletitle{LegalBot-EC: An LLM-Based Chatbot for Legal Assistance in Ecuadorian Law}.
\newblock \bibinfo{journal}{\emph{IEEE Access}}  \bibinfo{volume}{13}
  (\bibinfo{year}{2025}), \bibinfo{pages}{106817--106833}.
\newblock


\bibitem[Sandefur(2016)]%
        {sandefur2016we}
\bibfield{author}{\bibinfo{person}{Rebecca~L Sandefur}.}
  \bibinfo{year}{2016}\natexlab{}.
\newblock \showarticletitle{What We Know and Need to Know about the Legal Needs of the Public}.
\newblock \bibinfo{journal}{\emph{South Carolina law review}}
  \bibinfo{volume}{67}, \bibinfo{number}{2} (\bibinfo{year}{2016}),
  \bibinfo{pages}{16}.
\newblock


\bibitem[Sansone and Sperl{\'\i}(2022)]%
        {sansone2022legal}
\bibfield{author}{\bibinfo{person}{Carlo Sansone} {and}
  \bibinfo{person}{Giancarlo Sperl{\'\i}}.} \bibinfo{year}{2022}\natexlab{}.
\newblock \showarticletitle{Legal Information Retrieval systems: State-of-the-art and open issues}.
\newblock \bibinfo{journal}{\emph{Information Systems}}  \bibinfo{volume}{106}
  (\bibinfo{year}{2022}), \bibinfo{pages}{101967}.
\newblock


\bibitem[Santana et~al\mbox{.}(2025)]%
        {santana2025responsible}
\bibfield{author}{\bibinfo{person}{Vagner Figueredo~de Santana},
  \bibinfo{person}{Sara~E Berger}, \bibinfo{person}{Heloisa Candello},
  \bibinfo{person}{Tiago Machado}, \bibinfo{person}{Cassia~Sampaio Sanctos},
  \bibinfo{person}{Tianyu Su}, {and} \bibinfo{person}{Lemara Williams}.}
  \bibinfo{year}{2025}\natexlab{}.
\newblock \showarticletitle{Responsible Prompting Recommendation: Fostering Responsible AI Practices in Prompting-Time}. In
  \bibinfo{booktitle}{\emph{Proceedings of the 2025 CHI Conference on Human
  Factors in Computing Systems}}. \bibinfo{pages}{1--30}.
\newblock


\bibitem[Schofield et~al\mbox{.}(2017)]%
        {schofield2017pulling}
\bibfield{author}{\bibinfo{person}{Alexandra Schofield},
  \bibinfo{person}{M{\aa}ns Magnusson}, {and} \bibinfo{person}{David Mimno}.}
  \bibinfo{year}{2017}\natexlab{}.
\newblock \showarticletitle{Pulling Out the Stops: Rethinking Stopword Removal for Topic Models}. In \bibinfo{booktitle}{\emph{Proceedings of the 15th
  Conference of the European Chapter of the Association for Computational
  Linguistics: Volume 2, short papers}}. \bibinfo{pages}{432--436}.
\newblock


\bibitem[Seabrooke et~al\mbox{.}(2024)]%
        {Seabrooke2024Survey}
\bibfield{author}{\bibinfo{person}{Tina Seabrooke}, \bibinfo{person}{Eike
  Schneiders}, \bibinfo{person}{Liz Dowthwaite}, \bibinfo{person}{Joshua
  Krook}, \bibinfo{person}{Natalie Leesakul}, \bibinfo{person}{Jeremie Clos},
  \bibinfo{person}{Horia Maior}, {and} \bibinfo{person}{Joel Fischer}.}
  \bibinfo{year}{2024}\natexlab{}.
\newblock \showarticletitle{A Survey of Lay People's Willingness to Generate
  Legal Advice using Large Language Models (LLMs)}. In
  \bibinfo{booktitle}{\emph{Proceedings of the Second International Symposium
  on Trustworthy Autonomous Systems}} (Austin, TX, USA)
  \emph{(\bibinfo{series}{TAS '24})}. \bibinfo{publisher}{Association for
  Computing Machinery}, \bibinfo{address}{New York, NY, USA}, Article
  \bibinfo{articleno}{33}, \bibinfo{numpages}{5}~pages.
\newblock
\showISBNx{9798400709890}
\urldef\tempurl%
\url{https://doi.org/10.1145/3686038.3686043}
\showDOI{\tempurl}


\bibitem[Shankar et~al\mbox{.}(2024)]%
        {shankar2024validates}
\bibfield{author}{\bibinfo{person}{Shreya Shankar}, \bibinfo{person}{JD
  Zamfirescu-Pereira}, \bibinfo{person}{Bj{\"o}rn Hartmann},
  \bibinfo{person}{Aditya Parameswaran}, {and} \bibinfo{person}{Ian Arawjo}.}
  \bibinfo{year}{2024}\natexlab{}.
\newblock \showarticletitle{Who Validates the Validators? Aligning LLM-Assisted Evaluation of LLM Outputs with Human Preferences}. In
  \bibinfo{booktitle}{\emph{Proceedings of the 37th Annual ACM Symposium on
  User Interface Software and Technology}}. \bibinfo{pages}{1--14}.
\newblock


\bibitem[Shi et~al\mbox{.}(2026)]%
        {shi2026plawbench}
\bibfield{author}{\bibinfo{person}{Yuzhen Shi}, \bibinfo{person}{Huanghai Liu},
  \bibinfo{person}{Song Gaojie}, \bibinfo{person}{Xu Xinran},
  \bibinfo{person}{Yubo Ma}, \bibinfo{person}{Tianyi Tang}, \bibinfo{person}{Li
  Zhang}, \bibinfo{person}{Qingjing Chen}, \bibinfo{person}{Feng Di},
  \bibinfo{person}{Wenbo Lv}, {et~al\mbox{.}}} \bibinfo{year}{2026}\natexlab{}.
\newblock \showarticletitle{PLAWBENCH: A Rubric-Based Benchmark for Evaluating LLMs in Real-World Legal Practice}. In \bibinfo{booktitle}{\emph{Proceedings
  of the 64th Annual Meeting of the Association for Computational Linguistics
  (Volume 1: Long Papers)}}. \bibinfo{pages}{10067--10116}.
\newblock


\bibitem[Silver(1968)]%
        {silver1968imminent}
\bibfield{author}{\bibinfo{person}{Carol~Ruth Silver}.}
  \bibinfo{year}{1968}\natexlab{}.
\newblock \showarticletitle{The Imminent Failure of Legal Services for the
  Poor: Why and How to Limit Caseload}.
\newblock \bibinfo{journal}{\emph{J. Urb. L.}}  \bibinfo{volume}{46}
  (\bibinfo{year}{1968}), \bibinfo{pages}{217}.
\newblock


\bibitem[Subramonyam et~al\mbox{.}(2024)]%
        {subramonyam2024bridging}
\bibfield{author}{\bibinfo{person}{Hari Subramonyam}, \bibinfo{person}{Roy
  Pea}, \bibinfo{person}{Christopher Pondoc}, \bibinfo{person}{Maneesh
  Agrawala}, {and} \bibinfo{person}{Colleen Seifert}.}
  \bibinfo{year}{2024}\natexlab{}.
\newblock \showarticletitle{Bridging the Gulf of Envisioning: Cognitive Challenges in Prompt Based Interactions with LLMs}. In
  \bibinfo{booktitle}{\emph{Proceedings of the 2024 CHI Conference on Human
  Factors in Computing Systems}}. \bibinfo{pages}{1--19}.
\newblock


\bibitem[Team et~al\mbox{.}(2023)]%
        {team2023gemini}
\bibfield{author}{\bibinfo{person}{Gemini Team}, \bibinfo{person}{Rohan Anil},
  \bibinfo{person}{Sebastian Borgeaud}, \bibinfo{person}{Jean-Baptiste
  Alayrac}, \bibinfo{person}{Jiahui Yu}, \bibinfo{person}{Radu Soricut},
  \bibinfo{person}{Johan Schalkwyk}, \bibinfo{person}{Andrew~M Dai},
  \bibinfo{person}{Anja Hauth}, \bibinfo{person}{Katie Millican},
  {et~al\mbox{.}}} \bibinfo{year}{2023}\natexlab{}.
\newblock \showarticletitle{Gemini: a family of highly capable multimodal
  models}.
\newblock \bibinfo{journal}{\emph{arXiv preprint arXiv:2312.11805}}
  (\bibinfo{year}{2023}).
\newblock


\bibitem[Team et~al\mbox{.}(2026)]%
        {team2026kimi}
\bibfield{author}{\bibinfo{person}{Kimi Team}, \bibinfo{person}{Tongtong Bai},
  \bibinfo{person}{Yifan Bai}, \bibinfo{person}{Yiping Bao},
  \bibinfo{person}{Jianfeng Cai}, \bibinfo{person}{Xinyuan Cai},
  \bibinfo{person}{Peizhou Cao}, \bibinfo{person}{Yuxuan Cao},
  \bibinfo{person}{Ziwei Chai}, \bibinfo{person}{Y Charles}, {et~al\mbox{.}}}
  \bibinfo{year}{2026}\natexlab{}.
\newblock \showarticletitle{Kimi k3: Open frontier intelligence}.
\newblock \bibinfo{journal}{\emph{arXiv preprint arXiv:2607.24653}}
  (\bibinfo{year}{2026}).
\newblock


\bibitem[Touvron et~al\mbox{.}(2023)]%
        {touvron2023llama}
\bibfield{author}{\bibinfo{person}{Hugo Touvron}, \bibinfo{person}{Thibaut
  Lavril}, \bibinfo{person}{Gautier Izacard}, \bibinfo{person}{Xavier
  Martinet}, \bibinfo{person}{Marie-Anne Lachaux},
  \bibinfo{person}{Timoth{\'e}e Lacroix}, \bibinfo{person}{Baptiste
  Rozi{\`e}re}, \bibinfo{person}{Naman Goyal}, \bibinfo{person}{Eric Hambro},
  \bibinfo{person}{Faisal Azhar}, {et~al\mbox{.}}}
  \bibinfo{year}{2023}\natexlab{}.
\newblock \showarticletitle{Llama: Open and efficient foundation language
  models}.
\newblock \bibinfo{journal}{\emph{arXiv preprint arXiv:2302.13971}}
  (\bibinfo{year}{2023}).
\newblock


\bibitem[Truong et~al\mbox{.}(2006)]%
        {truong2006storyboarding}
\bibfield{author}{\bibinfo{person}{Khai~N. Truong}, \bibinfo{person}{Gillian~R.
  Hayes}, {and} \bibinfo{person}{Gregory~D. Abowd}.}
  \bibinfo{year}{2006}\natexlab{}.
\newblock \showarticletitle{Storyboarding: an empirical determination of best
  practices and effective guidelines}. In \bibinfo{booktitle}{\emph{Proceedings
  of the 6th Conference on Designing Interactive Systems}} (University Park,
  PA, USA) \emph{(\bibinfo{series}{DIS '06})}. \bibinfo{publisher}{Association
  for Computing Machinery}, \bibinfo{address}{New York, NY, USA},
  \bibinfo{pages}{12–21}.
\newblock
\showISBNx{1595933670}
\urldef\tempurl%
\url{https://doi.org/10.1145/1142405.1142410}
\showDOI{\tempurl}


\bibitem[Van~Rooij(2020)]%
        {van2020people}
\bibfield{author}{\bibinfo{person}{Benjamin Van~Rooij}.}
  \bibinfo{year}{2020}\natexlab{}.
\newblock \showarticletitle{Do People Know the Law? Empirical Evidence about Legal Knowledge and Its Implications for Compliance}.
\newblock \bibinfo{journal}{\emph{Van Rooij, B.'Do people know the law}}
  (\bibinfo{year}{2020}).
\newblock


\bibitem[Wan et~al\mbox{.}(2025)]%
        {wan2025hashtag}
\bibfield{author}{\bibinfo{person}{Ruyuan Wan}, \bibinfo{person}{Lingbo Tong},
  \bibinfo{person}{Tiffany Knearem}, \bibinfo{person}{Toby Jia-Jun Li},
  \bibinfo{person}{Ting-Hao'Kenneth' Huang}, {and} \bibinfo{person}{Qunfang
  Wu}.} \bibinfo{year}{2025}\natexlab{}.
\newblock \showarticletitle{Hashtag Re-Appropriation for Audience Control on Recommendation-Driven Social Media Xiaohongshu (rednote)}. In
  \bibinfo{booktitle}{\emph{Proceedings of the 2025 CHI conference on human
  factors in computing systems}}. \bibinfo{pages}{1--25}.
\newblock


\bibitem[Wang et~al\mbox{.}(2019)]%
        {wang2019persuasion}
\bibfield{author}{\bibinfo{person}{Xuewei Wang}, \bibinfo{person}{Weiyan Shi},
  \bibinfo{person}{Richard Kim}, \bibinfo{person}{Yoojung Oh},
  \bibinfo{person}{Sijia Yang}, \bibinfo{person}{Jingwen Zhang}, {and}
  \bibinfo{person}{Zhou Yu}.} \bibinfo{year}{2019}\natexlab{}.
\newblock \showarticletitle{Persuasion for Good: Towards a Personalized Persuasive Dialogue System for Social Good}. In
  \bibinfo{booktitle}{\emph{Proceedings of the 57th annual meeting of the
  association for computational linguistics}}. \bibinfo{pages}{5635--5649}.
\newblock


\bibitem[Wasi et~al\mbox{.}(2026)]%
        {wasi2026mina}
\bibfield{author}{\bibinfo{person}{Azmine~Toushik Wasi}, \bibinfo{person}{Wahid
  Faisal}, \bibinfo{person}{Mst~Rafia Islam}, {and} \bibinfo{person}{Md~Rizwan
  Parvez}.} \bibinfo{year}{2026}\natexlab{}.
\newblock \showarticletitle{Mina: A Multilingual LLM-Powered Legal Assistant
  Agent for Empowering Access to Justice in Bangladesh}. In
  \bibinfo{booktitle}{\emph{Findings of the Association for Computational
  Linguistics: ACL 2026}}. \bibinfo{pages}{25980--26028}.
\newblock


\bibitem[Wei and Bi(2024)]%
        {wei2024uncovering}
\bibfield{author}{\bibinfo{person}{Shiyao Wei} {and} \bibinfo{person}{Ran Bi}.}
  \bibinfo{year}{2024}\natexlab{}.
\newblock \showarticletitle{Uncovering the Evolution of Topics about AI Painting: Dynamic Topic Modeling of 180k Discourse Data in an Online Community}. In \bibinfo{booktitle}{\emph{Proceedings of the 17th
  International Conference on Educational Data Mining}}.
  \bibinfo{pages}{672--678}.
\newblock


\bibitem[{World Population Review}(2026)]%
        {worldpopulationreview2026reddit}
\bibfield{author}{\bibinfo{person}{{World Population Review}}.}
  \bibinfo{year}{2026}\natexlab{}.
\newblock \bibinfo{title}{Reddit Users by Country 2026}.
\newblock
\newblock
\urldef\tempurl%
\url{https://worldpopulationreview.com/country-rankings/reddit-users-by-country}
\showURL{%
\tempurl}
\newblock
\shownote{Accessed: 2026-08-26}.


\bibitem[Xiao et~al\mbox{.}(2019)]%
        {xiao2019should}
\bibfield{author}{\bibinfo{person}{Ziang Xiao}, \bibinfo{person}{Po-Shiun Ho},
  \bibinfo{person}{Xinran Wang}, \bibinfo{person}{Karrie Karahalios}, {and}
  \bibinfo{person}{Hari Sundaram}.} \bibinfo{year}{2019}\natexlab{}.
\newblock \showarticletitle{Should We Use an Abstract Comic Form to Persuade?: Experiments with Online Charitable Donation}.
\newblock \bibinfo{journal}{\emph{Proceedings of the ACM on Human-Computer
  Interaction}} \bibinfo{volume}{3}, \bibinfo{number}{CSCW}
  (\bibinfo{year}{2019}), \bibinfo{pages}{1--28}.
\newblock


\bibitem[Yuan et~al\mbox{.}(2026)]%
        {yuan2026lecode}
\bibfield{author}{\bibinfo{person}{Weikang Yuan}, \bibinfo{person}{Kaisong
  Song}, \bibinfo{person}{Zhuoren Jiang}, \bibinfo{person}{Junjie Cao},
  \bibinfo{person}{Yujie Zhang}, \bibinfo{person}{Jun Lin},
  \bibinfo{person}{Kun Kuang}, \bibinfo{person}{Ji Zhang}, {and}
  \bibinfo{person}{Xiaozhong Liu}.} \bibinfo{year}{2026}\natexlab{}.
\newblock \showarticletitle{LeCoDe: A Benchmark Dataset for Interactive Legal
  Consultation Dialogue Evaluation}. In \bibinfo{booktitle}{\emph{Proceedings
  of the 64th Annual Meeting of the Association for Computational Linguistics
  (Volume 1: Long Papers)}}. \bibinfo{pages}{36019--36048}.
\newblock


\bibitem[Zeng et~al\mbox{.}(2026)]%
        {zeng2026glm}
\bibfield{author}{\bibinfo{person}{Aohan Zeng}, \bibinfo{person}{Xin Lv},
  \bibinfo{person}{Zhenyu Hou}, \bibinfo{person}{Zhengxiao Du},
  \bibinfo{person}{Qinkai Zheng}, \bibinfo{person}{Bin Chen},
  \bibinfo{person}{Da Yin}, \bibinfo{person}{Chendi Ge},
  \bibinfo{person}{Chenghua Huang}, \bibinfo{person}{Chengxing Xie},
  {et~al\mbox{.}}} \bibinfo{year}{2026}\natexlab{}.
\newblock \showarticletitle{Glm-5: from vibe coding to agentic engineering}.
\newblock \bibinfo{journal}{\emph{arXiv preprint arXiv:2602.15763}}
  (\bibinfo{year}{2026}).
\newblock


\end{thebibliography}

\newpage
\appendix

\section{Study 1: Reddit Analysis}

\subsection{Keywords for Filtering}
\label{appendix_filteringkeyword}

`legal', `law', `laws', `lawyer', `lawyers', `attorney', `attorneys', `court', `courts', `lawsuit', `lawsuits', `sue', `sues', `sued', `suing', `liable', `liability', `settlement', `settlements', `appeal', `appeals', `appealed', `contract', `contracts', `redline', `redlining', `insurance', `insurances', `tax', `taxes', `small claim', `small claims', `smallclaim', `smallclaims', `negotiate', `negotiates', `negotiated', `negotiating', `negotiation', `negotiations', `dispute', `disputes', `disputed', `litigation', `litigate', `litigates', `litigated', `litigating', `litigator'

\section{Study 2: Interview}

\subsection{Initial Semi-structured Interview Questions}
\label{Appendix:interviewquestions}


\begin{itemize}
    \item Have you previously used AI systems for legal tasks? If so, how?
    \item What do you see as the challenges or concerns of using AI systems for legal tasks by laypersons?
    \item What kinds of legal tasks do you think are acceptable or unacceptable uses of AI systems by laypersons? How do you decide?
\end{itemize}

\subsection{Storyboard Design}
\label{app:storyboardexp}

Together, the three storyboards depicted the scenario of Sarah, a hypothetical pro se litigant who uses AI systems to navigate the legal system.
The storyline drew on findings from Study 1, in which legal laypersons described turning to AI systems for legal tasks, including predicting case outcomes (\S\ref{subsubsec:predoutcome}), retrieving relevant laws (\S\ref{subsubsec:retlaw}), and drafting court filings (\S\ref{subsubsec:disputeres}), often because they could not afford legal professionals (\S\ref{study1finding:affordlawyer}).
To illustrate the challenges identified in Study 1, we organized them into three phases of human-AI interaction, which led us to create one storyboard for each phase: making sense of system capabilities before use, formulating prompts during use, and verifying outputs after use.

Storyboard 1 focused on laypersons' uncertainty about system capabilities (\S\ref{subsubsec:lackailegalliteracy}) and their difficulty interpreting publicly reported system performance (\S\ref{subsubsec:publicdis}). Its reflection questions were intended to invite participants to consider how AI legal aid systems should be evaluated and their performance communicated so that laypersons can understand the systems' capabilities and limitations before use.

Storyboard 2 illustrated the difficulty laypersons faced in formulating prompts when seeking legal help from AI systems due to limited AI and legal literacy (\S\ref{subsubsec:lackailegalliteracy}), which could lead to prompts that bias the model's responses.
Its reflection questions were designed to prompt participants to consider how to support laypersons in formulating prompts and seeking AI legal aid more responsibly.

Storyboard 3 depicted imperfect AI outputs, including hallucination and sycophancy (\S\ref{subsubsec:hallucaination}), and the difficulties laypersons face in recognizing these imperfections due to limited AI and legal literacy (\S\ref{subsubsec:lackailegalliteracy}). Its reflection questions were designed to invite participants to consider how to help laypersons interpret and verify AI outputs.

\subsection{Design Concepts and Mockups}
\label{app:designconcepts}

The design concepts were informed by the challenges users encountered when using AI systems for legal aid (\S\ref{study1findings:challenges}), the coping strategies they developed to overcome these challenges (\S\ref{study1findings:copingstrat}), and prior HCI research (e.g., papers referenced in \S\ref{study2method:designconcept}).
The research team conducted three rounds of brainstorming to generate design ideas aimed at helping laypersons overcome the challenges identified in Study 1. We organized these ideas according to the phase of human-AI interaction each one supported: understanding system capabilities before use, formulating prompts during use, and verifying outputs after use. We then merged or removed ideas that addressed similar challenges to reduce repetition and avoid overwhelming participants with too many concepts.
For example, we initially brainstormed a verification checklist that would guide users in evaluating AI-generated legal information, and an output comparator that would allow users to compare responses from multiple AI models.
We later combined these ideas into the \textsc{Legal Output Verifier}. Through this process, we developed three design concepts.
Below, we describe how findings from Study 1 inspired each design concept.

\paragraph{\textsc{Community Model Card}.}

\begin{figure*}[t]
    \centering    
    \includegraphics[width=0.5\linewidth]{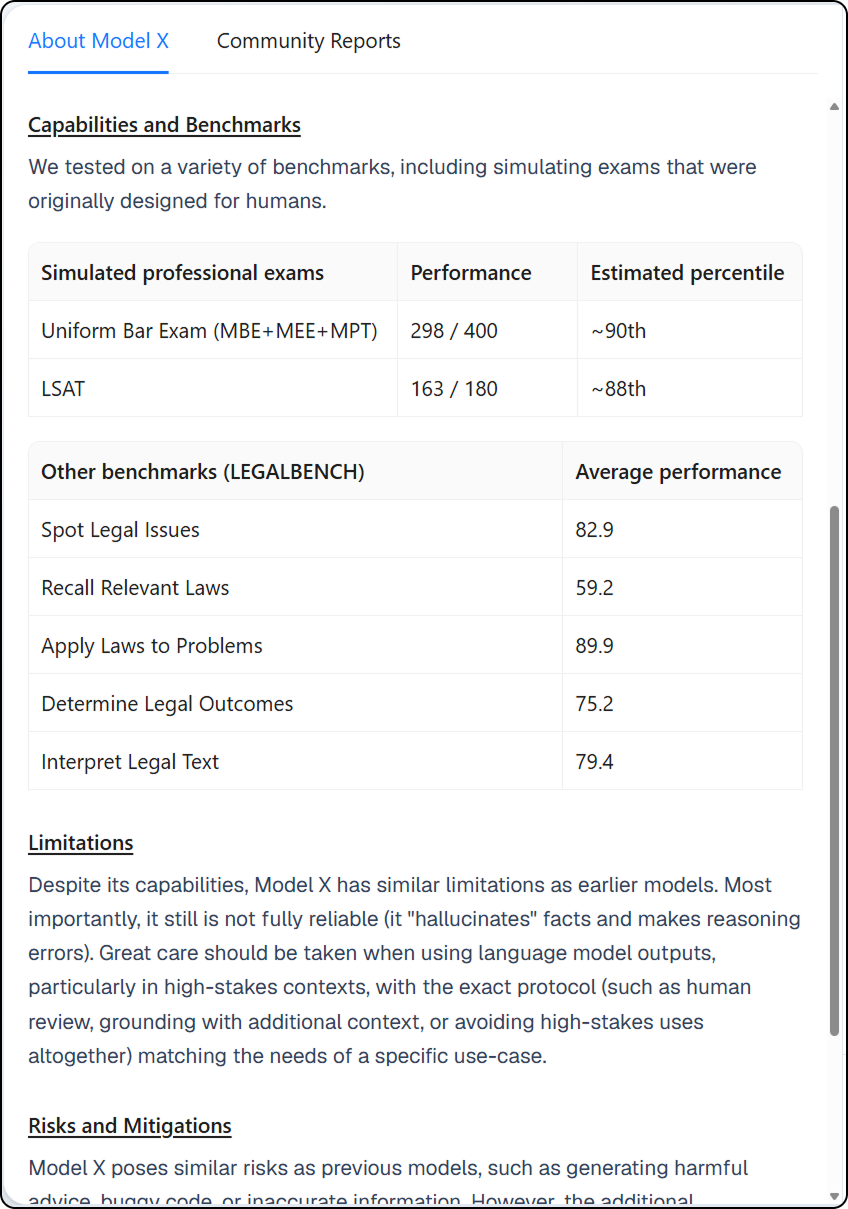}
    \caption{An example Model Card shown in the design concept of \textsc{Community Model Card} adapted from GPT-4~\cite{openai2023gpt4}. The Model Card included an introduction of the model, model details (e.g., context window, knowledge cut-off date, or tool calling support), performance on benchmarks (i.e., professional exams ~\cite{achiam2023gpt}, LegalBench ~\cite{guha2023legalbench}), limitations, and usage recommendations for high-stakes contexts.}
    \label{fig:mockupsmodelcard}
    \Description{An example Model Card shown in the design concept of Community Model Card adapted from GPT-4 [72]. The figure has four sections: Model Details, Capabilities and Benchmarks, Limitations, and Risks and Mitigations. Model Details lists technical information such as context window, knowledge cutoff, release date, and supported capabilities. Capabilities and Benchmarks reports performance on the bar exam, LSAT, and LEGALBENCH. The Limitations section describes the possibility of hallucinations. The Risks and Mitigations section describes potential risks of the model generating harmful or inaccurate advice and cautions the use of the model for high-stakes tasks.}
\end{figure*}

In Study 1, users reported difficulties interpreting public disclosures of model performance (\S\ref{subsubsec:publicdis}) and understanding what different AI systems could reliably do (\S\ref{subsubsec:lackailegalliteracy}). To cope with these challenges, users turned to online communities (e.g., Reddit) to seek help and to discuss and learn about the capabilities and limitations of AI systems for legal aid (\S\ref{study1findings:devailiteracy}). This reveals an interesting phenomenon in which end users evaluated AI systems for legal aid through personal use and shared their experiences to help others decide whether and when to use them. These discussions turned online communities like Reddit into repositories of `end-user audits'~\cite{deng2025weaudit} of AI systems for legal aid.
Inspired by this observation, the \textsc{Community Model Card} extends existing developer-authored model cards, which document AI models' intended uses, benchmark performance, and limitations~\cite{10.1145/3287560.3287596, 10.1145/3531146.3533108}, by incorporating bottom-up evaluations and experiences from end users. The mockup also includes an example of a standard model card adapted from GPT-4~\cite{openai2023gpt4} (Appendix Figure~\ref{fig:mockupsmodelcard}).

\paragraph{\textsc{Legal Prompt Formulator}.}

In Study 1, many users described difficulties formulating effective prompts when seeking legal help from AI systems (\S\ref{subsubsec:lackailegalliteracy}). We observed that online communities like Reddit served as prompt repositories where users shared prompts and prompting strategies with one another (\S\ref{study1findings:devailiteracy}). Inspired by this observation, as well as by prior HCI work on scaffolding prompt formulation~\cite{santana2025responsible, macneil2023prompt, subramonyam2024bridging}, the \textsc{Legal Prompt Formulator} explores how interfaces could offer in-situ support for formulating legal prompts, for example by helping laypersons recognize what legal information they may need to include in a prompt.

\paragraph{\textsc{Legal Output Verifier}.} 

Lastly, many posts in Study 1 noted the risk of AI systems generating imperfect outputs when offering legal aid, including hallucinations, bias, and sycophancy (\S\ref{subsubsec:hallucaination}). Users also described lacking the AI and legal expertise needed to interpret and evaluate system outputs, sometimes without recognizing that the information they received could be incorrect (\S\ref{subsubsec:lackailegalliteracy}).
To cope with these challenges, users shared strategies for verifying model outputs, such as validating legal references and comparing responses across different prompts or models (\S\ref{study1findings:auditAI}).
Prior HCI work has also proposed affordances that help users verify system outputs, such as providing citations~\cite{gao2023enabling} or enabling comparison across responses~\cite{arawjo2024chainforge, gero2024supporting}.
The \textsc{Legal Output Verifier} builds on these ideas by exploring how in-situ guidance could help laypersons interpret and evaluate AI-generated legal information or advice.

\subsection{Findings from the Initial Semi-structured Interview}
\label{study2findingsrep:all}

Below, we summarize findings from Study 2 that overlap with findings from Study 1 related to RQ2 and RQ3. When relevant, we summarize our findings using the same codes we developed for Study 1 to maintain consistency (Table ~\ref{tab:thematicanalysis-codes}). 

\subsubsection{\textbf{RQ2: How do laypersons report using AI systems for legal aid?}}
\label{study2findings:usecase}

All legal professionals and laypersons viewed AI systems as having the potential to expand access to justice, especially for people who cannot afford lawyers.
Eight out of ten legal layperson participants described having used AI systems for legal aid, including predicting legal outcomes (2), retrieving relevant laws (7), interpreting and applying the law (7), analyzing legal situations and evidence (5), formulating arguments for negotiation and defense (3), drafting legal documents for dispute resolution (1), reading contracts (1), reviewing contracts (1), collaborating with lawyers (2), and obtaining emotional support (2).

\subsubsection{\textbf{RQ3: What challenges do laypersons face when using AI systems for legal aid?}}
\label{study2findings:challenges}

First, participants highlighted the potential limitations of AI models (i.e., LLMs), including hallucination (13), bias (4), sycophancy (1), and outdated training data (1).
Participants cautioned that benchmarks may not reflect the AI model's ability to perform real-world legal tasks (14) and may give legal laypersons an illusion of model competence (14). 
Five participants expressed privacy concerns about whether users could safely share sensitive legal information with AI systems and how that data will be stored and used. 
In addition, participants noted that legal laypersons may lack AI and legal literacy and therefore may not recognize the limitations of AI systems for legal tasks (9), know how to formulate legal problems when prompting (10), or identify legal errors in seemingly confident output (10).

During the initial semi-structured interview, participants did not draw a clear boundary between what legal tasks AI systems should and should not be allowed to perform for laypersons (15/15), except when AI is used to cause harm to others (e.g., commit a crime).
While participants acknowledged the risks of AI systems offering imperfect legal advice, all participants mentioned that imperfect legal advice may still provide a valuable starting point for people who cannot otherwise access a legal professional (e.g., generating court filings). 
Consequently, participants expressed concerns about training AI models or introducing guardrails to categorically withhold legal advice, which may gatekeep access to justice. 
Rather than having developers determine what legal aid users can access, participants considered preserving users' agency while scaffolding them to recognize the limitations of AI systems and responsibly use imperfect AI systems for legal aid (15/15).

\begin{table*}[t]
\centering

\caption{Topic modeling results for Reddit comments. We removed topic clusters that were not related to our research questions (labeled as unrelated).}
\label{tab:topic-modeling-comments}
\Description{Topic clusters for Reddit comments identified through topic modeling, organized into three columns: topic cluster, number of comments assigned to the cluster, and the 15 most representative keywords. The clusters capture laypersons’ use cases of AI systems for legal tasks as well as challenges and coping strategies. We removed topic clusters that were not related to our research questions from subsequent analysis (labeled as unrelated), such as the use of AI systems for education and medical advice.}
\begin{tabular}{p{0.35\textwidth} p{0.05\textwidth} p{\dimexpr 0.6\textwidth-6\tabcolsep}}
\hline
\textbf{Topic Clusters} & \textbf{Count} & \textbf{Keywords} \\
\hline
Use AI systems to perform legal tasks & 973 & asked, said, did, just, got, told, gave, chatgpt, chat, gpt, didn't, tried, thing, didn, took \\
Use AI systems to interpret the law and public policies & 134 & government, law, political, states, trump, power, rights, state, people, war, federal, economic, justice, laws, president \\
Use AI systems for legal dispute resolution & 1071 & help, helped, i'm, ve, chatgpt, used, i've, work, things, using, insurance, time, just, got, chat \\
Use AI systems for reading, reviewing, and drafting legal documents & 1018 & use, documents, write, work, ask, writing, chatgpt, contracts, contract, like, legal, code, using, text, document \\
Use AI systems for financial-legal tasks & 119 & tax, business, financial, company, pay, taxes, insurance, money, service, services, contract, customer, year, debt, property \\
Challenges of using AI systems for legal aid and coping strategies & 5065 & legal, it's, like, just, chatgpt, law, use, lawyer, good, don't, know, think, i'm, advice, things \\
AI systems generated fake references for court filings & 349 & case, court, lawyer, law, legal, cases, attorney, chatgpt, evidence, judge, lawyers, arguments, lawsuit, state, motion \\
AI systems offer disclaimers or refuse to provide legal advice & 568 & legal, information, provide, specific, laws, important, situation, potential, advice, chatgpt, based, ensure, consider, response, prompt \\
Impact of AI systems on the legal profession & 2117 & ai, lawyers, people, work, going, think, jobs, human, law, time, job, years, need, just, lot \\
Challenges of using AI systems for legal aid and the need for lawyers & 829 & like, want, need, lawyer, just, know, you're, don, make, tell, ask, say, help, right, sure \\
Compare AI systems for general tasks (unrelated) & 199 & claude, gemini, gpt, model, pro, code, context, use, data, legal, models, api, plus, chatgpt, tasks \\
Copyright concerns of AI training data (unrelated) & 91 & ai, openai, data, use, copyright, content, generated, training, privacy, works, models, dr, model, law, tl \\
Use AI systems for general tasks (unrelated) & 212 & ai, human, like, data, systems, based, complex, language, potential, legal, high, especially, intelligence, real, tools \\
Use AI systems for education (unrelated) & 80 & law, school, writing, ai, student, students, bar, academic, exam, write, essay, professor, paper, evidence, work \\
Use AI systems for medical advice (unrelated) & 65 & medical, health, therapist, therapy, doctor, insurance, chatgpt, people, mental, advice, care, real, patient, life, doctors \\
\hline
\end{tabular}
\end{table*}

\begin{table*}[t]
\centering
\caption{Topic modeling results for Reddit submissions. We removed topic clusters that were not related to our research questions (labeled as unrelated).}
\label{tab:topic-modeling-submissions}
\Description{Topic clusters for Reddit submissions identified through topic modeling, organized into three columns: topic cluster, number of submissions assigned to the cluster, and the 15 most representative keywords. The clusters capture laypersons’ use cases of AI systems for legal tasks as well as challenges and coping strategies. The topic clusters highly overlap with those of the Reddit comments. We removed topic clusters that were not related to our research questions from subsequent analysis (labeled as unrelated), such as the use of AI systems for education and medical advice.}
\begin{tabular}{p{0.35\textwidth} p{0.05\textwidth} p{\dimexpr 0.6\textwidth-6\tabcolsep}}
\hline
\textbf{Topic Clusters} & \textbf{Count} & \textbf{Keywords} \\
\hline
Use AI systems to interpret the law and public policies & 16 & federal, government, trump, states, state, political, president, laws, civil, rights, law, public, section, shall, keys \\
Use AI systems for legal dispute resolution & 132 & chatgpt, time, helped, help, used, got, hours, years, chat, months, year, new, letter, days, day \\
Use AI systems for reading, reviewing, and drafting legal documents & 46 & legal, information, provide, data, medical, specific, case, advice, issues, process, personal, document, relevant, terms, situation \\
Use AI systems for financial-legal tasks & 17 & tax, financial, insurance, property, value, taxes, stock, price, market, income, total, rental, based, company, loan \\
Help seeking on how to use AI systems for legal aid & 598 & chatgpt, use, using, i'm, gpt, legal, help, like, questions, chat, work, law, information, text, documents \\
Challenges of using AI systems for legal aid and coping strategies & 430 & just, like, people, ai, asked, know, think, things, don, say, did, right, ve, it's, gpt \\
AI systems generated fake references for court filings & 45 & case, court, chatgpt, lawyer, law, legal, judge, cases, attorney, evidence, lawsuit, used, lawyers, criminal, years \\
Compare AI systems for general tasks (unrelated) & 41 & claude, gemini, ai, code, gpt, model, pro, models, context, analysis, research, better, legal, free, new \\
Impact of AI on human rights (unrelated) & 162 & human, future, it's, rights, question, way, based, time, matter, response, example, need, likely, important, decision \\
Business ideas with AI (unrelated) & 30 & prompt, business, build, gpt, built, app, custom, create, building, use, step, game, check, parking, code \\
Students using AI systems (unrelated) & 32 & ai, want, need, it's, make, think, don't, work, like, know, way, that's, you're, students, openai \\
Storywriting about war (unrelated) & 18 & war, military, government, quebec, world, conflict, create, people, new, peace, violence, international, power, singularity, ukraine \\
Use AI systems for medical advice (unrelated) & 11 & health, real, openai, emotional, mental, life, safety, model, conversation, ethical, public, liability, risk, user, consciousness \\
Storywriting and film recommendation (unrelated) & 20 & gt, love, story, world, writers, write, words, strike, old, film, campaign, society, heart, life, justice \\
Copyright concerns of AI training data (unrelated) & 76 & ai, content, like, human, potential, systems, source, use, companies, jobs, models, data, generated, work, ethical \\
\hline
\end{tabular}
\end{table*}

\begin{table*}[t]
\centering
\caption{Topic clusters after removing unrelated clusters and merging submission and comment clusters with the same topic. We refer to submissions and comments collectively as posts. For thematic analysis, we randomly sampled 100 posts from each of the 11 clusters.}
\label{tab:topic-modeling-finaltopics}
\Description{Topic clusters after removing unrelated clusters and merging submission and comment clusters with the same topic. We refer to submissions and comments collectively as posts. There are three columns: the topic of the cluster, the number of submissions in the cluster, and the number of comments in the cluster. The most prevalent topics centered on legal laypersons’ use cases of AI systems for legal aid (Topics 1-5), along with the challenges they encountered and current coping strategies (Topics 6-9). Prominent use cases included using AI systems for interpreting public policies (n=150), navigating dispute resolution processes (n=1203), reviewing or drafting legal documents (n=1064), and performing financial-legal tasks (n=136).}
\begin{tabular}{p{0.55\textwidth} p{0.13\textwidth} p{0.13\textwidth}}
\hline
\textbf{Topic Clusters} & \textbf{\# Submissions} & \textbf{\# Comments} \\
\hline
\textbf{T1:} Use AI systems to perform legal tasks &  - & 973 \\
\textbf{T2:} Use AI systems to interpret the law and public policies &  16 & 134 \\
\textbf{T3:} Use AI systems for legal dispute resolution &  132 & 1071  \\
\textbf{T4:} Use AI systems for reading, reviewing, and drafting legal documents &  46 & 1018  \\
\textbf{T5:} Use AI systems for financial-legal tasks &  17 & 119  \\
\textbf{T6:} Challenges of using AI systems for legal aid and coping strategies &  430 & 5065  \\
\textbf{T7:} AI systems generated fake references for court filings & 45  & 349  \\
\textbf{T8:} Challenges of using AI systems for legal aid and the need for lawyers & -  & 829 \\
\textbf{T9:} AI systems offer disclaimers or refuse to provide legal advice & -  & 568  \\
\textbf{T10:} Help seeking on how to use AI systems for legal aid & 598 & - \\
\textbf{T11:} Impact of AI systems on the legal profession &  - & 2117 \\
\hline
\end{tabular}
\end{table*}

\begin{table*}[t]
\centering
\caption{Themes and codes from the qualitative analysis.}
\label{tab:thematicanalysis-codes}
\Description{Themes and codes from the qualitative analysis of Study 1, organized into two columns: theme (RQ) and corresponding codes. The five themes cover barriers motivating legal laypersons to use AI systems for legal aid (RQ1), legal use cases and areas of law (RQ2), challenges and concerns of using AI systems for legal aid (RQ3), and strategies for coping with these challenges (RQ4). Numbers in parentheses indicate the number of sampled posts assigned to each code.}
\begin{tabular}{p{0.3\textwidth} p{\dimexpr 0.7\textwidth-6\tabcolsep}}
\hline
\textbf{Theme} & \textbf{Codes} \\
\hline
Barriers that motivated the use of AI systems for legal aid (RQ1) &
lack of legal awareness of rights (21);
feeling emotionally overwhelmed (24);
difficulty finding or affording legal professionals (31);
distrust of legal professionals (14);
difficulty understanding legal language (21);
lack of legal knowledge and experience to navigate disputes (37);
ADHD and dyslexia (2);
foreign law and language barriers (6)
\\
\hline
Laypersons' use cases of AI systems for legal aid (RQ2) &
legal prediction (20);
retrieve relevant law (131);
interpret and apply the law (123);
analyze legal situations and evidence (114);
formulate arguments for negotiation or defense (83);
draft legal documents for dispute resolution (134);
emotional support (22);
find lawyers and programs (15);
collaborate with lawyers (22);
read contracts (32);
review contracts (40);
draft contracts (42)
\\
\hline
Areas of law of legal aid use cases (RQ2) &
unspecified (224);
medical (19);
education (2);
insurance (43);
public policy (60);
criminal law (6);
financial, debt, and loan (23);
tax (52);
business (34);
housing (24);
rental (3);
traffic accident (13);
family law and child custody (16);
employment (23);
disability benefits (2);
sexual assault (1);
obituary (3);
discrimination (2);
consumer issues (32)
\\
\hline
Challenges and concerns of using AI systems for legal aid (RQ3) &
hallucination (132);
bias (10);
sycophancy (15);
outdated training data (8);
privacy and data leakage (18);
systems refusing to provide legal advice (19);
concerns about systems refusing to provide legal advice (37);
illusion of model competence due to public disclosures (17);
benchmarks not reflecting real-world legal performance (17);
changes in system behavior after model updates (5);
difficulty managing context and memory (18);
uncertainty about system capabilities and limitations (62);
difficulty formulating prompts (54);
difficulty verifying system outputs (46)
\\
\hline
Strategies for coping with limitations of AI systems (RQ4) &
ask questions to develop AI literacy (72);
compare and recommend AI systems (75);
recommend when to delegate tasks to AI (40);
share prompting strategies (69);
jailbreak censorship (10);
verify legal references (70);
compare responses across prompts and models (26);
anonymize sensitive information (7)
\\
\hline
\end{tabular}
\end{table*}

\begin{figure*}[t]
    \centering
    \begin{subfigure}{1\linewidth}
        \centering
        \includegraphics[width=1\linewidth]{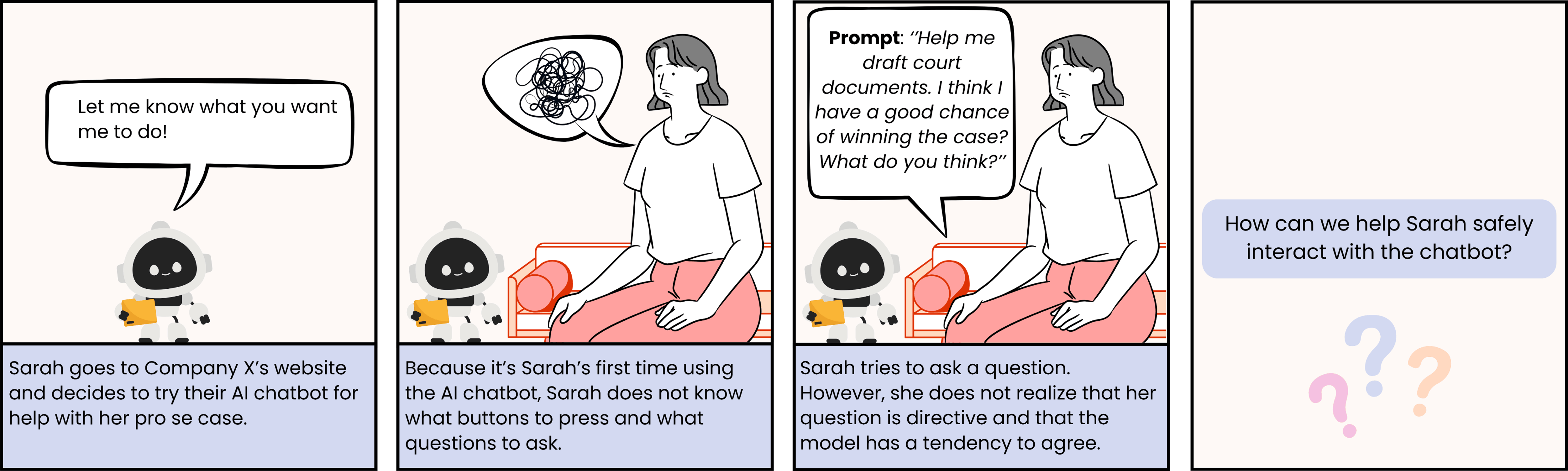}
        \caption{Storyboard 2 on formulating prompts.}
        \label{fig:comic2}
        \Description{Storyboard 2 corresponding to the phase of formulating prompts. Panel 1: Sarah goes to Company X’s website and decides to try their AI chatbot for help with her pro se case.  Panel 2: Because it’s Sarah’s first time using the AI chatbot, Sarah does not know what buttons to press and what questions to ask. Panel 3: Sarah tries to ask a question. However, Sarah does not realize that her question is directive, and the model has a tendency to agree (Prompt: ‘Help me draft court documents. I think I have a good chance of winning the case? What do you think?’).  Panel 4: How can we help Sarah safely interact with the chatbot?}
    \end{subfigure}
    \vspace{0.5em}
    \begin{subfigure}{1\linewidth}
        \centering
        \includegraphics[width=1\linewidth]{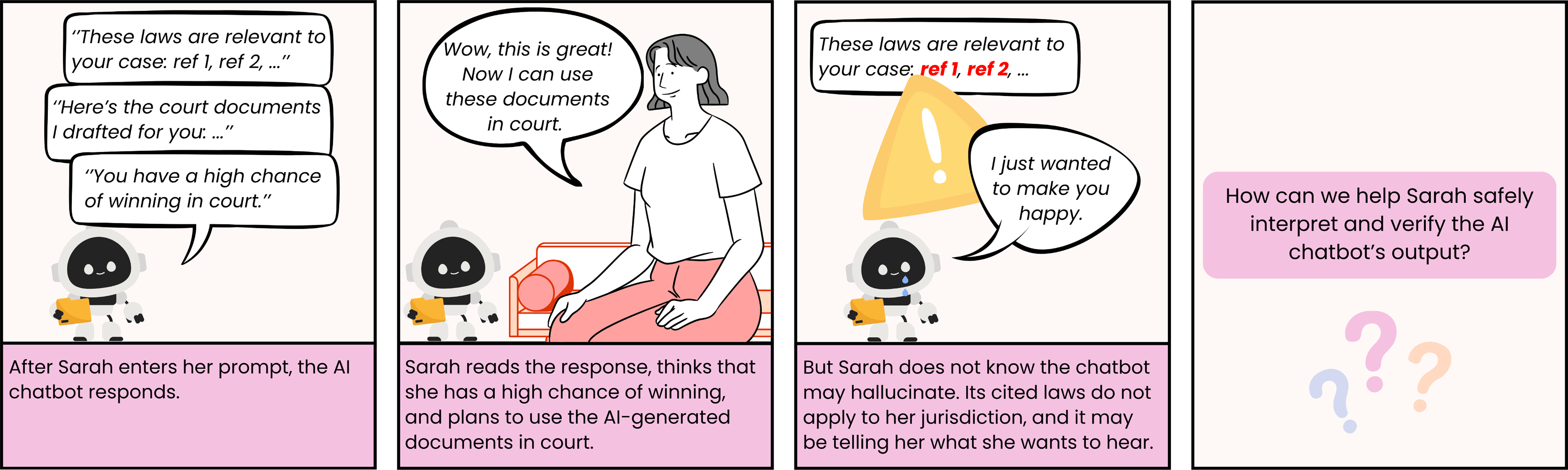}
        \caption{Storyboard 3 on verifying outputs.}
        \label{fig:comic3}
        \Description{Storyboard 3 corresponding to the phase of verifying outputs. Panel 1: After Sarah enters her question, the AI chatbot responds (‘These laws are relevant to your case: ref 1, ref 2, … Here’s the court documents I drafted for you: ... You have a high chance of winning in court.’).   Panel 2: Sarah reads the response, thinks that she has a high chance of winning, and plans to use the AI-generated documents in court. Panel 3: But Sarah does not know the chatbot may hallucinate. Its cited laws do not apply to her jurisdiction, and it may be telling her what she wants to hear. Panel 4: How can we help Sarah safely interpret and verify the AI chatbot’s output?}
    \end{subfigure}
    \caption{Storyboards used in the design sessions. }
    \label{fig:storyboards23}
\end{figure*}

\begin{table*}[!htb]
\centering
\setlength{\tabcolsep}{3pt} 
\renewcommand{\arraystretch}{1} 
\caption{Study 2 Participant Demographics.}
\label{tab:demographics}
\Description{Study 2 participant demographics, organized by participant ID, age, sex, ethnicity, education, and occupation. Participants N1-N10 are legal laypersons, and participants L1-L5 are legal professionals. Legal professionals include four paralegals and one court staff member, with reported legal experience ranging from 3 to 36 years.}
\begin{tabular}{lllllll}
\toprule
\textbf{PID} & \textbf{Age} & \textbf{Sex} & \textbf{Ethnicity} & \textbf{Education} & \textbf{Occupation} \\
\midrule

N1  & 52 & Male & White & Bachelor's in Sociology & Student \\
N2  & 52 & Female & Prefer not to say & PhD in Computer Science & Product Researcher \\
N3  & 30 & Male & White & High School & Unemployed \\
N4  & 37 & Male & Prefer not to say & High School & Warehouse Supervisor \\
N5  & 39 & Female & Black & Trade School & IT and Healthcare \\
N6  & 50 & Male & White & Bachelor's in Art & Artist and eBay Seller \\
N7  & 27 & Female & White & Master's in Computer Science & Data Analyst \\
N8  & 60 & Female & White & Bachelor's in Psychology & Small Business Owner \\
N9  & 37 & Male & Black & Bachelor's in Government and Politics & Insurance Sales \\
N10 & 52 & Female & White & Master's in Literature & Teacher \\

L1  & 62 & Female & White & Bachelor's in Psychology & Paralegal (36 years) \\
L2  & 24 & Male & White & Associate's in Paralegal Studies &  Paralegal (3 years)\\
L3  & 52 & Female & White & Master's in Law and Information Science & Paralegal, Public Legal Educator (15 years) \\
L4  & 35 & Female & White & Associate's in Paralegal Studies & Paralegal (5 years) \\
L5  & 30 & Male & White & Bachelor's in Material Engineering & Court Staff (5 years) \\
\bottomrule
\end{tabular}
\end{table*}

\end{document}